%% file: Draft1.tex
\documentclass[final, 11pt]{article}
\pdfoutput=1
\usepackage{JVnotes}
\usepackage{braket}

\input{Local-macros}

\makeindex

\graphicspath{{./Images/}}
\title{Non-Gaussian Fluid Effective Actions from Holography}
\author[a]{Martin Ammon,}
\author[a, b, c]{Lavish Chawla, }
\author[a]{Julio Virrueta}

\affiliation[a]{
	Theoretisch-Physikalisches Institut, Friedrich-Schiller-Universit\"at Jena, Max-Wien-Platz 1, D-07743 Jena, Germany
}

\affiliation[b]{Institute of Theoretical Physics, Jagiellonian University,
 {\L}ojasiewicza 11, 30-348 Kraków, Poland}

 \affiliation[c]{Doctoral School of Exact and Natural Sciences, Jagiellonian University,
 {\L}ojasiewicza 11, 30-348 Kraków, Poland}

\emailAdd{martin.ammon@uni-jena.de, lavish.chawla@doctoral.uj.edu.pl, julio.virrueta@uni-jena.de}

\abstract{Beyond the Gaussian order, the effective action of a fluctuating fluid describes how its hydrodynamic modes interact. We derive these interactions for a strongly coupled conformal plasma in general dimension, by computing the cubic Wilsonian influence functional from Einstein gravity on the gravitational Schwinger--Keldysh geometry. Since the gravitational vertices are singular at the horizon, unitarity and the KMS condition become non-trivial constraints on them, and we verify that all of them are satisfied. Once we impose the hydrodynamic dispersion relations, the interactions of shear and sound modes reproduce those of ideal hydrodynamics with no adjustable parameter, in one channel up to a local redefinition of the moduli, and they originate, in part or entirely, at the horizon. At second order in gradients, the stress sourced by two shear modes reproduces second-order hydrodynamics and implies the universal relation among the transport coefficients of holographic plasmas.}

\begin{document}
\maketitle

\section{Introduction}\label{sec:Intro}
Hydrodynamics provides an effective description of systems near thermal equilibrium. Such systems are characterized by the long-wavelength and late-time behavior of their conserved currents, whose dynamics are governed by the corresponding conservation equations. The basic degrees of freedom of a hydrodynamic theory are the intensive thermal parameters, such as temperature and chemical potential, promoted to be slowly varying dynamical fields. These fields and their associated external sources are related to the conserved currents via the constitutive relations and the transport coefficients \cite{Kovtun:2012rj}. Generally, these relations are determined phenomenologically, and they are constrained only by symmetries, by the existence of an equilibrium state and by the second law of thermodynamics \cite{Banerjee:2012iz,Jensen:2012jh,Haehl:2015pja}. Nonetheless, in an ideal scenario one may expect to be able to derive this effective description from the fundamental microscopic description of a given system. This first-principles derivation would also allow us to account for fluctuations of both statistical and quantum-mechanical origin, as described by the theory of \textit{fluctuating hydrodynamics} \cite{LandauLifshitz:1957hf,Kovtun:2012rj}.

In order to construct an effective action for hydrodynamic theories \cite{Crossley:2015evo,Haehl:2015pja,Haehl:2015foa,Haehl:2015uoc,Haehl:2018lcu}, the most natural framework is that of an open effective field theory (oEFT). In this approach, one divides the degrees of freedom of a given theory into short- and long-lived modes, the latter being the fundamental degrees of freedom of the effective theory, while the former are to be integrated out in a way analogous to Wilsonian renormalization. While hydrodynamic theories are traditionally described at the level of conservation equations and constitutive relations, the oEFT approach is better described at the level of the action, in terms of which stochastic and quantum fluctuations are naturally incorporated into the so-called \textit{Wilsonian influence functionals} (WIFs) \cite{Feynman:1963fq,Ghosh:2020lel}.

In what follows, we shall study the WIF as an amplitude expansion around the equilibrium configuration. 
At leading order in this expansion, the WIF is Gaussian, and it captures the propagation and the damping of the hydrodynamic modes, encoded in their dispersion relations, together with the corresponding noise, and the two are related by the KMS condition in the form of the fluctuation-dissipation theorem. The interactions between the hydrodynamic modes first appear at cubic order. They are responsible for the nonlinear effects of the fluctuations, such as the long-time tails of the correlation functions of the stress tensor \cite{Kovtun:2003vj}, the evolution of non-Gaussian fluctuations \cite{An:2020vri}, and the late-time correlations which are not captured by the constitutive relations \cite{Jain:2020zhu}.

The cubic terms of the influence functional capture both the nonlinear constitutive relations, which govern the response of the fluid, as well as the non-Gaussian couplings of the noise. Unitarity and the KMS condition restrict the form of these terms, and they relate the noise to the dissipative response through a nonlinear generalization of the fluctuation-dissipation theorem \cite{Wang:1998wg,Haehl:2017eob}. The coefficients, however, are not fixed by symmetry. In the effective field theory of \cite{Haehl:2018lcu} the non-Gaussian couplings of the noise were determined at first order in gradients, and it was pointed out there that these predictions should be verified by a direct computation of the correlation functions.

In this paper we compute the cubic terms of the influence functional of a neutral conformal plasma from its holographic dual, Einstein gravity in the background of an asymptotically $\text{AdS}_{d+1}$ black brane. At leading order in the large central charge $\ceff$, the influence functional follows from the classical gravitational action evaluated on the gravitational Schwinger--Keldysh (grSK) geometry \cite{Glorioso:2018mmw,Jana:2020vyx}, and its cubic terms are given by tree-level Witten diagrams. To this end, we expand the Einstein--Hilbert action together with the Gibbons--Hawking boundary term to cubic order in the designer scalars of the tensor, vector and scalar perturbations of the black brane \cite{Ghosh:2020lel,He:2022jnc}, whose boundary values in the vector and scalar sectors are the hydrodynamic moduli. We organize the result into ten vertices, labeled by the $SO(d-2)$ harmonics of their legs, in general dimension, and we evaluate the corresponding contact Witten diagrams in the gradient expansion.

The vertices of the gravitational action contain explicit poles at the horizon. As a consequence, their Witten diagrams receive contributions localized at the horizon, in addition to the integrals over a single copy of the exterior of the black brane. The same poles turn unitarity and the KMS condition, which hold by construction for integrands regular at the horizon, into non-trivial conditions on the vertices, and we verify that all ten vertices satisfy them.

We then evaluate in detail four channels, which describe the interaction of three shear modes, the contribution of two shear modes to the tensor components of the stress tensor, a pair of shear modes sourcing a sound mode, and a pair of sound modes sourcing a shear mode. In the first three channels the leading order of the gradient expansion reproduces the cubic term of the hydrodynamic action which follows from the ideal constitutive relation, up to terms proportional to the linearized equations of motion, with no adjustable parameter. In the fourth channel the Witten diagram has the structure of the hydrodynamic prediction, while its coefficient can be changed by a redefinition of the moduli which is local in the densities. For three shear modes we also verify that the corresponding noise terms follow from the nonlinear fluctuation-dissipation theorem.

For the tensor stress sourced by two shear modes we extend the comparison to sixth order in the momenta. At this order the Witten diagram reproduces the second-order constitutive relation of the holographic plasma \cite{Haack:2008cp,Bhattacharyya:2008mz}. Leaving the second-order transport coefficients free, we find that the cubic influence functional implies the universal relation among them which was found in \cite{Haack:2008xx}, and which can be understood within the classification of hydrodynamic transport of \cite{Haehl:2015pja}. We also notice that the ideal interactions of the hydrodynamic modes arise, entirely or in part, from the contributions localized at the horizon.

Our analysis is restricted to contact diagrams at tree level in the bulk, that is, to the leading order at large $\ceff$. We do not expand the known boundary counterterms of the gravitational action to cubic order, and we argue that they only contribute terms proportional to the linearized equations of motion of the moduli.

\subsection{Influence functionals and Schwinger--Keldysh contours}
It will be useful to briefly discuss the basic construction of the influence functionals as presented originally in \cite{Feynman:1963fq}. The main idea is to consider a division between the system we wish to study and its environment. The joint dynamics of the system ($\phi$) and its environment ($\psi$) are described by an action:
\begin{equation}
S_{\text{Total}}[\phi,\psi] = S_{\text{Sys.}}[\phi] + S_{\text{Env.}}[\psi] + S_{\text{Int.}}[\phi,\psi]\,.
\end{equation}
As in the usual Wilsonian approach, the effective action is obtained by integrating out the environmental degrees of freedom as
\begin{equation}
\begin{split}
&\int D\phi_{\text{R}}\,D\phi_{\text{L}}\,D\psi_{\text{R}}\,D\psi_{\text{L}}\, e^{i\left(S_{\text{Total}}[\phi_{\text{R}},\psi_{\text{R}}] - S_{\text{Total}}[\phi_{\text{L}},\psi_{\text{L}}]\right)} \\
&\qquad\qquad = \int D\phi_{\text{R}}\,D\phi_{\text{L}}\,e^{i\left(S_{\text{Sys.}}[\phi_{\text{R}}]-S_{\text{Sys.}}[\phi_{\text{L}}] + \SWIF[\phi_{\text{R}},\phi_{\text{L}}]\right)}\,.
\end{split}
\end{equation}
It is important to remark that the resulting effective theory is described in terms of two copies of the original system, denoted as $\phi_{\text{R}}$ and $\phi_{\text{L}}$. This is necessary to correctly capture the correlations between the system and the environment, and can be intuitively understood from the fact that the state of the system is generically mixed, described by a reduced density matrix \cite{Crossley:2015evo,Haehl:2016pec}. In particular, the WIF, $\SWIF[\phi_{\text{R}},\phi_{\text{L}}]$, is not factorizable into distinct right and left contributions, which reflects the emergence of dissipative physics.

\begin{figure}[h!]
\centering
\includegraphics[scale=0.75]{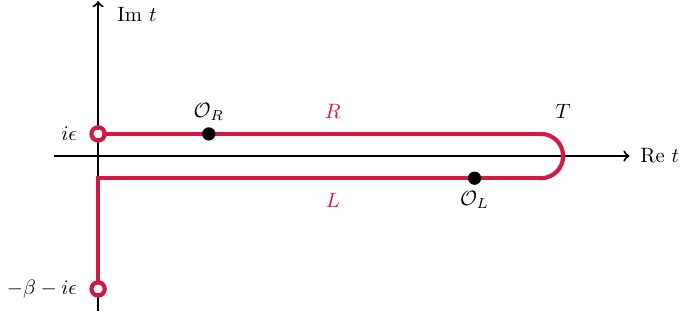}
\caption{The Schwinger--Keldysh contour for a thermal state $\rho_{\beta}$. We include a segment of Euclidean time evolution,
preparing the state, and the endpoints are identified as $\tau\sim\tau+\beta$.}
\label{Fig:SKThermal}
\end{figure}

In practice, the internal dynamics of the environment are of little interest to us, since we only care about its interactions with the system. As such, the procedure described above can be better understood in terms of the Schwinger--Keldysh formalism (see \cite{Chou:1984es} for a comprehensive review). This formalism allows for the calculation of real-time correlation functions and, in particular, a real-time generating functional of the form
\begin{equation}\label{eq:SKGenF}
Z[J_{\text{R}},J_{\text{L}}] = e^{iW[J_{\text{R}},J_{\text{L}}]}= \expval{e^{i\int\left(J_{\text{R}}\Op[\psi_\text{R}] - J_{\text{L}}\Op[\psi_\text{L}]\right)}}_{\beta}\,,
\end{equation}
where $\Op[\psi_{\text{R,L}}]$ denotes some composite operator of the environment, and the expectation value is computed as a path integral over a complexified time contour (see Fig.~\ref{Fig:SKThermal}).

From the point of view of an oEFT, the environment is the strongly coupled thermal plasma, whose degrees of freedom are to be integrated out and which will be described holographically. On the other hand, we remain agnostic as to the nature of the system: the sources are to be understood as composite operators of the system's degrees of freedom, $J_{\text{R/L}}=J_{\text{R/L}}[\phi_{\text{R/L}}]$, whose interaction with the environment is modeled as $\int\left(J_{\text{R}}\Op[\psi_\text{R}] - J_{\text{L}}\Op[\psi_\text{L}]\right)$. In what follows, we shall mostly ignore the system's internal dynamics and treat it simply as a probe, characterized by these sources. For generic, short-lived operators of the environment, the influence functional is then simply the generating functional of connected correlators, $\SWIF[J_{\text{R}},J_{\text{L}}] = W[J_{\text{R}},J_{\text{L}}]$, with the sources understood in this way.

The discussion so far has been very general, applicable to any open quantum system. In order to use the technology of influence functionals to construct a hydrodynamic effective action, we must discriminate between long-lived modes, associated with conserved operators, and all other degrees of freedom. Once this distinction is made, the hydrodynamic effective action is constructed by \textit{undoing} the integration of the long-lived modes or, more correctly, by computing the quantum effective action for them. Concretely, we perform a Legendre transform of $W[J_{\text{R}},J_{\text{L}}]$ with respect to the sources of the long-lived modes only. The result is a partial Legendre transform $\mathcal{S}_{\text{WIF}}[J_{\text{R}/\text{L}}^i,\Phi^a_{\text{R}/\text{L}}]$, where $J_{\text{R}/\text{L}}^i$ are the sources for the short-lived modes while $\Phi^a_{\text{R}/\text{L}}$ are the fields or moduli associated to the conserved currents.\footnote{It is worth emphasizing that these hydrodynamic moduli are, in general, not the fundamental degrees of freedom of the microscopic theory, but components of composite operators such as the stress tensor.}

\subsection{Gravitational perturbations and holography}
In general, the procedure we just described is very difficult to implement, as it requires a high degree of control over the dynamics of strongly interacting many-body systems. The AdS/CFT correspondence provides us with a powerful tool to study the real-time dynamics of such systems.
In particular, it is well known that the perturbations of an AdS black hole are related to the response functions and fluctuations of a dual conformal fluid \cite{Horowitz:1999jd,Policastro:2001yc,Policastro:2002se,Policastro:2002tn,Bhattacharyya:2008jc,Hubeny:2011hd}. 

There is a long history of applications of holography to the study of real-time dynamics \cite{Son:2002sd,Herzog:2002pc,Skenderis:2008dg,vanRees:2009rw,Barnes:2010jp}. In particular, a holographic dual for the Schwinger--Keldysh contour has been constructed in terms of a complexified black hole metric, the grSK geometry \cite{Glorioso:2018mmw,Jana:2020vyx}. Thus, by combining this technology with the study of linearized perturbations of an AdS black hole, it is possible to compute the generating functional of correlators \eqref{eq:SKGenF} and the associated Wilsonian influence functional, $\SWIF$. This program has been carried out to leading Gaussian order for different scenarios such as neutral and charged black holes \cite{deBoer:2018qqm,Ghosh:2020lel,He:2022jnc,He:2021jna,He:2022deg}, as well as in theories with anomalous currents \cite{Rangamani:2023mok}.

The retarded three-point functions of the stress tensor in the thermal state of $\mathcal{N}=4$ SYM were computed from real-time cubic Witten diagrams in \cite{Arnold:2011ja,Saremi:2011nh}, with the methods of \cite{Barnes:2010jp}, and they were employed to determine the second-order transport coefficients of the plasma. The grSK geometry allows us to go beyond the retarded sector in a systematic way, and to obtain also the contributions to the effective action which involve the fluctuations. Similar calculations have been performed for charged currents \cite{Bu:2020jfo,Bu:2022esd,Rangamani:2023mok}. For neutral fluids, two recent works derive the fluid effective action from Einstein gravity in a partially on-shell scheme \cite{Bu:2025zad,Blake:2026jue}. In this scheme only part of the Einstein equations is solved, and the constraint equations are left unimposed. The constraints are then recovered as the equations of motion of the hydrodynamic fields, that is, as the conservation of the stress tensor. In \cite{Bu:2025zad} the dynamical Einstein equations in AdS$_5$ are solved in a fixed gauge, with Dirichlet conditions for the metric on both boundaries of the grSK geometry. The resulting action is cubic in the boundary data, but the cubic terms were derived only at leading order in boundary derivatives. In \cite{Blake:2026jue}, instead, the hydrodynamic fields are identified with the relative diffeomorphisms between the horizon and the two asymptotic boundaries, and the action of the fluid dual to AdS$_4$ gravity is obtained to quadratic order in amplitudes and to first order in derivatives.

The construction of \cite{Blake:2026jue} requires a choice of boundary conditions for the metric at the horizon. In particular, the bulk diffeomorphisms which preserve these conditions act as symmetries of the hydrodynamic action. These horizon symmetries include modes which grow exponentially in time, and which are expected to be related to the chaotic behavior of out-of-time-order correlators (see \cite{Blake:2026jue} and references therein). In JT and AdS$_3$ gravity the quadratic hydrodynamic action can be obtained to all orders in derivatives, and it was shown that these modes are indeed gauge symmetries of the action \cite{Blake:2026axf}.

Our approach differs from these works in two respects. First, we work fully on-shell: the constraints are solved by the designer scalars, and the effective action is the Wilsonian influence functional, written directly in terms of the hydrodynamic moduli. Second, we organize the cubic interactions by $SO(d-2)$ harmonics, in general dimension, and we evaluate them as Witten diagrams on the grSK geometry beyond the leading orders in the derivative expansion. We leave for future work the relation between the Wilsonian influence functional and the partially on-shell actions, which was also raised as an open question in \cite{Blake:2026jue}.

\subsection{Organization of the paper}
This paper is organized as follows. In Section~\ref{sec:STModuli} we parameterize the stress tensor of the plasma in terms of $SO(d-2)$ harmonics and introduce the hydrodynamic moduli. In Section~\ref{sec:backgeo} we review the black brane background and the designer scalars of its linearized perturbations, and in Section~\ref{sec:GaussAct} we review the Gaussian influence functional and its gradient expansion \cite{Ghosh:2020lel,He:2022jnc}.

Our main results are contained in Section~\ref{sec:qubicInt}, where we derive the cubic vertices of the gravitational action, we describe the rules for the evaluation of the Witten diagrams on the grSK geometry and the structure of the cubic influence functional, and we evaluate the four channels described above. In Section~\ref{sec:Discussion} we summarize our results and discuss possible extensions of our analysis.

The planar harmonics are defined in Appendix~\ref{App:Har}, the solutions of the linearized equations in the gradient expansion are collected in Appendix~\ref{App:GravSol2}, and the interaction vertices are listed in Appendix~\ref{App:IntVert}. Appendix~\ref{App:VVSDetails} contains intermediate results for the channel of two shear modes sourcing a sound mode, and Appendix~\ref{App:Unitarity} describes the check of unitarity and of the KMS condition for the ten vertices.

\section{Stress tensor and hydrodynamic moduli}\label{sec:STModuli}
In this paper we will focus our attention on the dynamics of a neutral plasma, whose only conserved operator is given by the stress tensor, $T_{\mu\nu}(t,\vx)$. Concretely, we shall consider the near-equilibrium dynamics of a conformal field theory on $\mathbb{R}^{d-1,1}$, which we assume to possess a holographic description in terms of a semiclassical theory of gravity in asymptotically AdS spacetimes. Of course, the prototypical example of such a theory is $\mathcal{N}=4$ SYM, but we shall remain agnostic as to the details of the field theory.\footnote{In particular, we shall consider a theory which is anomaly-free. For a discussion on the role of anomalies in fluid effective actions see \cite{Rangamani:2023mok}.}

Before we consider the dual gravitational dynamics, it will be useful to introduce a specific parameterization of the relevant degrees of freedom, namely the components of the stress tensor. Under the assumption of time and space translational invariance, it is useful to analyze these degrees of freedom in the Fourier domain. Relatedly, for a given spatial momentum $\vk$, we shall decompose the stress tensor in terms of harmonic functions furnishing representations of the little group $SO(d-2)$, i.e. the group of spatial rotations which preserve $\vk$ (see Appendix~\ref{App:Har} for basic definitions and notation). 

For a theory in $\mathbb{R}^{d-1,1}$, it may appear more natural to employ $SO(d-1)$ harmonics, as is done within the context of the fluid/gravity correspondence \cite{Hubeny:2011hd}. However, the representations of the $SO(d-2)$ subgroup provide us with a more convenient organizing principle, as they allow for a clearer identification of the relevant hydrodynamic moduli \cite{Moore:2026kkl,Kovtun:2012rj}.

As usual, the stress tensor of the theory can be computed by introducing an external source in the form of a curved background metric, $\eta_{\mu\nu}\rightarrow \gamma_{\mu\nu}$. It is convenient to further split the resulting stress tensor into an equilibrium piece and a dynamical piece, the latter capturing the fluctuations we are ultimately interested in:
\begin{equation}\label{eq:STDecom}
T_{\mu\nu}^{\text{CFT}}(t,\vx) = T_{\mu\nu}^{\text{Ideal}} + \ceff\, T_{\mu\nu}(t,\vx)\,,
\end{equation}
where $T_{\mu\nu}^{\text{Ideal}}$ is treated simply as a background equilibrium configuration, while $T_{\mu\nu}(t,\vx)$ encodes the dynamical fluctuations around it.\footnote{The constant $\ceff$ is understood as the effective central charge of the theory, which in the holographic context is related to Newton's constant as $\ceff=\frac{l_{\text{AdS}}^{d-1}}{16\pi G_N}$.}

For a conformally invariant theory, the ideal stress tensor takes the simple form
\begin{equation}\label{eq:STIdeal}
T_{\mu\nu}^{\text{Ideal}} = \ceff \left(\frac{4\pi T}{d}\right)^d\left(\gamma_{\mu\nu} + du_{\mu}u_{\nu}\right)\,,
\end{equation}
where $u_{\mu}$ is a normalized time-like vector and $T$ is the temperature of the theory.

The dynamical piece, in turn, is naturally organized in terms of the planar harmonics introduced in Appendix~\ref{App:Har}. We denote the integral over frequency and momentum by
\begin{equation}\label{eq:FShort}
\int_k = \int\frac{d\vw}{2\pi}\int\frac{d^{d-1}\vk}{(2\pi)^{d-1}}\,.
\end{equation}
Expanding $T_{\mu\nu}(t,\vx)$ in this basis, we then parameterize its components as
\begin{equation}\label{eq:STParam}
\begin{split}
T_{00}(t,\vx) &= \int_{k}\frac{\vk^2}{d-1}\Sh(t,\vx|\vw,\vk)\,\PoZ(\vw,\vk)\,, \\
T_{0i}(t,\vx) &= \int_k \frac{i\vw |\vk|}{d-1}\Sh_i(t,\vx|\vw,\vk)\,\PoZ(\vw,\vk) - \sum_{\alpha=1}^{N_V}\int_{k}\vk^2\, \Vh_i^{\alpha}(t,\vx|\vw,\vk)\,\PoX_{\alpha}(\vw,\vk)\,, \\ 
T_{ij}(t,\vx) &= \int_k\left(\frac{\vk^2}{(d-1)^2}\delta_{ij}\Sh(t,\vx|\vw,\vk)-\frac{1}{d-2}\left(\vw^2 - \frac{\vk^2}{d-1}\right)\ShT_{ij}(t,\vx|\vw,\vk)\right)\PoZ(\vw,\vk)\\ 
&\quad 
+\sum_{\alpha=1}^{N_V}\int_k \vw|\vk|\, \Vh_{ij}^{\alpha}(t,\vx|\vw,\vk)\,\PoX_{\alpha}(\vw,\vk) - \sum_{\sigma=1}^{N_T}\int_{k}\Th_{ij}^{\sigma}(t,\vx|\vw,\vk)\,\Kin_{d-1}(\vw,\vk)\,\JoT_{\sigma}(\vw,\vk)\,,
\end{split}
\end{equation}
where $\Sh$, $\Vh_i^{\alpha}$, and $\Th_{ij}^{\sigma}$ are the scalar, vector, and tensor harmonics defined in Appendix~\ref{App:Har}, and $N_V=d-2$ and $N_T=\frac{d(d-3)}{2}$ count the independent vector and tensor harmonics.

The Fourier modes $\PoZ(\vw,\vk)$ and $\PoX(\vw,\vk)$ are the hydrodynamic moduli in terms of which we wish to formulate the hydrodynamic effective action; The scalar modulus $\PoZ$ describes the sound mode, i.e. the coupled fluctuations of the energy density and of the longitudinal momentum density. The vector moduli $\PoX_{\alpha}$ describe the fluctuations of the transverse momentum density, i.e. shear diffusion.

Concretely, by hydrodynamic moduli we mean operators whose correlation functions exhibit hydrodynamic poles, i.e. poles whose frequency vanishes in the limit $|\vk|\rightarrow0$, characterized by the dispersion relations. For instance, the retarded two-point function for the energy conservation mode:
\begin{equation}\label{eq:EnCorr}
\expval{T_{00}(-\vw,-\vk)T_{00}(\vw,\vk)}_{\beta}^{\text{Ret.}} = \frac{\vk^4}{(d-1)^2}\expval{\PoZ(-\vw,-\vk)\PoZ(\vw,\vk)}_{\beta}^{\text{Ret.}}
=-i\frac{d}{\ceff}\left(\frac{4\pi T}{d}\right)^{d-2}\frac{\vk^2}{\KSound(\vw,\vk)}\,,
\end{equation}
where $\KSound(\vw,\vk)=0$ is the dispersion relation for sound propagation given by:
\begin{equation}
\left(\frac{4\pi T}{d}\right)^2\KSound(\vw,\vk) = -\vw^2 + \frac{\vk^2}{d-1} + \ns \vk^2\, \Gamma_{\text{s}}(\vw,\vk)\,, \qquad \ns = \frac{2(d-2)}{d(d-1)}\,.
\end{equation}
The leading terms in this equation characterize free propagation with speed $v_s=\frac{1}{\sqrt{d-1}}$ and are entirely determined by symmetry in conformal fluids; the contribution of the form $\Gamma_{\text{s}}(\vw,\vk)$ determines the dissipation of the sound wave and it depends on the details of the theory. A similar story holds for the modes $\PoX$ whose retarded correlations exhibit poles related to the dispersion relation of momentum diffusion. For neutral plasmas, these dispersion relations were obtained holographically to first order in general dimension \cite{Morgan:2009pn}, to fourth order in the momentum for $\mathcal{N}=4$ SYM \cite{Baier:2007ix,Grozdanov:2015kqa,Bu:2014sia} and in $d=3$ \cite{Diles:2019uft}, and their convergence was studied in \cite{Grozdanov:2019kge}. In general dimension, the kernels and dispersion relations to fourth order in the gradient expansion were obtained in \cite{He:2022jnc,He:2022deg}, for neutral and charged plasmas. 

In addition to the hydrodynamic moduli, we also have the contributions arising from tensor harmonics. These contributions are not associated with any conservation law, and therefore the tensor sector carries no modulus. Instead, its contribution to the stress tensor is the linear response to a fixed source $\JoT(\vw,\vk)$, governed by the kernel $\Kin_{d-1}(\vw,\vk)$ which we introduce in Section~\ref{sec:GaussAct}. In \eqref{eq:STParam} we wrote this response schematically: on the Schwinger--Keldysh contour it involves both the average and the difference sources, as dictated by the Gaussian action \eqref{eq:OnShell2}. Since this kernel is analytic in the gradient expansion, the tensor modes contribute only contact terms to the hydrodynamic effective action.

\bigbreak
\noindent \textbf{Non-uniqueness of the parameterization.} The specific way we have written the stress tensor \eqref{eq:STParam} is chosen in such a way that the conservation equations and the tracelessness conditions are identically satisfied. However, this parameterization is \textit{not} unique, since the stress-tensor correlation functions, and hence the associated Ward identities, are only defined up to contact terms. As such, our parameterization can be modified by the addition of contact terms, which are analytic in frequency and momentum. On the other hand, the analytic structure of the correlators \eqref{eq:EnCorr} is independent of any specific choice of contact terms. Concretely, the poles and residues cannot be changed by adding analytic contributions to the correlator. For instance, the parameterization employed in \cite{He:2022jnc} differs from \eqref{eq:STParam} by terms proportional to $\KSound$, which only contribute such contact terms.

\bigbreak
\noindent \textbf{Short-hand notation.} In writing the parameterization of the stress tensor \eqref{eq:STParam}, we employed the compact notation \eqref{eq:FShort} for the integral over frequency and momentum. In what follows, it will be convenient to employ an even more compact notation which combines both this integral and the sum over polarizations. We do this by introducing a super-index $\dq$ which keeps track of both polarization and momenta. Then, we write:
\begin{equation}\label{eq:SINotation}
\int_{\dq}\Th_{ij}^{\dq}(t,\vx)\JoT^{\dq} \equiv \sum_{\sigma=1}^{N_T}\int_k\, \Th_{ij}^{\sigma}(t,\vx|\vw,\vk)\JoT_{\sigma}(\vw,\vk)\,,
\end{equation}
and similarly for vector and scalar modes. Whether the super-index refers to the tensor or the vector polarizations is left up to context, determined precisely by the type of harmonics involved in any given expression. For example, we would write \eqref{eq:STParam} as
\begin{equation}\label{eq:STParamSimp}
\begin{split}
T_{00}(t,\vx) &= \int_{\dq}\frac{\vk^2}{d-1}\Sh^{\dq}(t,\vx)\,\PoZ^{\dq}\,, \\
T_{0i}(t,\vx) &= \int_{\dq} \frac{i\vw |\vk|}{d-1}\Sh_i^{\dq}(t,\vx)\,\PoZ^{\dq} - \int_{\dq}\vk^2\, \Vh_i^{\dq}(t,\vx)\,\PoX^{\dq}\,, \\ 
T_{ij}(t,\vx) &= \int_{\dq}\left(\frac{\vk^2}{(d-1)^2}\delta_{ij}\Sh^{\dq}(t,\vx)-\frac{1}{d-2}\left(\vw^2 - \frac{\vk^2}{d-1}\right)\left(\ShT_{ij}\right)^{\dq}(t,\vx)\right)\PoZ^{\dq}\\ 
&\quad 
+\int_{\dq} \vw|\vk|\, \Vh_{ij}^{\dq}(t,\vx)\,\PoX^{\dq} - \int_{\dq}\Th_{ij}^{\dq}(t,\vx)\,\Kin_{d-1}(\vw,\vk)\,\JoT^{\dq}\,,
\end{split}
\end{equation}
where $\vw$ and $\vk$ are understood as the frequency and momentum carried by $\dq$. It may not seem as if we had gained much by rewriting this expression using this short-hand notation, but its use will become very important once we consider more complicated expressions which include the interactions of different fields.

\section{Background geometry and gravitational perturbations}\label{sec:backgeo}
As noted in the introduction, we wish to construct the hydrodynamic effective action by studying the dynamics of gravitational perturbations of an AdS black brane. In this section, we shall review some basic aspects of the theory of linearized perturbations and settle on much of the notation we shall employ in our analysis.

The gravitational dynamics are governed by the action
\begin{equation}\label{eq:EHAction}
S_{\text{grav.}} = \frac{1}{16\pi G_N}\int d^{d+1}x\,\sqrt{-g}\left(R+ d(d-1)\right) + \frac{1}{8\pi G_N}\int d^d x\,\sqrt{-\tilde{\gamma}} K + S_{\text{c.t.}}\,,
\end{equation}
where the first term is the usual Einstein--Hilbert action while the second is the Gibbons--Hawking term, where $\tilde{\gamma}$ is the induced metric on a cutoff surface near the asymptotic boundary, with $K$ being the corresponding extrinsic curvature. Furthermore, $S_{\text{c.t.}}$ includes all the counterterms required to render the on-shell action finite, and we work in units of $l_{\text{AdS}}=1$.

The thermal state of a conformal field theory on $\mathbb{R}^{d-1,1}$ is dual to a black brane, whose metric we write in ingoing coordinates as
\begin{equation}\label{eq:BHSol}
ds^2 = -r^2 f(r)dv^2 + 2dv dr + r^2 d\vx^2\,,\qquad f(r) = 1- \frac{\rH^d}{r^d}\,,
\end{equation}
with asymptotic boundary at $r\rightarrow\infty$ and horizon at $r=\rH$. The temperature of the dual plasma is given by
\begin{equation}\label{eq:tempH}
T = \frac{d\,\rH}{4\pi} \equiv \frac{1}{\beta}\,.
\end{equation}
In these coordinates, the cutoff surface entering in \eqref{eq:EHAction} is a surface of constant $r$, and its induced metric asymptotically approaches $r^2\gamma_{\mu\nu}$, with $\gamma_{\mu\nu}$ being the boundary metric introduced in the previous section.

\begin{figure}[h!]
\begin{center}
\begin{tikzpicture}[scale=0.6]
\draw[thick,color=rust,fill=rust] (-5,0) circle (0.45ex);
\draw[thick,color=black,fill=black] (5,1) circle (0.45ex);
\draw[thick,color=black,fill=black] (5,-1) circle (0.45ex);
\draw[very thick,snake it, color=orange] (-5,0) node [below] {$\scriptstyle{\rH}$} -- (5,0) node [right] {$\scriptstyle{r\rightarrow\infty}$};
\draw[thick,color=black, ->-] (5,1)  node [right] {$\scriptstyle{r\rightarrow\infty+i\varepsilon}$} -- (0,1) node [above] {$\scriptstyle{\Re(\zeta) =0}$} -- (-4,1);
\draw[thick,color=black,->-] (-4,-1) -- (0,-1) node [below] {$\scriptstyle{\Re(\zeta) =1}$} -- (5,-1) node [right] {$\scriptstyle{r\rightarrow\infty-i\varepsilon}$};
\draw[thick,color=black,->-] (-4,1) arc (45:315:1.414);
\draw[thin, color=black,  ->] (9,-0.5) -- (9,0.5) node [above] {$\scriptstyle{\Im(r)}$};
\draw[thin, color=black,  ->] (9,-0.5) -- (10,-0.5) node [right] {$\scriptstyle{\Re(r)}$};  
\end{tikzpicture}
\caption{The complex $r$ plane with a trajectory $\zeta(r)$, defining the grSK geometry.}
\label{fig:grSK}
\end{center}
\end{figure}
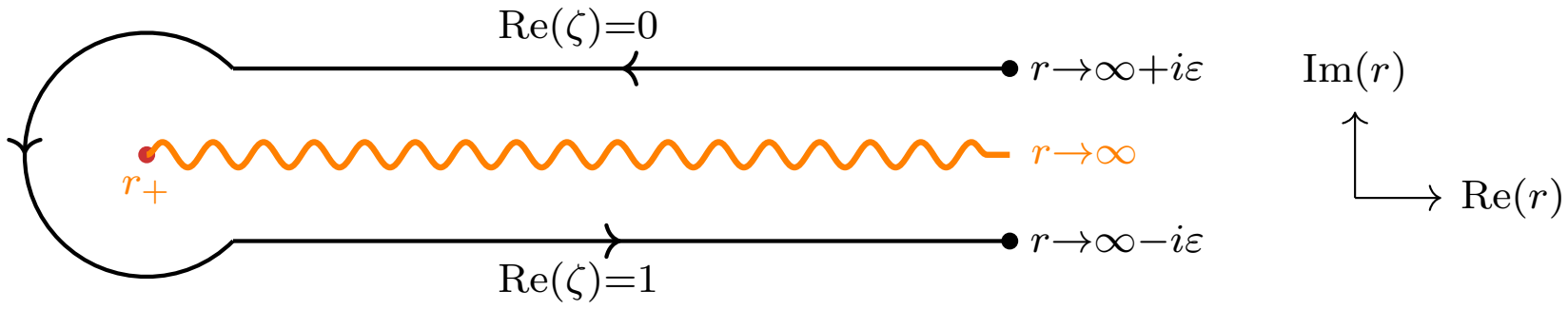

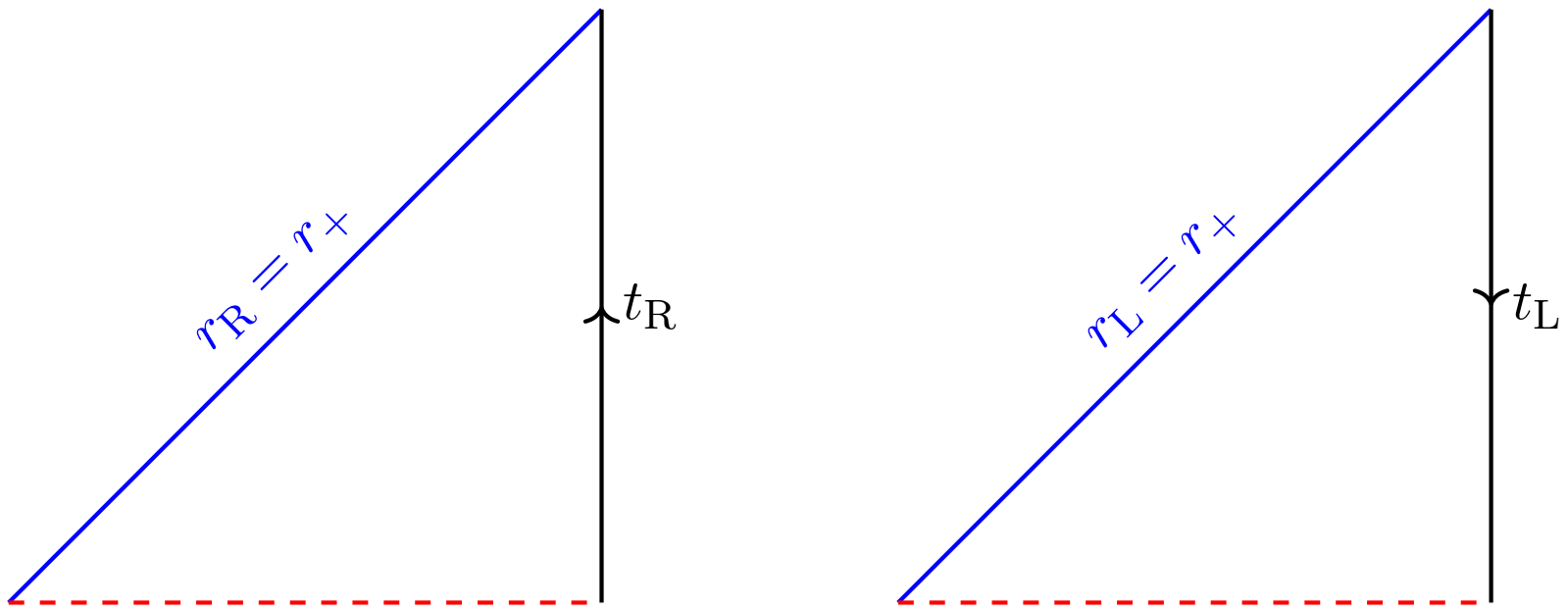
\begin{figure}[h!]
\centering
\begin{tikzpicture}
\draw[blue,thick,-] (0,0)  -- (4,4) node[midway, above, sloped] {$r_{\text{R}}=r_+$};
\draw[red,thick,dashed] (0,0) -- (4,0);
\draw[black,thick, ->-] (4,0) -- (4,4) node[midway, right] {$t_{\text{R}}$};
\draw[blue,thick,-] (6,0)  -- (10,4) node[midway, above, sloped] {$r_{\text{L}}=r_+$};
\draw[red,thick,dashed] (6,0) -- (10,0);
\draw[black,thick, ->-] (10,4) --  (10,0) node[midway, right] {$t_{\text{L}}$};
\end{tikzpicture}
\caption{Penrose diagrams for two copies of the domain of outer communication of the AdS black hole. The gravitational Schwinger--Keldysh geometry is obtained by identifying the horizons (blue) and joining the regions $t=0$ (dashed, red) to a Euclidean black hole geometry.}
\label{fig:grSKPen}
\end{figure}

For the purpose of computing Schwinger--Keldysh correlators, we construct the grSK geometry from \eqref{eq:BHSol} by complexifying the radial coordinate and requiring it to lie along the contour depicted in Fig.~\ref{fig:grSK}. 
The grSK geometry can be described in terms of a single coordinate chart as:
\begin{equation}\label{eq:grSKsol}
ds^2 = -r^2 f(r)\,dv^2 + i\beta\, r^2 f(r) \,dv d\zeta +r^2\, d\vx^2\,, \qquad \frac{dr}{d\zeta} = \frac{i\beta}{2}r^2 f(r)\,,
\end{equation}
where the new coordinate $\zeta(r)$ is defined such that
\begin{equation}\label{eq:ZBdy}
\lim_{r\rightarrow\infty+i\varepsilon} \Re(\zeta) =0\,, \quad \lim_{r\rightarrow\infty-i\varepsilon} \Re(\zeta) =1\,,
\end{equation}
corresponding to the two branches of the boundary Schwinger--Keldysh contour.
This construction is equivalent to taking two copies of the black brane and joining them together along their horizon, resulting in a black hole geometry without an interior and with two boundaries (see Fig.~\ref{fig:grSKPen}).

The geometry \eqref{eq:BHSol} is a warped product of a two-dimensional space, spanned by the coordinates $(v,r)$, and the spatial section $\mathbb{R}^{d-1}$. We shall refer to the former as the \textit{orbit space}. Once the dependence on $\vx$ is expanded in harmonics, the metric perturbations reduce to fields on the orbit space. In practice, we shall also expand the dependence on $v$ in harmonics, so that each harmonic carries the full plane wave $e^{-i\vw v+i\vk\cdot\vx}$ and the fields depend only on the radial coordinate and on $(\vw,\vk)$. Acting on such fields, the derivative $\partial_v$ is replaced by $-i\vw$.

A very important feature of this geometry is that it exhibits a discrete symmetry in the form of a time-reversal transformation. In the ingoing coordinates we use here, this transformation acts on the cotangent space as $dv\rightarrow \frac{2}{r^2f(r)}dr-dv$. We will employ this time-reversal symmetry as a fundamental organizing principle of the linearized perturbations. As such, it is useful to introduce a basis for the cotangent space with definite parity given by $\left\{\frac{dr}{r^2f(r)}-dv,\frac{dr}{r^2f(r)},dx^i\right\}$, where the first element is time-reversal odd while the other two are time-reversal even. Similarly, we construct a basis of definite parity for the tangent space as $\left\{\partial_v,\DPlus,\partial_i\right\}$, where
\begin{equation}\label{eq:DPlusDef}
\DPlus = r^2 f(r)\partial_r + \partial_v\,.
\end{equation}
Under time-reversal, $\partial_v\rightarrow -\partial_v$ while $\DPlus\rightarrow \DPlus$ and $\partial_i\rightarrow \partial_i$.

\subsection{Linearized perturbations and designer scalars}
Just as we have done for the stress tensor \eqref{eq:STDecom}, we would like to describe the linearized perturbations of the metric \eqref{eq:BHSol} in terms of $SO(d-2)$ harmonics. In order to deal with gauge redundancies, we employ the formalism of \textit{master fields} introduced in \cite{Kodama:2003jz,Kodama:2003kk} and the corresponding \textit{designer scalars} presented in \cite{Ghosh:2020lel,He:2021jna,He:2022jnc,He:2022deg}.

A designer scalar with \textit{Markovianity index} $\ann$ is a field on the orbit space which satisfies the equation of motion \cite{Ghosh:2020lel}
\begin{equation}\label{eq:EOMDes}
\frac{1}{r^{\ann}}\DPlus\left(r^{\ann}\DPlus\Phi_{\ann}\right)+ \left(\vw^2-\vk^2 f(r)\right)\Phi_{\ann} = 0\,,
\end{equation}
where, acting on a harmonic of frequency $\vw$, the derivative \eqref{eq:DPlusDef} reduces to $\DPlus = r^2f(r)\partial_r - i\vw$. Following \cite{Ghosh:2020lel,He:2022jnc}, fields with $\ann>-1$ which are quantized with Dirichlet boundary conditions are referred to as \textit{Markovian}, and they are dual to short-lived operators. In contrast, fields with $\ann<1$ which are quantized with Neumann boundary conditions are referred to as \textit{non-Markovian}, and they are dual to long-lived, hydrodynamic modes. As we now review, the tensor and vector perturbations are described by designer scalars with $\ann=d-1$ and $\ann=1-d$, respectively, while the scalar perturbations are described by a non-Markovian field with a more complicated radial dependence.

\bigbreak
\noindent \textbf{Tensor perturbations.} These are the simplest type of metric perturbations, and we parameterize them as\footnote{\label{fn:conventions} Throughout this paper, upper-case Latin indices $A,B,\ldots$ refer to the full $(d+1)$-dimensional bulk spacetime, Greek indices $\mu,\nu,\ldots$ to the $d$-dimensional boundary manifold, lower-case Latin indices $a,b,c,\ldots$ to the two-dimensional orbit space, and $i,j,k,\ldots$ to the $(d-1)$-dimensional spatial section. The labels $\alpha$ and $\sigma$ denote vector and tensor polarizations and should not be confused with boundary indices.}
\begin{equation}\label{eq:TensorPert}
h_{AB}^{\text{Tensor}}dx^Adx^B = r^2 \sum_{\sigma=1}^{N_T}\int_k\Phi_{\sigma}(r,\vw,\vk)\, \Th^{\sigma}_{ij}(v,\vx|\vw,\vk)dx^idx^j\,.
\end{equation}
It is clear that the field $\Phi_{\sigma}(r,\vw,\vk)$ is invariant under linearized diffeomorphisms and it is even under time-reversal. 

By directly analyzing the Einstein equations, one can see that these perturbations are governed by the equation of motion of a minimally coupled scalar \cite{Ghosh:2020lel}:
\begin{equation}\label{eq:EOMT}
\frac{1}{r^{d-1}}\DPlus\left(r^{d-1}\DPlus \Phi_{\sigma}\right) + \left(\vw^2 - \vk^2 f(r)\right)\Phi_{\sigma} = 0\,.
\end{equation}
This is the designer equation \eqref{eq:EOMDes} with Markovianity index $\ann=d-1$.

Following the standard holographic renormalization procedure, these fields are quantized by imposing Dirichlet boundary conditions at the asymptotic boundary, and these boundary conditions are identified as the sources $\JoT(\vw,\vk)$. Concretely, in the grSK geometry we have two distinct boundaries; thus,
\begin{equation}
\JoT^{\sigma}_{\text{L}/\text{R}}(\vw,\vk) = \lim_{r\rightarrow \infty\pm i\varepsilon}\Phi_{\sigma}(r,\vw,\vk)\,.
\end{equation}
The boundary values, $\JoT^{\sigma}_{\text{L}/\text{R}}$, are identified with the Schwinger--Keldysh sources. It is useful to consider other bases for these sources. The first one is the average/difference basis:
\begin{equation}\label{eq:AvDiffBasis}
J_{\text{a}}=\frac{1}{2}\left(J_{\text{R}} + J_{\text{L}}\right)\,, \qquad J_{\text{d}}=J_{\text{R}} - J_{\text{L}}\,.
\end{equation}
This basis is natural for the implementation of unitarity. When the two sources are equal, the forward and backward evolutions cancel each other, and therefore every term of the influence functional contains at least one difference source \cite{Jana:2020vyx}. The KMS condition, on the other hand, is not built into this basis, and it has to be imposed separately; at the Gaussian order it takes the form of the fluctuation-dissipation relation, as we shall see in Section~\ref{sec:GaussAct}. Both unitarity and the KMS condition become manifest in the advanced/retarded basis \cite{Jana:2020vyx}
\begin{equation}\label{eq:FPBasis}
\JF = -\left((1+\nB(\vw))\JR - \nB(\vw)\JL\right)\,, \qquad \JP = -\nB(\vw)\left(\JR-\JL\right)\,,
\end{equation}
where $\nB$ is the Bose-Einstein distribution:
\begin{equation}\label{eq:BoltzDef}
\nB(\vw) = \frac{1}{e^{\beta\vw}-1}\,.
\end{equation}
In this basis, which has the statistical factors folded into the sources, the terms of the influence functional which contain only retarded sources, or only advanced sources, vanish identically. We shall return to these constraints in Section~\ref{sec:qubicInt}, see \eqref{eq:NoFFFPPP}, where they organize the cubic interactions. Since this is also the basis in which we will evaluate the Witten diagrams, we write the solutions of the equations of motion directly in terms of $\JoT^{\sigma}_{\text{F}}$ and $\JoT^{\sigma}_{\text{P}}$. 

With these boundary conditions, the most general solution of \eqref{eq:EOMT} is \cite{Jana:2020vyx}
\begin{equation}\label{eq:SolT}
\Phi_{\sigma}(r,\vw,\vk) = -\Gin_{d-1}(r,\vw,\vk)\,\JoT^{\sigma}_{\text{F}}(\vw,\vk) + e^{\beta\vw}\,\Gout_{d-1}(r,\vw,\vk)\,\JoT^{\sigma}_{\text{P}}(\vw,\vk)\,,
\end{equation}
where $\Gin_{d-1}(r,\vw,\vk)$ is the ingoing bulk-to-boundary propagator, defined as a solution to \eqref{eq:EOMT} with conditions\footnote{In the grSK construction, the horizon is \textit{not} a boundary of the geometry, as such all we require there is a continuity condition.}
\begin{equation}\label{eq:InBdyCond}
\lim_{r\rightarrow\infty}\Gin_{d-1}(r,\vw,\vk) = 1\,, \qquad \Gin_{d-1}(\rH,\vw,\vk) = \text{regular}\,,
\end{equation}
and $\Gout_{d-1}$ is the outgoing propagator
\begin{equation}\label{eq:GoutDef}
\Gout_{d-1}(r,\vw,\vk) = e^{-\beta\vw\zeta(r)}\,\Gin_{d-1}(r,-\vw,\vk)\,.
\end{equation}
The retarded sources are therefore carried by the ingoing propagator, while the advanced sources are carried by the outgoing one.

Notice that the regularity of $\Gin(r,\vw,\vk)$ at the horizon implies that this is an entirely analytic function along the full grSK contour. All the discontinuity is captured by the function $\zeta(r)$ which has two distinct limits on the different asymptotic boundaries \eqref{eq:ZBdy}. This will be very useful in future calculations, as it allows us to easily keep track of the analytic structure of functions along the contour.

\bigbreak 
\noindent \textbf{Vector perturbations.} In this case we have three distinct contributions, given by perturbations proportional to $\Vh_i\,dvdx^{i}$, $\Vh_i\,drdx^i$, and $\Vh_{ij}dx^idx^j$. We can employ linearized diffeomorphisms to impose \textit{Debye gauge}, which sets all contributions of the form $\Vh_{ij}$ to zero. The constraint Einstein equations then allow us to write the remaining two degrees of freedom in terms of a single independent field, the designer scalar for vector perturbations. In total,
\begin{equation}\label{eq:VectorPert}
h_{AB}^{\text{Vector}}dx^Adx^B = \frac{2}{r^{d-3}}\sum_{\alpha=1}^{N_V}\int_k\left(dv\DPlus - dr\frac{d}{dr}\right)X_{\alpha}(r,\vw,\vk)\Vh_{i}^{\alpha}(v,\vx|\vw,\vk)dx^i\,.
\end{equation}
The combination $\left(dv\DPlus - dr\frac{d}{dr}\right)$ is time-reversal odd; therefore, the field $X_{\alpha}$ must also be odd. Furthermore, the field is invariant under linearized diffeomorphisms \cite{Ghosh:2020lel}.

Since the constraint equations are solved automatically by the definition of $X_{\alpha}$, the remaining Einstein equations produce a simple equation of motion of the form
\begin{equation}\label{eq:EOMX}
r^{d-1}\DPlus\left(\frac{1}{r^{d-1}}\DPlus X_{\alpha}\right) + \left(\vw^2-\vk^2 f(r)\right)X_{\alpha} = 0\,.
\end{equation}
This is the designer equation \eqref{eq:EOMDes} with Markovianity index $\ann=1-d$. It is very similar to the one governing tensor perturbations \eqref{eq:EOMT}, but instead of a minimally coupled scalar we now have a non-trivial dilaton coupling modulating the kinetic term.

Due to the distinct dilaton coupling, the asymptotic behavior of the vector mode is radically different from that of the tensor field. For the purpose of computing the generating functional of correlators, the field $X_{\alpha}$ should be quantized with Neumann boundary conditions, with the asymptotic value of its conjugate momentum being identified with the source of the dual operator.\footnote{These alternate boundary conditions can be understood simply from the fact that the metric should be quantized using Dirichlet boundary conditions, but the designer scalar contributes to the metric as $\DPlus X_{\alpha}$ or $\frac{dX_{\alpha}}{dr}$.}

By an appropriate Legendre transform, we can change the boundary conditions to be Dirichlet; from the field theory perspective this means that instead of the generating functional of correlators we now compute the quantum effective action or, in the context of dissipative theories, the Wilsonian influence functional. Concretely,
\begin{equation}\label{eq:XModLim}
\PoX^{\alpha}_{\text{L}/\text{R}} = \lim_{r\rightarrow \infty\pm i\varepsilon}\left[X_{\alpha}(r,\vw,\vk) + \text{c.t.}\right]\,,
\end{equation}
where, unlike the tensor case, we must include counterterms to render the limit finite (see \cite{Ghosh:2020lel,He:2021jna} for the explicit asymptotic expansion). With these Dirichlet boundary conditions, we may solve \eqref{eq:EOMX} as
\begin{equation}\label{eq:XSol}
X_{\alpha}(r,\vw,\vk) = -\Gin_{1-d}(r,\vw,\vk)\,\PoX^{\alpha}_{\text{F}}(\vw,\vk) + e^{\beta\vw}\,\Gout_{1-d}(r,\vw,\vk)\,\PoX^{\alpha}_{\text{P}}(\vw,\vk)\,,
\end{equation}
where $\Gin_{1-d}(r,\vw,\vk)$ is the ingoing bulk-to-boundary propagator of \eqref{eq:EOMX}, normalized such that the limit \eqref{eq:XModLim} applied to it equals one. Due to the Legendre transform, the boundary values $\PoX$ are not the dual sources but the field values/hydrodynamic moduli. Their advanced/retarded components $\PoX^{\alpha}_{\text{F/P}}$ are defined as in \eqref{eq:FPBasis}, and the outgoing propagator $\Gout_{1-d}$ is defined as in \eqref{eq:GoutDef}.

\bigbreak
\noindent \textbf{Scalar perturbations.} These are the most complicated type of metric perturbations, due to the large number of possible contributions. As such, it is important to pay particular attention to their organization. The basic principle we follow is time-reversal symmetry and, as such, we employ the basis for the cotangent space with definite parity. Just as for the vector perturbations, we can impose Debye gauge to remove all contributions proportional to $\Sh_i$ and $\ShT_{ij}$. We then parameterize the scalar perturbations as
\begin{equation}\label{eq:ScalarPert}
\begin{split}
h_{AB}^{\text{Scalar}}dx^Adx^B &= \frac{\PhW}{r^{d-2}}ds_{(0)}^2 - \frac{2\PhO}{r^{d-3}}\left(\frac{dr}{r^2f}-dv\right)\frac{dr}{r^2f} +\frac{\PhE}{r^{d-3}} \left(\frac{dr}{r^2f}-dv\right)^2\\ 
&\quad
+\frac{\PhE-(d-1)r f \PhW}{r^{d-3}}\left(\frac{dr}{r^2f}\right)^2\,,
\end{split}
\end{equation}
where $ds_{(0)}^2$ denotes the background metric \eqref{eq:BHSol} and, for simplicity, we wrote the different fields in position space.

In writing this, we identified a time-reversal even field, $\PhE$, and a time-reversal odd field, $\PhO$. We also distinguished a contribution corresponding to an overall Weyl rescaling of the original metric, characterized by the field $\PhW$, which is also time-reversal even. Finally, the contribution proportional to $\left(\frac{dr}{r^2f}\right)^2$ would be independent but, just as for the vector perturbations, we can use the constraint Einstein equations to write it in terms of the already introduced fields.\footnote{This is only possible for perturbations with $|\vk|\neq 0$. In the case $\vk=0$ there is an additional field related to the zero-modes of the black hole background, as discussed in detail in \cite{He:2022jnc}.} The different powers of $r$ are chosen for convenience of the analysis of the linearized Einstein equations.

Even after using one of the constraint equations to solve for the $\left(\frac{dr}{r^2f}\right)^2$ contribution, we still have several other constraints which allow us to write
\begin{equation}\label{eq:ThetaField}
\PhE = \DPlus\Theta\,, \qquad \PhO = \partial_v\Theta\,,
\end{equation}
for some time-reversal even field $\Theta$. In turn, the two remaining fields, $\Theta$ and $\PhW$, can also be reduced to a single designer scalar:
\begin{equation}\label{eq:Zfield}
\Theta = \frac{r}{\Lk}\left(\DPlus - \frac{1}{2}r^2f'\right)\MZ\,, \qquad \PhW = \frac{1}{\Lk}\left(r\DPlus + \frac{\vk^2}{d-1}\right)\MZ\,,
\end{equation}
where $\Lk(r) = \vk^2 + \frac{d-1}{2}r^3f'$. Since $\Theta$ and $\PhW$ are both time-reversal even, so is the designer scalar $\MZ$. Finally, the remaining dynamical Einstein equations provide us with the equation of motion of the designer scalar:
\begin{equation}\label{eq:EOMZ}
r^{d-3}\Lk(r)^2\DPlus\left(\frac{1}{r^{d-3}\Lk(r)^2}\DPlus \MZ\right) + \left(\vw^2 - \vk^2f\left[1-\frac{d(d-2)\rH^{d}}{r^{d-2}\Lk(r)}\right]\right)\MZ = 0\,.
\end{equation}
This is the most complicated equation of motion for the designer scalars. Just as in the case of vector perturbations, the dilaton modulation of the kinetic term radically modifies the asymptotic behavior of the solution and, for the purpose of computing the generating functional of correlators, one must quantize the field $\MZ(r,\vw,\vk)$ with Neumann boundary conditions. By performing a Legendre transform, we can use Dirichlet boundary conditions of the form
\begin{equation}\label{eq:ZModLim}
\PoZ_{\text{L}/\text{R}} = \lim_{r\rightarrow \infty\pm i\varepsilon}\left[\MZ(r,\vw,\vk) + \text{c.t.}\right]\,,
\end{equation}
with the boundary behavior being identified with the field value $\PoZ$ (the explicit asymptotic expansion and the counterterms can be found in \cite{He:2022jnc}). In addition to these features, there is also a modification of the term proportional to $\vk^2$; this leads to particular changes in the gradient expansion of the solution.

The general solution of \eqref{eq:EOMZ} in the grSK geometry is
\begin{equation}\label{eq:ZSol}
\MZ(r,\vw,\vk) = -\Gin_{\MZ}(r,\vw,\vk)\,\PoZ_{\text{F}}(\vw,\vk) + e^{\beta\vw}\,\Gout_{\MZ}(r,\vw,\vk)\,\PoZ_{\text{P}}(\vw,\vk)\,,
\end{equation}
where $\Gin_{\MZ}(r,\vw,\vk)$ is the ingoing bulk-to-boundary propagator for the equation \eqref{eq:EOMZ}, and $\Gout_{\MZ}$ is defined as in \eqref{eq:GoutDef}.

Finally, let us note that, with these identifications, the boundary stress tensor obtained from the perturbed metric through the standard holographic dictionary takes the form \eqref{eq:STParam}, up to contact terms of the kind discussed in the previous section \cite{Ghosh:2020lel,He:2022jnc}.

\section{Gaussian action and the hydrodynamic expansion}\label{sec:GaussAct}
Now that we understand how to characterize the linearized gravitational perturbations, we review the construction of the WIF to Gaussian order, as first presented in \cite{Ghosh:2020lel,He:2022jnc}.

Given the boundary conditions prescribed in the previous section, the WIF is given by the gravitational on-shell action, evaluated in terms of the sources $\JoT^{\sigma}$ and the moduli $\PoX^{\alpha}$ and $\PoZ$. Formally, this is given by
\begin{equation}\label{eq:OnShell2}
\begin{split}
\frac{1}{\ceff}\SWIF\left[\JoT,\PoX,\PoZ\right] &=
-\sum_{\sigma=1}^{N_T}\int_k \left(\JoT_d^{\sigma}\right)^{\dagger}\,\Kin_{d-1}(\vw,\vk)\left(\JoT_a^{\sigma} + \left(\nB+\frac{1}{2}\right)\JoT_d^{\sigma}\right) \\
&\quad
-\sum_{\alpha=1}^{N_V}\int_k \vk^2 \,\left(\PoX_d^{\alpha}\right)^{\dagger}\,\Kin_{1-d}(\vw,\vk)\left(\PoX_a^{\alpha} + \left(\nB+\frac{1}{2}\right)\PoX_d^{\alpha}\right)\\
&\quad
 -\int_k \vk^2 \,\PoZ_d^{\dagger}\,\Kin_{\MZ}(\vw,\vk)\,\left(\PoZ_a + \left(\nB+\frac{1}{2}\right)\PoZ_d\right)\,,
\end{split}
\end{equation}
where $\left(\JoT_d^{\sigma}(\vw,\vk)\right)^{\dagger}=\JoT_d^{\sigma}(-\vw,-\vk)$, and similarly for all other sources and moduli. For the sound mode, the kernel is given by $\Kin_{\MZ}(\vw,\vk)\equiv\frac{\rH^{2-d}}{d(d-1)^2}\KSound(\vw,\vk)$, with $\KSound$ the dimensionless sound dispersion function introduced below \eqref{eq:EnCorr}.\footnote{This kernel is twice the one of \cite{He:2022jnc}, where the scalar contribution to the action is written together with its complex conjugate. With the normalization used here, the scalar and vector terms of \eqref{eq:OnShell2} give static susceptibilities of $T_{00}$ and $T_{0i}$ whose ratio is $d-1$, as required by thermodynamics.}

The general structure of this action is entirely dictated by the KMS condition and, in particular, the fluctuation-dissipation theorem. Concretely, for any of the operators involved, we must have a relation between the retarded and Keldysh correlators given by
\begin{equation}\label{eq:FlucDisRel}
\expval{\Op(-\vw,-\vk)\Op(\vw,\vk)}^{\text{Kel.}} = \frac{1}{2}\coth\left(\frac{\beta\vw}{2}\right)\text{Re}\left[\expval{\Op(-\vw,-\vk)\Op(\vw,\vk)}^{\text{Ret.}}\right]\,.
\end{equation}
Here we follow the conventions of \cite{Ghosh:2020lel,He:2022jnc} for the retarded and Keldysh correlators, which are read off directly from \eqref{eq:OnShell2}.

It is important to notice that the kernels play a different role for the sources and for the moduli. For the tensor perturbations, the action \eqref{eq:OnShell2} is written in terms of the sources, and the kernel $\Kin_{d-1}$ determines directly the retarded correlator of the dual operator. In contrast, for the vector and scalar perturbations the action is written in terms of the moduli, and the kernels are inverse correlators. For instance, for the sound mode \cite{He:2022jnc}
\begin{equation}\label{eq:ZRetCorr}
\expval{\PoZ(-\vw,-\vk)\PoZ(\vw,\vk)}_{\beta}^{\text{Ret.}} = \frac{1}{i\,\ceff\,\vk^2\,\Kin_{\MZ}(\vw,\vk)}\,,
\end{equation}
which reproduces \eqref{eq:EnCorr}.

The dynamical data of the system is then contained in the kernels $\Kin_{\ann}(\vw,\vk)$, $\ann=d-1,1-d,\MZ$. These kernels are evaluated directly from the gravitational on-shell action. For instance, for the tensor mode
\begin{equation}\label{eq:TKernel}
\Kin_{d-1}(\vw,\vk) = \lim_{r\rightarrow\infty}\left(r^{d-1}\DPlus \Gin_{d-1}(r,\vw,\vk) + \text{c.t.} \right)\,,
\end{equation}
where we recognize $-r^{d-1}\DPlus \Gin_{d-1}(r,\vw,\vk)$ as the canonical conjugate momentum of the minimally coupled scalar. In this expression, we also included the gravitational counterterms, required to render the limit finite. 

Similarly, for the vector and scalar perturbations:
\begin{equation}\label{eq:SVKernels}
\begin{split}
\Kin_{1-d}(\vw,\vk) &= \lim_{r\rightarrow\infty}\left(\frac{1}{r^{d-1}}\DPlus \Gin_{1-d}(r,\vw,\vk)\right)\,, \\ 
 \frac{\ns\vk^2\,\rH^{2-d}}{(d-2)^2}\KSound(\vw,\vk) &= \lim_{r\rightarrow \infty}\left(\frac{1}{r^{d-3}}\DPlus\Gin_{\MZ}(r,\vw,\vk)\right)\,,
\end{split}
\end{equation}
where the peculiar factors in the evaluation of $\KSound(\vw,\vk)$ have their origin in the fact that the dilaton coupling in \eqref{eq:EOMZ} involves not only a change in the powers of $r^{\ann}$ but also the inclusion of a non-trivial function $\Lk(r)$. 

Notice that, unlike the tensor modes, the evaluation of the kernels for the vector and scalar perturbations is immediately finite and requires no counterterms. This reflects the earlier comment about the need to quantize these fields with Neumann boundary conditions.

\subsection{Gradient expansion}
So far, our analysis has been exact at the given order in the amplitude expansion of the perturbations. However, in order to evaluate the kernels $\Kin_{\ann}(\vw,\vk)$, we must solve the equations of motion \eqref{eq:EOMT}, \eqref{eq:EOMX}, and \eqref{eq:EOMZ}. 

In general, there is no closed-form solution to these equations. However, since we are interested in constructing the hydrodynamic effective action, we solve the equations order by order in the hydrodynamic limit:
\begin{equation}\label{eq:dimlessFM}
\mq \equiv \frac{|\vk|}{\rH}\ll 1\,, \qquad \mw \equiv \frac{\vw}{\rH}\ll1\,.
\end{equation}
Following \cite{He:2021jna,He:2022jnc}, it is convenient to parameterize any of the three bulk-to-boundary propagators as:
\begin{equation}\label{eq:GinExp}
\Gin_{\ann}(r,\vw,\vk) = \exp\Bigg(\sum_{\substack{m,n=0\\ m+n\geq 1}}^{\infty}(-i)^{m}\mw^m\mq^{2n}\Mser{\ann}{m,2n}(r)\Bigg)\,.
\end{equation}
The term with $m=n=0$ is absent by normalization. For the tensor mode, this together with the vanishing of the functions $\Mser{\ann}{m,2n}$ at the boundary enforces the normalization \eqref{eq:InBdyCond}. For the vector and scalar modes, the same normalization holds after the subtraction of the counterterms.

The functions $\Mser{\ann}{m,2n}(r)$ can be computed by solving the corresponding equations of motion order by order in the gradient expansion. The concrete expressions are summarized in Appendix \ref{App:GravSol2}. 

With these solutions, the kernels are evaluated order by order in the gradient expansion. For the sound mode, in terms of the dimensionless variables \eqref{eq:dimlessFM}, one finds
\begin{equation}\label{eq:SoundKernel}
\begin{split}
 \KSound(\omega,k) &= -\mw^2 + \frac{\mq^2}{d-1} + \ns\mq^2 \Gamma_{\text{s}}(\omega,k)\,, \\ 
 \Gamma_{\text{s}}(\omega,k) &= -i\mw + \Dfn{d-1}{2,0}(1)\mw^2 + \frac{d-3}{(d-1)(d-2)}\mq^2\,.
\end{split}
\end{equation}
Here $\Gamma_{\text{s}}$ is given to second order in the gradient expansion, and the constant $\Dfn{d-1}{2,0}(1)$ is defined in Appendix \ref{App:GravSol2}. The corresponding expressions for the tensor and vector kernels are given in \eqref{eq:DesKernel}.

The hydrodynamic modes are the zeroes of the kernels associated with the moduli. The condition $\KSound(\vw,\vk)=0$ gives the dispersion relation of sound, while $\Kin_{1-d}(\vw,\vk)=0$ gives the dispersion relation of shear diffusion. In contrast, the tensor kernel $\Kin_{d-1}(\vw,\vk)$ multiplies the sources $\JoT$ and, in the gradient expansion, it contributes only terms analytic in frequency and momentum.

\section{Beyond Gaussian dynamics: cubic interactions}\label{sec:qubicInt}
Let us now turn our attention to non-Gaussian interactions. We divide this into two distinct problems: the calculation of the gravitational vertices, and the evaluation of the corresponding Witten diagrams. 

The basic technology for the evaluation of Witten diagrams, both contact and exchange, in the context of grSK geometries was developed in \cite{Jana:2020vyx,Loganayagam:2022zmq}. The main ingredients needed for these calculations are the ingoing bulk-to-boundary propagators $\Gin_{\ann}(r,\vw,\vk)$, as well as the corresponding outgoing propagators \eqref{eq:GoutDef}, which enter the solutions \eqref{eq:SolT}, \eqref{eq:XSol} and \eqref{eq:ZSol}.

Just as at the Gaussian level, the higher-order contributions to the hydrodynamic effective action are highly constrained by the requirements of unitarity and the KMS condition. As we anticipated in Section~\ref{sec:backgeo}, these constraints are easier to understand in the advanced/retarded basis \eqref{eq:FPBasis}. In this basis, the requirements of unitarity and KMS imply, in particular, that all contributions to the effective action of the form
\begin{equation}\label{eq:NoFFFPPP}
\begin{split}
&I_{\text{FF}\cdots \text{F}}(k_1,k_2, \cdots, k_n)\JF(k_1)\JF(k_2)\cdots \JF(k_n)\,, \\
&I_{\text{PP}\cdots \text{P}}(k_1,k_2, \cdots, k_n)\JP(k_1)\JP(k_2)\cdots \JP(k_n)
\end{split}
\end{equation}
vanish identically.\footnote{These are the weak forms of the two conditions. In the time domain, unitarity implies the stronger statement that a correlation function vanishes whenever the operator at the latest time is a difference operator, and the KMS condition implies the analogous statement for the operator at the earliest time \cite{Haehl:2016pec,Haehl:2016uah,Ammon:2025vod}. In the frequency domain, these stronger statements become conditions on the analytic structure of the coefficient functions, and they are not tested by the vanishing of the terms \eqref{eq:NoFFFPPP}. In this paper, unitarity and the KMS condition refer to their weak forms.} Furthermore, the remaining non-vanishing contributions are not all independent since they are related by the higher-order generalization of the fluctuation-dissipation theorem, as such, it suffices to consider contributions where $N_{\text{F}}\geq N_{\text{P}}$, where $N_{\text{F/P}}$ is the number of contributions from the retarded (F) and advanced (P) fields, respectively.

Concretely, at cubic order, we will have contributions to the effective action of the form
\begin{equation}\label{eq:S3WIF}
\begin{split}
\frac{1}{\ceff}\SWIF^{(3)} = \frac{1}{2}\int_{k_1,k_2,k_3}&(2\pi)^d\delta^{(d)}(k_1+k_2+k_3)\\
&\times\Big[\left(1-e^{\beta\vw_1}\right)C(k_1|k_2,k_3)\,\Op_{\ann_1}^{\text{P}}(k_1)\,\Op_{\ann_2}^{\text{F}}(k_2)\,\Op_{\ann_3}^{\text{F}}(k_3)\\
&\quad-\left(1-e^{-\beta\vw_1}\right)\widetilde{C}(k_1|k_2,k_3)\,\Op_{\ann_1}^{\text{F}}(k_1)\,\Op_{\ann_2}^{\text{P}}(k_2)\,\Op_{\ann_3}^{\text{P}}(k_3)\Big]\,,
\end{split}
\end{equation}
where the sum over the species $\ann_i$ of the three legs is understood, and $\Op_{\ann}$ stands for the source $\JoT$ of a tensor leg and for the moduli $\PoX$ and $\PoZ$ of the vector and scalar legs. The functions $C$ and $\widetilde{C}$ depend on the species of the legs, which we do not write explicitly, and they are symmetric under the exchange of the second and third legs, $(k_2,\ann_2)\leftrightarrow(k_3,\ann_3)$; the factor of $1/2$ is the corresponding symmetry factor. We extracted the factors $\left(1-e^{\pm\beta\vw_1}\right)$ since, as we shall see in Section~\ref{sec:WittenEval}, they arise directly from the evaluation of the Witten diagrams on the grSK geometry.

It is important to notice that \eqref{eq:S3WIF} is written in terms of the moduli, and not in terms of the sources of the dual operators. The functions $C$ and $\widetilde{C}$ are therefore the cubic vertices of the influence functional and, just as the kernels of the Gaussian action, they are regular in the gradient expansion. The hydrodynamic poles appear instead in the correlation functions of the moduli, or of the stress tensor. At tree level, these correlators are obtained by attaching to each vector and scalar leg of a vertex the Gaussian propagator of the corresponding modulus. As we noticed in Section~\ref{sec:GaussAct}, these propagators are inverse kernels, see e.g. \eqref{eq:ZRetCorr}, and they are singular at the dispersion relations $\Kin_{1-d}=0$ and $\KSound=0$. A tensor leg enters through its source, and the vertex gives directly its contribution to the correlators of the tensor components of the stress tensor.

The main goal of this paper will be the calculation of the functions $C$ directly in terms of Witten diagrams, and their comparison with the predictions of hydrodynamics.

\bigbreak
\noindent \textbf{Fields and harmonics in the cubic vertices.} In Section~\ref{sec:backgeo} the dependence on the boundary coordinates was carried by the harmonics, and the fields depend only on the radial coordinate and on $(\vw,\vk)$. In the cubic vertices it is more convenient to move the plane wave $e^{-i\vw v+i\vk\cdot\vx}$ from the harmonic to the field, so that the fields are functions of all the bulk coordinates and the harmonics reduce to constant polarization tensors. Every derivative in a vertex then acts on a single field, and the vertices can be written in terms of the time-reversal structures $\partial_v$ and $\DPlus$ of the orbit space, together with spatial derivatives $\partial_i$. In this way we avoid the descendant harmonics \eqref{eq:HarDes} and additional momentum labels carried by the harmonics.

\subsection{Interaction vertices from the gravitational action}\label{sec:Vertices}
To compute the gravitational vertices, we expand the Einstein--Hilbert action, together with the Gibbons--Hawking boundary term, in terms of linearized perturbations of the metric and retain its cubic order contribution. As discussed in Section~\ref{sec:backgeo}, the linearized metric perturbations can be decomposed, according to how they transform under $SO(d-2)$, into three distinct sectors (tensor, vector and scalar), which are then expanded in tensor, vector and scalar $SO(d-2)$ harmonics, respectively. The cubic order action can then be expressed as a sum of contributions coming from all possible combinations of these three sectors, and we name each contribution a vertex. Such an organization is particularly useful because it allows us to isolate the individual components of the WIF corresponding to interactions among different hydrodynamic modes, for example, the scalar–scalar–vector vertex describes the coupling of two sound modes to a shear mode. Although the procedure mentioned above is conceptually straightforward, repackaging the cubic order contribution to the action into these harmonic sectors and their corresponding designer scalars requires a lengthy calculation. The main ingredients of this calculation, along with the details essential to their implementation, are summarized in Appendix \ref{App:IntVert}.

In what follows, we describe the ten distinct contributions to the cubic order action, arranged by the number of tensor, vector and scalar perturbations involved. For the ease of writing, we will omit the explicit integrals $\int dr$ and $\int_\dq$ \footnote{As introduced in \eqref{eq:SINotation}.} and denote the different cubic order contributions to the action as densities $L_{\mathbbm{a}\mathbbm{b}\mathbbm{c}}$, where $\mathbbm{a}, \mathbbm{b}, \mathbbm{c}$ denote the type of perturbation. Therefore, we write \footnote{We have absorbed the measure factors into the definition of $L_{\mathbbm{a}\mathbbm{b}\mathbbm{c}}$. In the sum in \eqref{eq:VarSgrav}, each combination of sectors is counted only once. We order the labels as $T$, $V$, $S$, so the tensor sector always comes first, then the vector sector, then the scalar sector. For instance, the contribution with one perturbation from each sector appears only as $L_{TVS}$; orderings such as $L_{TSV}$ or $L_{SVT}$ do not appear separately in this section. We accounted for these multiplicity factors while computing the vertices in our Mathematica code. The sum therefore runs over the ten distinct combinations $TTT$, $TTV$, $TVV$, $TTS$, $TVS$, $TSS$, $VVV$, $VVS$, $VSS$ and $SSS$.}:
\begin{align}\label{eq:VarSgrav}
    \delta^{(3)} S_{\text{grav.}} = \frac{1}{16\pi G_N}\int dr\int_\dq \left(\sum_{\mathbbm{a}, \mathbbm{b}, \mathbbm{c}\,\in\{T, V, S\}}L_{\mathbbm{a} \mathbbm{b} \mathbbm{c}}\right)+ \text{counterterms}\,.
\end{align}

Before presenting the explicit form of the interaction vertices, we comment briefly on their structure and introduce our notation. Each vertex consists of two parts: a dynamical piece, built from the fields and their derivatives, and a kinematic factor, formed by contractions of the planar harmonics. 

The dynamical part organizes itself according to the time-reversal symmetry of the orbit space, as discussed in Section~\ref{sec:backgeo} (see also \cite{Ghosh:2020lel} for details), and we observe the appearance of the following types of structures:
\begin{align} \label{eq:VerDynStruc}
    \K{A}{B} &\equiv (\mathbb{D}_+ A)(\mathbb{D}_+ B) \pm (\partial_v A)(\partial_v B),
    \\
    \M{A}{B} &\equiv (\partial_v A)(\DPlus B) \pm (\partial_v B)(\DPlus A)\,.
\end{align}
Here $A$ and $B$ denote any two fields, of either even or odd parity, chosen so that each structure is invariant under time-reversal. 

The kinematic factor is constructed out of the planar harmonics and, as a consequence of the symmetry of the black brane under spatial $SO(d-1)$ rotations,  all spatial indices carried by the harmonics are either contracted among themselves or with derivatives of fields. The maximum order of the derivatives is dictated by the gravitational dynamics, up to the choice of field variables used to define the designer scalars. Furthermore, the requirement that the vector and tensor harmonics are transverse (follows from carrying a representation of the little group $SO(d-2)$, as explained in Appendix \ref{App:Har}) prohibits contracting a harmonic with the spatial derivative of a field carrying the same momentum label.

\subsubsection*{Tensor--Tensor--Tensor Vertex}
The simplest vertex corresponds to the interaction of three tensor perturbations. Its simplicity is attributed to the fact that it involves a single gauge invariant tensor mode $\Phi^{\dq}$ and the tensor structures allowed in its kinematical part are highly constrained by symmetries. Concretely, only two types of tensor structures appear:
\begin{align}
    \TTT_{(1)}(\dq_1,\dq_2,\dq_3)&= \mathbb{T}^{\dq_1\,ij}\,\mathbb{T}^{\dq_2\,k}_{i}\,\mathbb{T}^{\dq_3}_{jk}\,, 
    \\
    \TTT_{(2)\,ij}(\dq_1,\dq_2,\dq_3)&= \mathbb{T}^{\dq_1\,kl}\,\mathbb{T}^{\dq_2}_{\,jk}\,\mathbb{T}^{\dq_3}_{\,il} + \frac{1}{2}\mathbb{T}^{\dq_1}_{\,ij}\,\mathbb{T}^{\dq_2\,kl}\,\mathbb{T}^{\dq_3}_{kl}\,.
\end{align}
The bulk interaction vertex takes the following form:
\begin{align}\label{eq:TTT-Vert}
    L_{TTT} &= \frac{3\,r^{d-3}}{f(r)} \Phi^{\dq_1} \left(\Km{\Phi^{\dq_2}}{\Phi^{\dq_3}}+f(r) (\partial_l \Phi^{\dq_2}) (\partial^l \Phi^{\dq_3})\right) \TTT_{(1)}(\dq_1,\dq_2,\dq_3) \nonumber
    \\
    &+ 3\, r^{d-3} \, \Phi^{\dq_1} (\partial^i \Phi^{\dq_2}) (\partial^j \Phi^{\dq_3})\, \TTT_{(2)\,ij}(\dq_1,\dq_2,\dq_3)\,.
\end{align}
As the tensor mode $\Phi^{\dq}$ is parity even, the appearance of $\Km{\Phi^{\dq_2}}{\Phi^{\dq_3}}$ and not $\M{\Phi^{\dq_2}}{\Phi^{\dq_3}}$ supports that the structure of this vertex is manifestly time-reversal invariant. 

In addition to the bulk vertex, we also obtain a boundary term:
\begin{align}\label{eq:TTT-Bdy}
    L_{TTT}^{\text{bdy}}&=\left(d+(d-2)f(r)\right) r^{d} \, \Phi^{\dq_1}\Phi^{\dq_2}\Phi^{\dq_3} \,\TTT_{(1)}(\dq_1,\dq_2,\dq_3)\,.
\end{align}
This term is not needed for the evaluation of the Witten diagrams. Instead, it captures a cubic contribution to the ideal fluid action, i.e., the free energy of the dual thermal state.

\subsubsection*{Tensor--Tensor--Vector Vertex}
In the contribution to the cubic order action arising from the interaction of two tensor modes and a single vector mode, we obtain two distinct tensor structures, given by
\begin{align}
    \TTV_{(1)\,j}(\dq_1,\dq_2,\dq_3)&= \Th^{\dq_1}_{jk} \, \Th^{\dq_2\,ik}\, \Vh^{\dq_3}_{i}\,,
    \\
    \TTV_{(2)\,i}(\dq_1,\dq_2,\dq_3)&= -\frac{1}{2}\Th^{\dq_1}_{jk} \, \Th^{\dq_2\,jk}\, \Vh^{\dq_3}_{i}\,,
\end{align}
and write the bulk interaction vertex as:
\begingroup
\small
\begin{align}\label{eq:TTV-Vert}
    L_{TTV}&=\frac{6}{r^2 f(r)}\left[\Phi^{\dq_1}\Mm{\Phi^{\dq_2}}{\partial^j X^{\dq_3}}\,\TTV_{(1)\,j}(\dq_1,\dq_2,\dq_3)+(\partial^i\Phi^{\dq_1}) \Mm{\Phi^{\dq_2}}{X^{\dq_3}}\,\TTV_{(2)\,i}(\dq_1,\dq_2,\dq_3)\right]\,.
\end{align}
\endgroup
Interestingly, only the structure $\Mm{A}{B}$ appears here, which contains a single parity-odd $\partial_v$ derivative. This is nevertheless consistent with time-reversal symmetry: the vertex also contains exactly one vector mode, which is itself parity odd, so the two odd factors combine to make the vertex as a whole time-reversal invariant.
\subsubsection*{Tensor--Vector--Vector Vertex}
In the contribution to the cubic order action coming from the interaction of two vector perturbations and a tensor perturbation, it is easy to see that there exist three types of tensor structures, given by:
\begin{align}
    \TVV_{(1)}(\dq_1,\dq_2,\dq_3)&= \frac{1}{2}\mathbb{T}^{\dq_1\,ij} \, \mathbb{V}^{\dq_2}_{i}\, \mathbb{V}^{\dq_3}_{j}\,,
    \\
     \TVV_{(2)\,ij}(\dq_1,\dq_2,\dq_3)&= -\mathbb{T}^{\dq_1}_{ki} \, \mathbb{V}^{\dq_2\,k}\, \mathbb{V}^{\dq_3}_{j}\,,
     \\
    \TVV_{(3)\,ij}(\dq_1,\dq_2,\dq_3)&= -\frac{1}{2}\mathbb{T}^{\dq_1}_{ij} \, \mathbb{V}^{\dq_2}_{k}\, \mathbb{V}^{\dq_3\,k}\,.
\end{align}
As there are two vector modes present in this vertex, whose product is even under time-reversal, we obtain structures of the type $\Km{A}{B}$ in the dynamical part of this vertex as anticipated from the discussion of symmetries of orbit space, 

\begingroup
\small
\begin{align}\label{eq:TVV-Vert}
    L_{TVV}&=\frac{6}{r^{d+1}\,f(r)} \left[\left((\partial^2\Phi^{\dq_1}) \Km{X^{\dq_2}}{X^{\dq_3}}-\Phi^{\dq_1}\Km{\partial_k X^{\dq_2}}{\partial^k X^{\dq_3}} \right.\right. \nonumber
    \\
    &\quad
    +\left. 2 (\partial^2 X^{\dq_3}) \Km{\Phi^{\dq_1}}{{X^{\dq_2}}}-f(r) \Phi^{\dq_1} (\partial^2 X^{\dq_2} )(\partial^2 X^{\dq_3})\right)\TVV_{(1)}(\dq_1,\dq_2,\dq_3) \nonumber
    \\
    &\quad
    + \left. (\partial^j\Phi^{\dq_1})\Km{X^{\dq_2}}{\partial^i X^{\dq_3}}\,\TVV_{(2)\,ij}(\dq_1,\dq_2,\dq_3)+\Phi^{\dq_1}\Km{\partial^i X^{\dq_2}}{\partial^j X^{\dq_3}}\,\TVV_{(3)\,ij}(\dq_1,\dq_2,\dq_3)\right]\,,
\end{align}
\endgroup
here and in the rest of the calculations we have used the shorthand notation $\partial^2 \equiv \partial^k\partial_k$. As in the case of the TTT vertex, we also obtain a boundary contribution to the action as,
        \begin{align}\label{eq:TVV-Bdy}
        L^{\text{bdy}}_{TVV}&= -12(d-1)\,r^{2-d} \Phi^{\dq_1} (\mathbb{D}_{+}X^{\dq_2}) (\mathbb{D}_{+}X^{\dq_3}) \, \TVV_{(1)}(\dq_1,\dq_2,\dq_3)\,,
        \end{align}
which is irrelevant for the evaluation of Witten diagrams.
\subsubsection*{Vector--Vector--Vector Vertex}
The interaction vertex corresponding to three vector modes takes a particularly simple form. It is evident that only one tensor structure in the kinematical part that can be formed by contracting the vector harmonics:
\begin{align}
    \VVV_{(1)\,i}(\dq_1,\dq_2,\dq_3)&= \Vh^{\dq_1\,j}\,\Vh^{\dq_3}_{j}\,\Vh^{\dq_2}_{i}\,.
\end{align}
Since the collective parity of the three vector modes is odd, the dynamical part of this vertex organizes itself into the structure of the type $\Mm{A}{B}$. The bulk interaction vertex then takes the following form:
\begin{align}\label{eq:VVV-Vert}
    L_{VVV}&=\frac{6}{r^{2d}\,f(r)} \left(\partial^2 X^{\dq_1}\right)\Mm{X^{\dq_2}}{\partial^i X^{\dq_3}} \, \VVV_{(1)\,i}(\dq_1,\dq_2,\dq_3)\,.
\end{align}
\subsubsection*{Vector--Vector--Scalar Vertex}
While discussing the scalar perturbations in Section~\ref{sec:backgeo}, we already mentioned that they are the most complicated ones among all. The difficulty in handling them manifests itself in the computation of interaction vertices involving scalar modes. In the calculation of the vector--vector--scalar vertex, we notice that only two structures appear in the kinematical part which are now less constrained by spatial rotation symmetry than in the computations of previous vertices. The tensor structures are:
\begin{align}
    \VVS_{(1)}(\dq_1,\dq_2,\dq_3)&= \Sh^{\dq_1}\Vh^{\dq_2}_{i}\,\Vh^{\dq_3\,i}\,,
    \\
    \VVS_{(2)\,ij}(\dq_1,\dq_2,\dq_3)&= \Sh^{\dq_1}\Vh^{\dq_2}_{i}\,\Vh^{\dq_3}_{j}\,.  
\end{align}
 Since there is no spatial index to contract with in the scalar harmonics, the number of allowed terms in the dynamical part also increases drastically. The vertex is still organized by the time-reversal invariance however we almost lose the ability of writing its form in terms of structures like $\K{A}{B}$ and $\M{A}{B}$ as we did earlier. The bulk interaction vertex works out as follows:
\begingroup
\small
\begin{align}\label{eq:VVS-Vert}
    &L_{VVS}
    \nonumber
    \\
    &=\frac{3(d-1)\,r^{-2d}}{f(r)^2}\VVS_{(1)}(\dq_1,\dq_2,\dq_3)
    \Bigg[2 \left(d-4\right) \,r^{3}\,f\left(r\right)^2 \PhW^{\dq_1} \left(\mathbb{D}_{+} X^{\dq_2}\right) \left(\mathbb{D}_{+} X^{\dq_3}\right) \nonumber
        \\
        &+ r^{2} \,f\left(r\right)\left(\PhE^{\dq_1} -\frac{1}{2}d \left(d-2\right)\, r \left(1-f\left(r\right)\right)\PhW^{\dq_1}\right) \Km{X^{\dq_2}}{X^{\dq_3}}  \nonumber
        \\
        &+2\, r\, \left(\partial_v \PhO^{\dq_1}\right) \left(\partial_v X^{\dq_2}\right) \left(\partial_v X^{\dq_3}\right) + r\,\left(\left(\mathbb{D}_{+} \PhE^{\dq_1}\right)-\frac{1}{2} d\, r\, \left(1+f\left(r\right)\right) \left(\mathbb{D}_{+} \PhW^{\dq_1}\right)\right)\Km{X^{\dq_2}}{X^{\dq_3}}  \nonumber
        \\
        &+2\,r\,\left(\mathbb{D}_{+}\PhW^{\dq_1}\right) \left(\left(d-2\right)\,r\,f\left(r\right)\,\left(\mathbb{D}_{+} X^{\dq_2}\right) \left( \mathbb{D}_{+} X^{\dq_3}\right)-\left(\partial_v \mathbb{D}_{+} X^{\dq_2}\right) \left(\partial_v X^{\dq_3}\right)\right)\nonumber
        \\
        &-r\,\left(2\,\left(\partial_v \PhE^{\dq_1}\right)+d\,r\left(1-f\left(r\right)\right)\left(\partial_v \PhW^{\dq_1}\right)\right)\left(\mathbb{D}_{+} X^{\dq_2}\right)\left(\partial_v X^{\dq_3}\right)\nonumber
        \\
        &+ 2\,r\left( \left(d-4\right)\,r\,f\left(r\right)\, \PhW^{\dq_1}\left(\mathbb{D}_{+} X^{\dq_2}\right)+\left(\partial_v \PhW^{\dq_1}\right)\left(\partial_v X^{\dq_2}\right) \right) \left(\partial_v^2 X^{\dq_3}\right)\nonumber
        \\
        &+\frac{2}{\left(d-1\right)} \left(\PhO^{\dq_1} \left(\mathbb{D}_{+} X^{\dq_2}\right) \left(\partial^2 \partial_v X^{\dq_3}\right)-\left(\partial_j \PhO^{\dq_1}\right)\left(\partial_v X^{\dq_2}\right) \left(\partial^j \mathbb{D}_{+} X^{\dq_3}\right)\right)\nonumber
        \\&-\frac{2}{\left(d-1\right)}\left(\PhE^{\dq_1}\Kp{X^{\dq_2}}{\partial^2 X^{\dq_3}}-r\,f\left(r\right)\,\PhW^{\dq_1} \Km{X^{\dq_2}}{\partial^2 X^{\dq_3}}+\frac{1}{2} \PhE^{\dq_1} \Kp{\partial_j X^{\dq_2}}{\partial^j X^{\dq_3}}\right)\nonumber
        \\
        & +r\,f\left(r\right)\,\PhW^{\dq_1}\left(2\left(\parv X^{\dq_2} \right) \left(\pipi\parv X^{\dq_3} \right)+\left(\partial_j \parv X^{\dq_2}\right) \left(\partial^j \parv X^{\dq_3}\right)\right)\nonumber
        \\
        &+2\left(\frac{1}{\left(d-1\right)}-\left(d-3\right)\right)\, r^{2}\,f\left(r\right)^2 \PhW^{\dq_1} \left(\mathbb{D}_{+} X^{\dq_2}\right) \left(\partial^2 X^{\dq_3}\right)+ \frac{\left(d-3\right)}{\left(d-1\right)}\,r\,f\left(r\right)^2\PhW^{\dq_1} \left(\partial^2 X^{\dq_2}\right)\left(\partial^2 X^{\dq_3}\right)  \nonumber
        \\
        &-\frac{2\,r\,f\left(r\right)}{\left(d-1\right)} \,\left( \left(d-2\right)\left(\mathbb{D}_{+}\PhW^{\dq_1}\right)\left(\mathbb{D}_{+} X^{\dq_2}\right)+\left(\partial_v\PhW^{\dq_1}\right)\left(\partial_v X^{\dq_2}\right)\right) \left(\partial^2 X^{\dq_3}\right)
        \Bigg] \nonumber
        \\
        &+\frac{3\,r^{-2d}}{f(r)^2} \VVS_{(2)\,ij}(\dq_1,\dq_2,\dq_3) 
        \nonumber
        \\
        \times &\Bigg[\PhE^{\dq_1} \Kp{\partial^j X^{\dq_2}}{\partial^i X^{\dq_3}}-\left(2 \PhO^{\dq_1} \left(\partial^i \DPlus X^{\dq_3}\right) + (d-1) \,r\, f\left(r\right) \PhW^{\dq_1}\left(\partial^i \parv X^{\dq_3}\right) \right)\left(\partial^j \parv X^{\dq_2}\right)\Bigg]
    \end{align}
\endgroup
The fact that more terms appear with the tensor structure of first kind than the second is also a manifestation of lack of constraints presented by spatial rotations.
\subsubsection*{Vector--Scalar--Scalar Vertex}
Compared with the vector--vector--scalar vertex, the replacement of a second vector mode by a scalar mode further reduces the tensor structures to only one:
\begin{align}
    \VSS_{(1)\,i}(\dq_1,\dq_2,\dq_3)&= \Vh^{\dq_1}_{i}\Sh^{\dq_2}\,\Sh^{\dq_3}\,.
\end{align}
Surprisingly, the dynamical part cleanly organizes in parity even terms and we obtain the bulk interaction vertex as:
\begingroup
\small
\begin{align}\label{eq:VSS-Vert}
    &L_{VSS}
    \nonumber
    \\
    &=\frac{3 (d -1)}{f(r)^2} r^{1-2d}( \VSS_{(1)\,i}(\dq_1,\dq_2,\dq_3)\,\partial^i\PhE^{\dq_2}) \left(\Mp{X^{\dq_1}}{\PhW^{\dq_3}}-\,r\,f(r)\left(\partial_v X^{\dq_1}\right)\PhW^{\dq_3} \right) \nonumber
    \\
    &-\frac{6(d-2)}{f(r)^2}r^{1-2d}(\VSS_{(1)\,i}(\dq_1,\dq_2,\dq_3) \, \partial^i\PhO^{\dq_2}) \left(\Kp{X^{\dq_1}}{\PhW^{\dq_3}}-f(r) \left(\partial^2 X^{\dq_1}\right)\PhW^{\dq_3}+\frac{(d-3)}{(d-2)}\left(\partial_v^2 X^{\dq_1}\right)\PhW^{\dq_3} \right)\nonumber
    \\
    &-\frac{6}{f(r)^2}r^{-2d}(\VSS_{(1)\,i}(\dq_1,\dq_2,\dq_3) \, \partial^i\PhO^{\dq_2}) \left(\left(\partial^2 X^{\dq_1}\right)\PhE^{\dq_3}-r\,\left(d-1\right) \left(\DPlus X^{\dq_1}\right)\PhE^{\dq_3}\right)  \nonumber
    \\
    &+\frac{3}{f(r)^2}r^{1-2d}(\VSS_{(1)\,i}(\dq_1,\dq_2,\dq_3) \,\partial^i\PhW^{\dq_2}) \left((d-3) \Mp{X^{\dq_1}}{\PhE^{\dq_3}}-(d-1)(d-2)\,r\,f(r) \Mp{X^{\dq_1}}{\PhW^{\dq_3}} \right. \nonumber
    \\
    &\left.+(f(r)(d^2-d-4)-d(d-3))\,r\,(\mathbb{D}_{+} X^{\dq_1}) \PhO^{\dq_3}\right)\,.
\end{align}
\endgroup

\subsubsection*{Scalar--Scalar--Scalar Vertex}
The interaction vertex coupling three scalar modes comes with only one possibility of the tensor structure in the kinematical part:
\begin{align}
    \SSS_{(1)}(\dq_1,\dq_2,\dq_3)&= \Sh^{\dq_1}\Sh^{\dq_2}\,\Sh^{\dq_3}\,.
\end{align}
It is clear that the specific form of the scalar--scalar--scalar vertex cannot be inferred (even approximately) by looking at the kinematical term. We find that the interaction vertex contains numerous terms allowed by symmetries with no particular organization scheme. It is given by,
\begingroup
\small
\begin{align}\label{eq:SSS-Vert}
&L_{SSS}
\nonumber
\\
&=\frac{3 \left(d-1\right)\,r^{1-2d} }{f\left(r\right)^3}\SSS_{(1)}(\dq_1,\dq_2,\dq_3)\Bigg[\frac{1}{2} d\left(d-2\right)\, r^2\, f\left(r\right)\,\left(f\left(r\right)-1\right) \PhO^{\dq_1}\PhO^{\dq_2}\PhW^{\dq_3}
\nonumber
\\
&-\frac{1}{2}\,r^2\, f\left(r\right)\, \left(\left(d-1\right)\left(d-2\right)f\left(r\right)-d\,f\left(r\right)-d\left(d-2\right)\right) \PhE^{\dq_1}\PhE^{\dq_2}\PhW^{\dq_3}
\nonumber
\\
&+ \frac{1}{2}\,r^3\,f\left(r\right)^2\, \left(d-2\right) \left(\left(2 d^2-8 d+9\right)f\left(r\right)-d\left(d-1\right)\right) \PhW^{\dq_1}\PhW^{\dq_2}\PhE^{\dq_3}
\nonumber
\\
&-\frac{1}{12} \,r^4\,f\left(r\right)^3\,d\left(d-2\right)\left(3\left(d-1\right)\left(d-2\right)f\left(r\right)-\left(d-1\right)\left(d+6\right)+12\right) \PhW^{\dq_1}\PhW^{\dq_2}\PhW^{\dq_3}
\nonumber
\\
&+\PhE^{\dq_1} \PhE^{\dq_2} \left(\partial_v\PhO^{\dq_3}\right)
-\left(\PhE^{\dq_1} \PhE^{\dq_2}-\PhO^{\dq_1} \PhO^{\dq_2}\right) \left(\mathbb{D}_{+}\PhE^{\dq_3}+r\, f\left(r\right)\,\PhE^{\dq_3}-\frac{1}{2}\,d\,r\left(f\left(r\right)+1\right)\mathbb{D}_{+} \PhW^{\dq_3}\right)
\nonumber
\\
&+ \left(\left(d\,r-\left(d-1\right)\,r\,f\left(r\right)\right)\PhE^{\dq_1} \PhO^{\dq_2} \left(\partial_v\PhW^{\dq_3}\right)-3\left(d-2\right)\,r\,f\left(r\right)\PhE^{\dq_1} \left(\partial_v\PhO^{\dq_2}\right)\PhW^{\dq_3}\right)
\nonumber
\\
&+\frac{1}{2}\,r^2\, f\left(r\right)\, \left(d\left(3 - d + d \,f\left(r\right)\right)+\left(d+1\right)\left(d-4\right) f\left(r\right) \right)\PhW^{\dq_1} \PhW^{\dq_2} \left(\partial_v \PhO^{\dq_3}\right)
\nonumber
\\
&+\left(d-1\right) r\, f\left(r\right)\, \left(\PhE^{\dq_1}-\frac{1}{2}\,r\,f\left(r\right)\,\left(d-2\right)\PhW^{\dq_1}\right)\PhW^{\dq_2}\left(\mathbb{D}_{+}\PhE^{\dq_3}\right)
\nonumber
\\
&-\frac{1}{2} \,r^2\,f\left(r\right)\,\left(\left(d+1\right)\left(d-2\right)f\left(r\right)+d\left(d-1\right)\right) \PhE^{\dq_1}\PhW^{\dq_2} \left(\mathbb{D}_{+}\PhW^{\dq_3}\right)
\nonumber
\\
&-\frac{1}{4} \,r^3\,f\left(r\right)^2\, d\left(d-2\right) \left(\left(d-5\right)f\left(r\right)-\left(3d-7\right)\right) \PhW^{\dq_1}\PhW^{\dq_2} \left(\mathbb{D}_{+}\PhW^{\dq_3}\right)
\nonumber
\\
&+f\left(r\right) \left(\frac{\left(d-3\right)}{\left(d-1\right)}\PhE^{\dq_1}\left(\partial_i\partial^i\PhE^{\dq_2}\right) \PhW^{\dq_3}-\PhE^{\dq_1}\left(\partial_i\PhE^{\dq_2}\right)\left( \partial^i\PhW^{\dq_3}\right)\right)
\nonumber
\\
&- r\,f\left(r\right)^2\,\left(\left(d-2\right)\PhW^{\dq_1}\left(\partial_i \partial^i\PhW^{\dq_2}\right)\PhE^{\dq_3}- \left(d-3\right)\PhW^{\dq_1} \left(\partial_i\PhW^{\dq_2}\right)\left(\partial^i\PhE^{\dq_3}\right)\right)
\nonumber
\\
&-r^2\,f\left(r\right)^3\, \left(d-2\right)^2 \left(\partial_i\PhW^{\dq_1}\right) \left(\partial^i\PhW^{\dq_2}\right)\PhW^{\dq_3} -\frac{2\left(d-2\right)}{\left(d-1\right)}\,f\left(r\right)\, \PhO^{\dq_1}\left(\partial_i \partial^i \PhO^{\dq_2}\right)\PhW^{\dq_3}
\nonumber
\\
&- f\left(r\right)\, \left(\partial_i\PhO^{\dq_1}\right)\left(\partial^i \PhO^{\dq_2}\right)\PhW^{\dq_3}-r\, f\left(r\right)\, \left(\left(d-4\right)\left(\partial_v\PhW^{\dq_1}\right)\left(\mathbb{D}_{+}\PhW^{\dq_2}\right)\PhO^{\dq_3}+2\left(d-3\right)\PhW^{\dq_1}\left(\partial_v\mathbb{D}_{+}\PhW^{\dq_2}\right)\PhO^{\dq_3}\right)
\nonumber
\\
&-\,r\,f\left(r\right)\, \left(d-3\right) \PhW^{\dq_1} \Kp{\PhW^{\dq_2}}{\PhE^{\dq_3}} -\frac{1}{2} \,r\,f\left(r\right)\, \left(d-2\right)\PhE^{\dq_1}\Kp{\PhW^{\dq_2}}{\PhW^{\dq_3}} + \PhO^{\dq_1}\Mm{\PhE^{\dq_2}}{\PhW^{\dq_3}}
\nonumber
\\
&+ \left(d-2\right)^2\, r^2\,f\left(r\right)^2\, \PhW^{\dq_1} \left(\partial_v\PhW^{\dq_2}\right) \left(\partial_v\PhW^{\dq_3}\right)+\frac{1}{2} d\left(d-3\right) \,r^2\,f\left(r\right)^2\,\PhW^{\dq_1} \left(\mathbb{D}_{+}\PhW^{\dq_2}\right) \left(\mathbb{D}_{+}\PhW^{\dq_3}\right) \Bigg]
\end{align}
\endgroup
\subsubsection*{Tensor--Scalar--Scalar Vertex}
The coupling a tensor mode with two scalar modes severely constrains the kinematical structure of this vertex. In particular, since the tensor harmonics have spatial indices which should be contracted following the symmetries of the problem, we find 
\begin{align}
    \TSS_{(1)\,ij}(\dq_1,\dq_2,\dq_3)&= \Sh^{\dq_1}\,\Sh^{\dq_2}\Th^{\dq_3}_{ij}\,.
\end{align}
The interaction vertex is organized as,
    \begingroup
    \begin{align}\label{eq:TSS-Vert}
    L_{TSS}&=\frac{3 \,r^{-d-1}}{ f\left(r\right)^2} \TSS_{(1)\,ij}(\dq_1,\dq_2,\dq_3)\,\Phi^{\dq_3} \left[\left(\partial^i\PhE^{\dq_1}\right)\left(\partial^j\PhE^{\dq_2}\right)-\left(\partial^i\PhO^{\dq_1}\right)\left(\partial^j\PhO^{\dq_2}\right)\right. 
    \nonumber
    \\
    &\left.-\left(d-1\right)\,r\,f\left(r\right)\left(\partial^i\PhW^{\dq_1}\right)\left(\partial^j\PhE^{\dq_2}\right) +\frac{1}{2}\left(d-1\right)\left(d-2\right)\,r^2f\left(r\right)^2\,\left(\partial^i\PhW^{\dq_1}\right)\left(\partial^j\PhW^{\dq_2}\right)\right]
    \end{align}
    \endgroup
\subsubsection*{Tensor--Tensor--Scalar Vertex}
Two tensor modes interacting with a single scalar mode admit only one tensor structure, in which the two tensor harmonics are contracted with each other:
\begin{align}
    \TTS_{(1)}(\dq_1,\dq_2,\dq_3)&= \Th^{\dq_1}_{ij}\,\Th^{\dq_2\,ij}\Sh^{\dq_3}\,.
\end{align}
In terms of this structure, the vertex reads
    \begingroup
    \small
    \begin{align}\label{eq:TTS-Vert}
        &L_{TTS}
        \nonumber
        \\
        &=\frac{3}{4\, r f\left(r\right) }\TTS_{(1)}(\dq_1,\dq_2,\dq_3) \Bigg[\left( d\left(2-d\left(d-3\right)\right) + \left(d-2\right)\left(8+d\left(d-5\right)\right) f\left(r\right) \right) r^2 f\left(r\right)  \, \Phi^{\dq_1}\Phi^{\dq_2} \, \PhW^{\dq_3}\nonumber
        \\
        &- \left(8f\left(r\right)+d\left(d-5\right)\left(1+f\left(r\right)\right)\right)r\, \Phi^{\dq_1}\Phi^{\dq_2} \left(\mathbb{D}_{+}\PhW^{\dq_3}\right) -4\, \Phi^{\dq_1}\left(f\left(r\right) \left(\partial_i \partial^i\Phi^{\dq_2}\right)-\left(\partial_v^2 \Phi^{\dq_2}\right)\right) \PhW^{\dq_3} \nonumber
        \\
        &-4\left(\mathbb{D}_{+}\Phi^{\dq_1}\right) \left(\left(d^2+2f\left(r\right)-d\left(3+f\left(r\right)\right)\right)r\, \Phi^{\dq_2}\PhW^{\dq_3}+ \left(d-2\right)\Phi^{\dq_2}\left(\mathbb{D}_{+}\PhW^{\dq_3}\right)+\frac{\left(d-3\right)}{2}\left(\mathbb{D}_{+}\Phi^{\dq_2}\right) \, \PhW^{\dq_3}\right) \nonumber
        \\
        &+2\left(d-1\right)\Phi^{\dq_1} \left(rf\left(r\right)\Phi^{\dq_2}\PhE^{\dq_3}+\Phi^{\dq_2}\left(\mathbb{D}_{+}\PhE^{\dq_3}\right)+2\, \left(\mathbb{D}_{+}\Phi^{\dq_2}\right) \PhE^{\dq_3}\right) \nonumber
        \\
        &+\frac{2}{ r f\left(r\right)} \left(\Kp{\Phi^{\dq_1}}{\Phi^{\dq_2}}\PhE^{\dq_3}+2\, \Phi^{\dq_2}\Kp{\Phi^{\dq_1}}{\PhE^{\dq_3}}\right)\nonumber
        \\
        &-\frac{4}{r f\left(r\right)} \left(\mathbb{D}_{+}\Phi^{\dq_1}\right)\left(\partial_v\Phi^{\dq_2}\right)  \PhO^{\dq_3}-\frac{2}{ r f\left(r\right)} \Phi^{\dq_1} \left(4 \left(\mathbb{D}_{+}\Phi^{\dq_2}\right)+ d\left(f\left(r\right)-1\right)\,r\,\Phi^{\dq_2} \right)\left(\partial_v\PhO^{\dq_3}\right)
        \Bigg]
    \end{align}
    \endgroup
\subsubsection*{Tensor--Vector--Scalar Vertex}
The vertex which couples a tensor, a vector and a scalar mode also admits a single tensor structure, in which the vector harmonic is contracted with one index of the tensor harmonic:
\begin{align}
    \TVS_{(1)}(\dq_1,\dq_2,\dq_3)&= \Th^{\dq_1}_{ij}\,\Vh^{\dq_2\,i}\Sh^{\dq_3}\,.
\end{align}
Correspondingly, the vertex reads
\begingroup
\small
\begin{align}\label{eq:TVS-Vert}
        L_{TVS}&=\frac{6}{f(r)^2} \,r^{-1-d}\,\TVS_{(1)}(\dq_1,\dq_2,\dq_3)\bigg[
        \frac{1}{2}\,d(d-3)\,r^{2}\,f(r)(1-f(r))
        \Phi^{\dq_1}(\partial_v X^{\dq_2})(\partial^j\PhW^{\dq_3})\nonumber
        \\
        &+\Phi^{\dq_1}
        \left(
        2\,\partial_v^2X^{\dq_2}
        -f(r)(\partial^2X^{\dq_2})
        -d\,r(1-f(r))(\mathbb{D}_{+}X^{\dq_2})
        \right)
        (\partial^j\PhO^{\dq_3})\nonumber
        \\
        &-\Phi^{\dq_1}
        \left(
        (\mathbb{D}_{+}\partial_vX^{\dq_2})
        (\partial^j\PhE^{\dq_3}
        -r\,f(r)\partial^j\PhW^{\dq_3})
        \right)
        +(\partial_vX^{\dq_2})
        \left[
        \mathbb{D}_{+}
        \left(
        \Phi^{\dq_1}
        (\partial^j\PhE^{\dq_3}
        -(d-2)\,r\,f(r)\,\partial^j\PhW^{\dq_3})
        \right)
        \right]
        \bigg]
\end{align}
\endgroup
\subsection{Evaluation of Witten diagrams in the hydrodynamic limit}\label{sec:WittenEval}
In this section we describe how the cubic vertices of the previous section are converted into the functions $C$ and $\widetilde{C}$ of \eqref{eq:S3WIF}. The rules for the evaluation of Witten diagrams on the grSK geometry were developed in \cite{Jana:2020vyx,Loganayagam:2022zmq}, and they were applied to the cubic couplings of hydrodynamic modes induced by a Chern-Simons term in \cite{Rangamani:2023mok}. Here we review these rules and adapt them to the gravitational vertices. The scope of this work is limited to the leading non-gaussian contributions to the fluid action, which is captured entirely in terms of contact diagrams. Contributions to higher orders also involve exchange diagrams, which require the bulk-to-bulk propagator constructed in \cite{Loganayagam:2022zmq}, and which we leave for future work.

\bigbreak
\noindent \textbf{General form of a vertex.} Let $\Phi_{\ann_i}(r,k_i)$ denote a generic field of species $\ann_i$, i.e. any of the fields $\{\Phi_{\sigma},X_{\alpha},\MZ\}$, with $k=(\vw,\vk)$. The scalar vertices of the previous section are written in terms of $\PhE$, $\PhO$ and $\PhW$. We keep them in this form, since the relations \eqref{eq:ThetaField} and \eqref{eq:Zfield} between these fields and the designer scalar $\MZ$ are differential operators, and their explicit use would considerably lengthen the vertices. In the evaluation of the Witten diagrams, however, these relations are employed, so that every scalar leg is ultimately expressed in terms of the solution \eqref{eq:ZSol}. With this understanding, we return to fields which depend only on the radial coordinate. The derivatives of each field are then replaced by the frequency and momentum of its leg, $\partial_v\rightarrow-i\vw$ and $\partial_i\rightarrow ik_i$, and the integral of the product of the three plane waves over the boundary directions enforces the conservation of frequency and momentum. Every term of the cubic action is then of the form\footnote{The vertices $L_{abc}$ of the previous section are defined as the third variation of the action. The cubic term of the action, which is the quantity that enters the influence functional, is therefore $S_{\text{grav.}}^{(3)}=\frac{1}{3!}\,\delta^{(3)}S_{\text{grav.}}$.}
\begin{equation}\label{eq:GenVertex}
\begin{split}
\frac{1}{\ceff}\,S_{\text{grav.}}^{(3)} \supset \oint dr\int_{k_1,k_2,k_3}&(2\pi)^d\delta^{(d)}(k_1+k_2+k_3)\,\mW(k_1,k_2,k_3)\\
&\times\mathfrak{v}(r)\,\big[\mathcal{D}_1\Phi_{\ann_1}(r,k_1)\big]\big[\mathcal{D}_2\Phi_{\ann_2}(r,k_2)\big]\big[\mathcal{D}_3\Phi_{\ann_3}(r,k_3)\big]\,.
\end{split}
\end{equation}
In this expression $\mW(k_1,k_2,k_3)$ is the form factor which results from the contraction of the harmonics and of the spatial derivatives. It depends on the polarizations and on the momenta of the three legs. The function $\mathfrak{v}(r)$ is a rational function of $r$ and $f(r)$. Finally, the $\mathcal{D}_i$ are differential operators in the radial coordinate, built from $\DPlus$ and $\partial_v=-i\vw$. For the scalar legs, they include the operators of \eqref{eq:ThetaField} and \eqref{eq:Zfield}, which also depend on $\Lk(r)$. The radial integral runs along the grSK contour of Fig.~\ref{fig:grSK}.

\bigbreak
\noindent \textbf{Solutions in the advanced/retarded basis.} As we saw in Section~\ref{sec:backgeo}, the solutions for the three types of perturbations, \eqref{eq:SolT}, \eqref{eq:XSol} and \eqref{eq:ZSol}, take the same form in this basis. The retarded source or modulus $\Op_{\text{F}}$ is carried by the ingoing propagator $\Gin_{\ann}$, while the advanced one, $\Op_{\text{P}}$, is carried by the outgoing propagator \eqref{eq:GoutDef}, where $\Op$ stands for the source $\JoT$ or for the moduli $\PoX$ and $\PoZ$. In what follows we write the propagators as functions of the coordinate $\zeta$ and of $k=(\vw,\vk)$, and we denote by $\bar{k}=(-\vw,\vk)$ the frequency-reversed momentum, so that $\Gout_{\ann}(\zeta,k) = e^{-\beta\vw\zeta}\,\Gin_{\ann}(\zeta,\bar{k})$. As we noticed below \eqref{eq:GoutDef}, the ingoing propagator is analytic along the grSK contour. In terms of the coordinate $\zeta$, this property translates into the periodicity
\begin{equation}\label{eq:GinPeriod}
\Gin_{\ann}(\zeta+1,k) = \Gin_{\ann}(\zeta,k)\,.
\end{equation}
The only function in the solutions which takes different values on the two sheets is therefore the factor $e^{-\beta\vw\zeta}$ carried by the outgoing propagator. Following \cite{Loganayagam:2022zmq}, we shall refer to this factor as the radial Boltzmann weight.

In the explicit evaluation of the diagrams we employ the function $\zeta(r)$ introduced in Section~\ref{sec:backgeo}, defined by \eqref{eq:grSKsol} and \eqref{eq:ZBdy}. For the discussion below, however, only its behavior near the horizon is relevant:
\begin{equation}\label{eq:ZetaHorizon}
\zeta(r) \simeq \frac{1}{2\pi i}\log\left(r-\rH\right)\,,\qquad e^{-\beta\vw\zeta}\simeq \left(r-\rH\right)^{\frac{i\beta\vw}{2\pi}}\,.
\end{equation}
The function $\zeta(r)$ thus has a logarithmic branch point at the horizon with unit monodromy, in agreement with \eqref{eq:ZBdy}.

\bigbreak
\noindent \textbf{Reduction to a single copy of the exterior.} The contour of Fig.~\ref{fig:grSK} runs from the boundary at $\Re(\zeta)=0$ to the horizon, and then back to the boundary at $\Re(\zeta)=1$. For an integrand $\mathfrak{I}(\zeta)$ which is regular at the horizon, the contour integral then reduces to the integral of a discontinuity over a single copy of the exterior of the black brane \cite{Jana:2020vyx,Loganayagam:2022zmq}:
\begin{equation}\label{eq:ContourDisc}
\oint dr\,\mathfrak{I}(\zeta) = \int_{\rH}^{\infty}dr\,\Big[\mathfrak{I}(\zeta+1)-\mathfrak{I}(\zeta)\Big]\,.
\end{equation}
Let us now insert the solutions \eqref{eq:SolT}, \eqref{eq:XSol} and \eqref{eq:ZSol} into the vertex \eqref{eq:GenVertex} and collect the terms with a given assignment of the labels F and P. Because of the periodicity \eqref{eq:GinPeriod}, the discontinuity in \eqref{eq:ContourDisc} acts only on the radial Boltzmann weights. For the term with an advanced field on the first leg and retarded fields on the other two, the coefficient of $\Op_{\ann_1}^{\text{P}}(k_1)\Op_{\ann_2}^{\text{F}}(k_2)\Op_{\ann_3}^{\text{F}}(k_3)$ in \eqref{eq:GenVertex} is
\begin{equation}\label{eq:IFFPInt}
\left(1-e^{\beta\vw_1}\right)\mW\int_{\rH}^{\infty}dr\,\mathfrak{v}(r)\big[\mathcal{D}_1e^{-\beta\vw_1\zeta}\Gin_{\ann_1}(\zeta,\bar{k}_1)\big]\big[\mathcal{D}_2\Gin_{\ann_2}(\zeta,k_2)\big]\big[\mathcal{D}_3\Gin_{\ann_3}(\zeta,k_3)\big]\,,
\end{equation}
and, for the term with a retarded field on the first leg and advanced fields on the other two, the coefficient of $\Op_{\ann_1}^{\text{F}}(k_1)\Op_{\ann_2}^{\text{P}}(k_2)\Op_{\ann_3}^{\text{P}}(k_3)$ is
\begin{equation}\label{eq:IPPFInt}
-\left(1-e^{-\beta\vw_1}\right)\mW\int_{\rH}^{\infty}dr\,\mathfrak{v}(r)\big[\mathcal{D}_1\Gin_{\ann_1}(\zeta,k_1)\big]\big[\mathcal{D}_2e^{-\beta\vw_2\zeta}\Gin_{\ann_2}(\zeta,\bar{k}_2)\big]\big[\mathcal{D}_3e^{-\beta\vw_3\zeta}\Gin_{\ann_3}(\zeta,\bar{k}_3)\big]\,,
\end{equation}
where in the prefactor we used the conservation of frequency, $\vw_2+\vw_3=-\vw_1$. The prefactors are the ones we extracted in \eqref{eq:S3WIF}. The function $\left(1-e^{\beta\vw_1}\right)C(k_1|k_2,k_3)$ is then the sum of \eqref{eq:IFFPInt} over the terms of the vertex and over all the ways of placing the advanced field at the momentum $k_1$ and the two retarded fields at the momenta $k_2$ and $k_3$, the two orderings of the latter included. The function $\widetilde{C}$ is obtained from \eqref{eq:IPPFInt} in the same way. We shall see this sum explicitly in the examples below.

The same argument shows that the terms with three retarded fields and those with three advanced fields vanish. In the first case the integrand contains no radial Boltzmann weight and it is entirely periodic. In the second case the three weights combine into $e^{-\beta(\vw_1+\vw_2+\vw_3)\zeta}=1$. This is the gravitational counterpart of the unitarity and KMS constraints discussed at the beginning of this section \cite{Jana:2020vyx}.

We notice that the propagators in \eqref{eq:IFFPInt} and \eqref{eq:IPPFInt} are normalized as in Section~\ref{sec:backgeo}, i.e. with respect to the moduli for the vector and scalar fields and with respect to the source for the tensor field. The Witten diagrams therefore give directly the vertices $C$ and $\widetilde{C}$ of the influence functional \eqref{eq:S3WIF}, without any further Legendre transform.

\bigbreak
\noindent \textbf{Derivative interactions and horizon singularities.} The identity \eqref{eq:ContourDisc} assumes an integrand which is regular at the horizon. The gravitational vertices contain derivatives of the fields and explicit inverse powers of $f(r)$, and therefore this assumption must be examined.

Let us consider first the derivatives. From \eqref{eq:grSKsol} we have $r^2f\,\partial_r = \frac{2}{i\beta}\partial_{\zeta}$, and therefore
\begin{equation}\label{eq:DPlusOut}
\DPlus\left[e^{-\beta\vw\zeta}\,\Gin_{\ann}(\zeta,\bar{k})\right] = e^{-\beta\vw\zeta}\left(r^2f\,\partial_r+i\vw\right)\Gin_{\ann}(\zeta,\bar{k})\,.
\end{equation}
The operator on the right-hand side is $\DPlus$ with the frequency reversed, as expected from the time-reversal properties of $\DPlus$ \cite{Jana:2020vyx}. Therefore $\DPlus$ and $\partial_v$, the operators in terms of which the vertices of the previous section are organized, do not generate any singular factor when they act on an outgoing propagator. This is in contrast with a bare radial derivative, which produces a factor of $1/f$ when it acts on the radial Boltzmann weight.

The explicit inverse powers of $f(r)$ in the vertices are more delicate. In some cases they are compensated by the structures \eqref{eq:VerDynStruc}. For instance, $\Km{A}{B}$ vanishes linearly in $f(r)$ at the horizon when $A$ and $B$ are both ingoing, and $\Kp{A}{B}$ does so when one of them is ingoing and the other one is outgoing. In contrast, $\Kp{A}{B}$ with two ingoing fields and $\Km{A}{B}$ with one ingoing and one outgoing field remain finite at the horizon. When the inverse powers of $f(r)$ are not compensated, the integrand has a pole at the horizon multiplied by a radial Boltzmann weight. In this case the contour integral receives, in addition to the discontinuity \eqref{eq:ContourDisc}, a contribution localized at the horizon, which arises from the part of the contour encircling $r=\rH$. The single-copy integral and the localized contribution are separately divergent, but their sum is finite \cite{Chakrabarty:2019aeu,Loganayagam:2022teq}. An explicit example of such a localized contribution for hydrodynamic modes can be found in \cite{Rangamani:2023mok}.

It is important to notice that the vanishing of the terms with three retarded fields, and of those with three advanced fields, relies on the reduction \eqref{eq:ContourDisc}, which holds for integrands regular at the horizon. For such integrands, unitarity and the KMS condition are therefore satisfied by construction. This is no longer the case when the integrand has a pole at the horizon. A term with three retarded fields then contains no radial Boltzmann weight, but the part of the contour encircling the horizon picks up the residue of the pole, which vanishes only for specific values of the coefficients of the vertex. The same holds for the terms with three advanced fields, whose radial Boltzmann weights combine into $1$. Unitarity and the KMS condition thus provide a non-trivial check of the vertices. We have verified that both conditions, in the form \eqref{eq:NoFFFPPP}, hold for all the vertices of Section~\ref{sec:Vertices}, as we describe in Appendix~\ref{App:Unitarity}.

\bigbreak
\noindent \textbf{Gradient expansion.} Formally, the integrals \eqref{eq:IFFPInt} and \eqref{eq:IPPFInt} are exact in the gradient expansion; however, in order to evaluate them we shall consider the hydrodynamic limit \eqref{eq:dimlessFM}. To this end, we insert the parameterization \eqref{eq:GinExp} of the propagators and expand the integrand order by order in powers of $\mw_i$ and $\mq_i$. The radial Boltzmann weight is expanded in the same way, since $\beta\vw = \frac{4\pi}{d}\mw$ by \eqref{eq:tempH}. At each order we are left with integrals over the exterior of the black brane of the functions $\Mser{\ann}{m,2n}$ of Appendix~\ref{App:GravSol2} and of powers of $\zeta$, weighted by $\mathfrak{v}(r)$. The prefactors $\left(1-e^{\pm\beta\vw_1}\right)$ are not expanded, since they capture the constraints of the KMS condition. As a result, at each order in the gradient expansion the functions $C$ and $\widetilde{C}$ are given by the form factor $\mW$ times a polynomial in the frequencies and momenta, whose coefficients are the cubic transport data of the plasma.

\bigbreak
\noindent \textbf{Counterterms.} Since the propagators of the vector and scalar fields grow at large $r$, the convergence of the radial integrals at the boundary must be examined for each vertex. In general, the integrals diverge, and they must be supplemented by the cubic counterterms which accompany the Dirichlet boundary conditions of the moduli, see \eqref{eq:XModLim} and \eqref{eq:ZModLim}. The form of these counterterms is known. For asymptotically AdS geometries, the divergences of the gravitational action are removed by local and covariant boundary terms, built from the induced metric on the cutoff surface \cite{Balasubramanian:1999re,deHaro:2000vlm,Skenderis:2002wp}. Since these terms are covariant, they cancel the divergences at every order in the amplitude of the perturbations, the cubic order included, up to finite local terms which define the renormalization scheme. In principle, they can therefore be expanded to cubic order in the designer scalars, in the same way as the gravitational action in Section~\ref{sec:Vertices}, and added to the vertices.

In this paper we shall not carry out this expansion, and instead we use a minimal subtraction scheme, in which the power-law divergences at the boundary are discarded without leaving a finite remainder, as in the definition of the functions of Appendix~\ref{App:GravSol2}.

We expect that this choice does not affect the physical content of the vertices, for the following reason. The counterterms are local functionals of the fields at the cutoff surface, i.e. of the data fixed at the boundary, which are the sources of the dual operators. At linear order, the sources of the vector and scalar perturbations are related to the moduli by the kernels of the Gaussian action, see \eqref{eq:SVKernels}. A cubic counterterm therefore contributes to the functions $C$ only with terms proportional to the kernels of the vector and scalar legs, multiplied by polynomials in the frequencies and momenta.

These terms vanish when the moduli satisfy their linearized equations of motion. Once the vertex is attached to the Gaussian propagators of the moduli, a term proportional to the kernel of a leg cancels the hydrodynamic pole of that leg. As the contact terms of the parameterization \eqref{eq:STParam}, such terms therefore do not contribute to the residues of the correlation functions at the hydrodynamic poles, and we shall find terms of the same form in the comparison of each example with hydrodynamics. The comparison at sixth order in Section~\ref{sec:TVVExample}, which involves the finite remainder of a divergent integral, provides a check of this argument.

\subsection{Structure of the cubic influence functional}\label{sec:CubicStructure}
Before we evaluate specific vertices, it is useful to describe the general structure of the cubic contributions to the influence functional. Each vertex contributes to \eqref{eq:S3WIF} through the assignments of the labels P and F to its legs. For a vertex with three legs of distinct species, the advanced field can be placed on any of the three legs, and the vertex thus contributes three functions $C$, one for each species of the advanced leg. The same holds for $\widetilde{C}$, with the roles of the retarded and advanced fields exchanged. Each of these functions is given by integrals over a single copy of the exterior, as in \eqref{eq:IFFPInt} and \eqref{eq:IPPFInt}.

The physical role of a vertex depends on the number of its tensor legs, since the tensor fields enter through their sources while the vector and scalar fields enter through the moduli. 
The vertices without tensor legs describe the interactions among the hydrodynamic modes. These interactions are entirely absent at the Gaussian order, where the shear and sound modes decouple. The vertices with one tensor leg are linear in the source $\JoT$. They determine the response of the tensor components of the stress tensor at quadratic order in the moduli, i.e. the nonlinear part of the constitutive relation in the tensor sector. Although these terms are analytic in the frequency and momentum of the tensor leg, they are not trivial: they are the couplings through which the hydrodynamic modes contribute to the correlators of the tensor components of the stress tensor. The vertices with two tensor legs give the response of a modulus at second order in the tensor sources. Finally, the vertex with three tensor legs involves no modulus, and in the hydrodynamic limit it only contributes contact terms.

Let us also recall the consequence of time-reversal invariance noticed in the previous sections. The vector field $X_{\alpha}$ is odd under time reversal, while the tensor and scalar fields are even. As a result, every term of a bulk vertex with an odd number of vector legs contains an odd number of derivatives $\partial_v$, where the derivative in $\PhO=\partial_v\Theta$ is included in the count. In the vertices without scalar legs this is reflected in the structures \eqref{eq:VerDynStruc}: the vertices with an odd number of vector legs are built from the structures $\mathcal{M}_{\pm}$, and those with an even number of vector legs from the structures $\mathcal{K}_{\pm}$. The vertices with scalar legs contain, in addition, terms which are not of these two forms.

\section{Examples and relations to hydrodynamic transport}\label{sec:Examples}

In what follows we do not evaluate all the vertices. Instead, we shall illustrate the procedure with four examples: the vertex $VVV$, which describes the interaction of three shear modes, the vertex $TVV$, which gives the contribution of two shear modes to the tensor components of the stress tensor, the vertex $VVS$, which describes how two shear modes source a sound mode, and the vertex $VSS$, which describes how two sound modes source a shear mode. For each of these examples we show that, at leading order in gradients, the gravitational interactions reproduce the expectation from classical hydrodynamics, up to terms that vanish once we impose the corresponding dispersion relations. Furthermore, we will see how higher orders in this expansion can be used to infer consequences for higher order transport.

\subsection{VVV: the interaction of three shear modes}\label{sec:VVVExample}
As a first example we consider the vertex $VVV$, which describes the interaction among three shear modes. We first write the corresponding Witten diagram in terms of general bulk-to-boundary propagators. We then evaluate the first two orders of its gradient expansion, and finally we compare the leading order with the prediction of hydrodynamics.

\bigbreak
\noindent \textbf{The Witten diagram.} For concreteness, we focus our attention on the PFF contribution to the influence functional. The PPF contribution is then fixed by the nonlinear generalization of the fluctuation-dissipation theorem \cite{Wang:1998wg,Haehl:2017eob}, which follows from the KMS condition together with the complex conjugation properties of the Schwinger--Keldysh correlators. In the conventions of \eqref{eq:S3WIF}, it states that $\widetilde{C}(k_1|k_2,k_3)=C(k_1|k_2,k_3)^*$ for real frequencies and momenta, and we have verified that the PPF Witten diagram of the vertex $VVV$ satisfies this relation at the two orders computed below. In the PPF term the legs $k_2$ and $k_3$ carry the advanced fields and are represented by outgoing propagators, and the Witten diagram is evaluated as the PFF term below, with the radial Boltzmann weight of frequency $-\vw_1$ in place of $\vw_1$, see \eqref{eq:SimplePoleExact}. We find that it is the complex conjugate of \eqref{eq:VVVC4} for general $d$, and of \eqref{eq:VVVC5} exactly at $d=4$ and numerically at $d=5$ and $6$. Following \eqref{eq:S3WIF}, we write this contribution as
\begin{equation}\label{eq:CubicDAA}
\begin{split}
\frac{1}{\ceff}\SWIF^{(3)}&\supset\frac{1}{2}\int_{k_1,k_2,k_3}(2\pi)^d\delta^{(d)}(k_1+k_2+k_3)\left(1-e^{\beta\vw_1}\right)C(k_1|k_2,k_3)\;\PoX_{\text{P}}(k_1)\,\PoX_{\text{F}}(k_2)\,\PoX_{\text{F}}(k_3)\,.
\end{split}
\end{equation}
The function $C$ is therefore determined by the diagram with two retarded fields and one advanced field, with the advanced field on the first leg. The factor of $1/2$ is a symmetry factor associated to the two retarded fields.

The relevant vertex for this calculation is the vertex $L_{VVV}$ of \eqref{eq:VVV-Vert}, which we express in Fourier domain as
\begin{equation}
\frac{1}{3!}L_{VVV}\rightarrow \frac{\mathfrak{M}_{\dq_1,\dq_2,\dq_3}}{r^{2d}f(r)}X_{\dq_1}\Mm{X_{\dq_2}}{X_{\dq_3}}\,,
\qquad 
\mathfrak{M}_{\dq_1,\dq_2,\dq_3} = -i\vk_{\dq_1}^2\left(\vk_{\dq_3}\cdot \Vh_{\dq_2}\right)\left(\Vh_{\dq_1}\cdot\Vh_{\dq_3}\right)\,,
\end{equation}
where, as explained at the beginning of Section~\ref{sec:qubicInt}, the harmonics are constant polarization tensors. 

From this vertex, there are six Witten diagrams of interest, corresponding to the six possible assignments of the advanced/retarded labels. Since the differential operator in the vertex is skew-symmetric under the exchange of fields, these six diagrams can be reduced into three distinct contributions:
\begin{equation}
\begin{split}
\left(1-e^{\beta\vw_1}\right)C(k_1|k_2,k_3) &= e^{\beta\vw_1}\oint \frac{dr}{r^{2d}f(r)}\left[\mathfrak{M}_{1|23}\,\Gout_{1-d}(k_1)\Mm{\Gin_{1-d}(k_2)}{\Gin_{1-d}(k_3)}\right. \\ 
&\qquad 
\left.
+\mathfrak{M}_{2|13}\,\Gin_{1-d}(k_2)\Mm{\Gout_{1-d}(k_1)}{\Gin_{1-d}(k_3)} \right.\\
&\qquad 
\left. 
+\mathfrak{M}_{3|12}\,\Gin_{1-d}(k_3)\Mm{\Gout_{1-d}(k_1)}{\Gin_{1-d}(k_2)}
\right]\,,
\end{split}
\end{equation}
where we define $\mathfrak{M}_{a|bc} =\mathfrak{M}_{abc}-\mathfrak{M}_{acb}$.

Due to the explicit factor of $\frac{1}{f(r)}$, we cannot simply reduce this contour integral into a single integral over the black hole exterior. In order to address this, it will be useful to write the action of the differential operator $\mathcal{M}_{-}$ explicitly. We distinguish two separate cases:
\begin{equation}\label{eq:WVVV1}
\begin{split}
\Mm{\Gin_{1-d}(k_2)}{\Gin_{1-d}(k_3)} &= -i\vw_2\Gin_{1-d}(k_2)\left(r^2f\partial_r \Gin_{1-d}(k_3)-i\vw_3 \Gin_{1-d}(k_3)\right) \\ 
&\qquad
+ i\vw_3\Gin_{1-d}(k_3)\left(r^2 f \partial_r\Gin_{1-d}(k_2)-i\vw_2 \Gin_{1-d}(k_2) \right)\\ 
&= -ir^2 f(r)\left(\vw_2 \Gin_{1-d}(k_2)\partial_r \Gin_{1-d}(k_3)- \vw_3 \Gin_{1-d}(k_3)\partial_r \Gin_{1-d}(k_2)\right)\,,
\end{split}
\end{equation}
and
\begin{equation}\label{eq:WVVV2}
\begin{split}
\Mm{\Gout_{1-d}(k_1)}{\Gin_{1-d}(k_2)} &= -e^{-\beta\vw_1\zeta} i\vw_1 \Gin_{1-d}(\bar{k}_1)\left(r^2 f \partial_r\Gin_{1-d}(k_2)-i\vw_2 \Gin_{1-d}(k_2) \right) \\ 
&\qquad
+i\vw_2 \Gin_{1-d}(k_2)e^{-\beta\vw_1\zeta}\left(r^2 f \partial_r\Gin_{1-d}(\bar{k}_1)+i\vw_1 \Gin_{1-d}(\bar{k}_1) \right) \\ 
&= -ir^2 f(r)e^{-\beta\vw_1\zeta}\left(\vw_1 \Gin_{1-d}(\bar{k}_1)\partial_r \Gin_{1-d}(k_2)- \vw_2 \Gin_{1-d}(k_2)\partial_r \Gin_{1-d}(\bar{k}_1)\right)\\ 
&\qquad
-2\vw_1\vw_2 e^{-\beta\vw_1\zeta}\Gin_{1-d}(\bar{k}_1)\Gin_{1-d}(k_2)\,,
\end{split}
\end{equation}
where we used the relation \eqref{eq:DPlusOut}. We see that, if the differential operator acts on two ingoing propagators, then the singularity at the horizon is canceled exactly; in this case the integral can be reduced into a single-sheet expression right away. On the other hand, in the two cases where the operator acts on an outgoing propagator, we get a term where the pole at the horizon survives.

\bigbreak
\noindent\textbf{Localized horizon contribution.} Let us take a closer look at the terms with explicit poles at $r=\rH$. The regular piece is of the form
\begin{equation}\label{eq:RegHorVVV}
F(r) = -\frac{2\vw_1\vw_2}{r^{2d}} \Gin_{1-d}(\bar{k}_1)\Gin_{1-d}(k_2)\Gin_{1-d}(k_3)\,,
\end{equation}
and another contribution of the same form but with $k_2\leftrightarrow k_3$. As explained in \cite{Loganayagam:2022teq}, these sorts of horizon singularities are regularized by the Hankel contour shown in Fig.~\ref{fig:grSK}, and produce contributions localized at the horizon. Concretely
\begin{equation}\label{eq:HorCont}
\oint \frac{dr}{f(r)}e^{-\beta\vw_1 \zeta}F(r) = \left(e^{-\beta\vw_1}-1\right)\left[\int_{\rH+\epsilon}^{\infty}\frac{dr}{f(r)}e^{-\beta\vw_1\zeta}F(r) + \frac{\rH^2F(\rH)}{2i\vw_1}e^{-\beta\vw_1\zeta(\rH+\epsilon)}\right]\,,
\end{equation}
where the first term in the bracket is just the single-sheet integral with an explicit regulator at the horizon, while the second term is the localized contribution. Near the horizon the radial Boltzmann weight in this term behaves as $\epsilon^{\frac{i\beta\vw_1}{2\pi}}$, see \eqref{eq:ZetaHorizon}. In the limit $\epsilon\rightarrow 0$, the divergent contribution from the integral is completely compensated by the localized contribution.

We remark that this analysis is exact in the gradient expansion, and that the horizon contribution remains well-defined at small frequencies. In particular, the term of $\vw_1^{-1}$ reduces the order at which this term contributes in the expansion. This distinguishes the horizon contribution from the other parts of the Witten diagram. 
\bigbreak
\noindent \textbf{Gradient expansion.} In order to evaluate the radial integral explicitly, we employ the gradient expansion and, in particular, the solutions described in Appendix~\ref{App:GravSol2}. The contribution to the influence functional then admits an expansion of the form
\begin{equation}
C(k_1|k_2,k_3) = C^{(4)}(k_1|k_2,k_3)+ C^{(5)}(k_1|k_2,k_3) + \cdots\,,
\end{equation}
where we recall that the form factor contributes to order $|\vk|^3$ while the differential operator does so at order $\vw^1$. For simplicity, we will evaluate only the first two contributions in this expansion, which are governed by propagators of the form $\Gin_{1-d}\sim 1 - i\mw \Mser{1-d}{1,0}$. We notice that, at leading order, the contribution of the form \eqref{eq:WVVV1} vanishes identically while only the second term in \eqref{eq:WVVV2} survives; as we just saw, this term is precisely the one which produces a horizon contribution. Furthermore, in \eqref{eq:HorCont}, the localized term contributes at one order less than the single-sheet integral, therefore $C^{(4)}$ is entirely captured by the term localized at the horizon. Explicitly
\begin{equation}\label{eq:VVVC4}
\begin{split}
C^{(4)}(k_1|k_2,k_3) &= i\rH^{2-2d}\left[\vw_3\mathfrak{M}_{2|13} + \vw_2\mathfrak{M}_{3|12}\right]\\ 
&= 
i\rH^{2-2d}\left[\vw_3\left(\mathfrak{M}_{213}-\mathfrak{M}_{231}\right) + \vw_2\left(\mathfrak{M}_{312}-\mathfrak{M}_{321}\right)\right] \\ 
&=
\rH^{2-2d}\left[\vw_3 \vk_2^2\left(\vk_2\cdot\Vh_{3}\right)\left(\Vh_{1}\cdot\Vh_{2}\right)
+\vw_2\vk_3^2\left(\vk_3\cdot\Vh_{2}\right)\left(\Vh_{1}\cdot\Vh_{3}\right)\right. \\ 
&\quad 
\left. 
+\left(\Vh_{2}\cdot\Vh_{3}\right)\left(\vk_2\cdot\Vh_{1}\right)\left(\vw_2\vk_3^2-\vw_3\vk_2^2\right)
\right]\,.
\end{split}
\end{equation}

Next, let us compute $C^{(5)}$. We notice that, at this order in the gradient expansion, $\Mm{\Gin_{1-d}(k_2)}{\Gin_{1-d}(k_3)}$ vanishes identically. Therefore, the only non-trivial contributions are of the form
\begin{equation}
\Gin_{1-d}(k_3)\Mm{\Gout_{1-d}(k_1)}{\Gin_{1-d}(k_2)} = -2\vw_2\vw_1\left(\frac{r^2f(r)}{\rH}\partial_r\Mser{1-d}{1,0} +1\right)\,,
\end{equation}
in addition to the localized horizon contribution expanded to next order in gradients, which is
\begin{equation}
\begin{split}
i\vw_2\rH^{2-2d}\, e^{-\beta\vw_1\zeta(\rH+\epsilon)}\, \Gin_{1-d}(\bar{k}_1)\Gin_{1-d}(k_2)\Gin_{1-d}(k_3)\Big|_{r=\rH} & \\
= \rH^{1-2d}&\left[-2\vw_1\vw_2\Mser{1-d}{1,0}(1) -i\beta\rH\,\vw_1\vw_2\,\zeta(\rH+\epsilon)\right] \,,
\end{split}
\end{equation}
where we employ frequency conservation, $\vw_1+\vw_2+\vw_3=0$, to simplify this expression. The first term is a finite localized contribution while the second is a logarithmic divergence at the horizon, since $\zeta(\rH+\epsilon)\simeq\frac{1}{2\pi i}\log\epsilon$. As explained in \cite{Loganayagam:2022teq}, this divergence exactly cancels against the divergence of the integral.

 Therefore, the total contribution to this order in the gradient expansion is
\begin{equation}
\begin{split}
C^{(5)}(k_1|k_2,k_3) &= 
-2\vw_1\left[\vw_3\mathfrak{M}_{2|13}+\vw_2\mathfrak{M}_{3|12}\right]\left\{\int_{\rH+\epsilon}^{\infty}\frac{dr}{r^{2d}f(r)}\left(\frac{r^2f(r)}{\rH}\partial_r\Mser{1-d}{1,0}+1\right)\right.\\
&\hspace{4.5cm}\left.
+\rH^{1-2d}\left(\Mser{1-d}{1,0}(1)+\frac{i\beta\rH}{2}\zeta(\rH+\epsilon)\right)\right\}\\ 
&=
2i\vw_1\rH^{2d-2}C^{(4)}(k_1|k_2,k_3)\left\{\int_{\rH+\epsilon}^{\infty}\frac{dr}{r^{2d}f(r)}\left(\frac{r^2f(r)}{\rH}\partial_r\Mser{1-d}{1,0}+1\right)\right.\\
&\hspace{4.5cm}\left.
+\rH^{1-2d}\left(\Mser{1-d}{1,0}(1)+\frac{i\beta\rH}{2}\zeta(\rH+\epsilon)\right)\right\}\\ 
&=
2i\mw_1C^{(4)}(k_1|k_2,k_3)\left\{\int_{0}^{\ri_{\epsilon}}\frac{d\ri}{f(\ri)}\ri^{2d-2}\left(-f(\ri)\partial_{\ri}\Mser{1-d}{1,0}+1\right)\right.\\
&\hspace{4.5cm}\left.
+\int_0^1 \frac{d\ri}{f(\ri)}\left(1-\ri^{1-d}\right)
+\frac{i\beta\rH}{2}\zeta(\rH+\epsilon)\right\}\\ 
&= 
2i\mw_1C^{(4)}(k_1|k_2,k_3)\left\{\int_{0}^{1}\frac{d\ri}{f(\ri)}\left(\ri^{d-1}-\ri^{1-d}\right)+\int_0^{\ri_{\epsilon}} \frac{d\ri}{f(\ri)}
+\frac{i\beta\rH}{2}\zeta(\rH+\epsilon)\right\}\,,
\end{split}
\end{equation}
where $\ri=\rH/r$ and $\ri_{\epsilon}=\rH/(\rH+\epsilon)$. The second term can be evaluated exactly. It produces a vanishing contribution at the asymptotic boundary $\ri\rightarrow 0$, and a logarithmic divergence at the horizon. By \eqref{eq:grSKsol}, this term is equal to $-\frac{i\beta\rH}{2}\zeta(\rH+\epsilon)$, and therefore it cancels completely against the localized contribution, as expected. 

Let us also comment on the integrals which contain $\ri^{1-d}$. These integrals diverge as a power at the boundary $\ri\rightarrow0$, which reflects the growth of the vector propagator. They are understood with the prescription of Appendix~\ref{App:GravSol2}, where the power-law divergence is discarded without leaving a constant term; this is how the value $\Mser{1-d}{1,0}(1)$ is defined. With this prescription, in the first term we recognize the function $\Dfn{d-1}{2,0}(1)$ defined in Appendix~\ref{App:GravSol2}. In summary
\begin{equation}\label{eq:VVVC5}
C^{(5)}(k_1|k_2,k_3) = 2i\mw_1C^{(4)}(k_1|k_2,k_3)\Dfn{d-1}{2,0}(1)\,.
\end{equation}
We see that, while the leading contribution \eqref{eq:VVVC4} is entirely determined in terms of kinematic factors, the NLO contribution depends on the details of the system via the function $\Dfn{d-1}{2,0}(1)$. We shall see below that this constant is related to the second-order transport coefficient $\tau_\omega$ of the plasma.

\bigbreak
\noindent \textbf{Comparison with hydrodynamics.} Let us now compare the leading contribution \eqref{eq:VVVC4} with the prediction of hydrodynamics. Since this is the leading nontrivial order, it contains no information on the dissipative transport coefficients beyond those of the Gaussian action. The relevant term of the hydrodynamic equations is therefore the leading nonlinear term of the constitutive relation, which we now derive.

The evolution of the momentum density $\pi^i\equiv T^{0i}$ is governed by the conservation equation
\begin{equation}\label{eq:ConsEqs}
\partial_t\pi^i + \partial_j T^{ij} = 0\,,
\end{equation}
which must be supplemented with the constitutive relation for the spatial stress $T^{ij}$. At zeroth order in gradients the stress tensor is that of an ideal conformal fluid, $T^{\mu\nu} = p\left(\eta^{\mu\nu} + d\,u^{\mu}u^{\nu}\right)$, where the pressure $p$ and the velocity $u^{\mu}$ are determined by $T^{00}$ and $\pi^i$. Let us denote by $p_0=\ceff\,\rH^d$ the equilibrium pressure, see \eqref{eq:STIdeal}, and by $w_0 = d\,p_0$ the equilibrium enthalpy density. Expanding to second order in the deviations from equilibrium, $T^{00} = (d-1)p_0+\delta\varepsilon$ and $\pi^i$, one finds
\begin{equation}\label{eq:IdealConst}
T^{ij} = \delta^{ij}\left[p_0 + \frac{\delta\varepsilon}{d-1} - \frac{\pi^k\pi^k}{(d-1)\,w_0}\right] + \frac{\pi^i\pi^j}{w_0} + \cdots\,.
\end{equation}
For a shear mode, $k_i\pi^i(\vw,\vk)=0$, the energy density does not fluctuate, and the terms proportional to $\delta^{ij}$ only contribute a total gradient to \eqref{eq:ConsEqs}, which drops out of the component transverse to the momentum. Including the linear viscous stress, with shear viscosity $\eta$, the conservation equation for the shear modes becomes
\begin{equation}\label{eq:NSeq}
\partial_t\pi^i - D\,\vec{\partial}^2\pi^i + \frac{1}{w_0}\,\mathcal{P}^{ik}\partial_j\left(\pi^k\pi^j\right) = 0\,,\qquad D = \frac{\eta}{w_0} = \frac{1}{d\,\rH}\,,
\end{equation}
where $\mathcal{P}^{ik}=\delta^{ik}-\partial^i\partial^k/\vec{\partial}^2$ is the projector transverse to the momentum, and the value of the diffusion constant is the one of \cite{Policastro:2002se}. The last term is the advective term of the Navier-Stokes equation. It is important to notice that its coefficient is fixed by thermodynamics, and therefore it provides a test of the cubic vertex which involves no free parameter.

In the Schwinger--Keldysh effective theory of hydrodynamics \cite{Crossley:2015evo,Kovtun:2012rj,Jain:2020zhu}, the equation \eqref{eq:NSeq} follows from the action
\begin{equation}\label{eq:MSRAction}
S_{\text{hydro}} = -\int d^dx\;\xi_i\left(\partial_t\pi^i - D\,\vec{\partial}^2\pi^i + \frac{1}{w_0}\,\partial_j\left(\pi^i\pi^j\right)\right) + \cdots\,,
\end{equation}
where $\pi^i$ is an average field and $\xi_i$ is a difference field, known as the response field. Since the response field of the shear modes is transverse, $\partial_i\xi_i=0$, the projector can be omitted in the action, as in \cite{Kovtun:2012rj}. The terms which we omitted are of higher order in $\xi_i$, and they describe the fluctuations.

In order to compare with \eqref{eq:CubicDAA}, we need to write this action in the advanced/retarded basis. From \eqref{eq:FPBasis} we find
\begin{equation}\label{eq:ADtoFP}
\PoX_{\text{d}}(k) = \left(1-e^{\beta\vw}\right)\PoX_{\text{P}}(k)\,,\qquad \PoX_{\text{a}}(k) + \left(\nB+\frac{1}{2}\right)\PoX_{\text{d}}(k) = -\PoX_{\text{F}}(k)\,.
\end{equation}
A term of the action with one difference field and two average fields therefore translates into a term with one advanced field and two retarded fields, together with terms which contain more than one advanced field. The latter contribute to the PPF term, and we shall not need them. Accordingly, we write
\begin{equation}\label{eq:PiModuli}
\begin{split}
\xi_i(t,\vx) &= \rH^{1-d}\int_k \Vh_i\,e^{-i\vw t+i\vk\cdot\vx}\left(1-e^{\beta\vw}\right)\PoX_{\text{P}}(k)\,,\\
\pi^i(t,\vx) &= -\ceff\int_k \vk^2\,\Vh_i\,e^{-i\vw t+i\vk\cdot\vx}\,\PoX_{\text{F}}(k)\,,
\end{split}
\end{equation}
where, as above, $\Vh_i$ denotes the constant polarization vector of the harmonic, and the sum over polarizations is understood. The second expression follows from the parameterization \eqref{eq:STParam} and \eqref{eq:ADtoFP}.\footnote{Notice that \eqref{eq:STParam} gives the components of the stress tensor with lower indices, while the momentum density is $T^{0i}=-T_{0i}$.} The normalization of the first expression is fixed by the Gaussian action. Indeed, inserting \eqref{eq:PiModuli} into the quadratic part of \eqref{eq:MSRAction} we obtain
\begin{equation}\label{eq:HydroQuad}
\begin{split}
\frac{1}{\ceff}S_{\text{hydro}}^{(2)} &= \int_k\left(1-e^{-\beta\vw}\right)\vk^2\,\PoX_{\text{P}}(-k)\;\rH^{1-d}\left(-i\vw + \frac{\vk^2}{d\,\rH}\right)\PoX_{\text{F}}(k) \\
&= \int_k\left(1-e^{-\beta\vw}\right)\vk^2\,\PoX_{\text{P}}(-k)\,\Kin_{1-d}(k)\,\PoX_{\text{F}}(k)\,,
\end{split}
\end{equation}
where in the second line we recognized the kernel \eqref{eq:DesKernel} at leading order in the gradient expansion. This is precisely the vector contribution to the Gaussian action \eqref{eq:OnShell2}, written in the advanced/retarded basis with the help of \eqref{eq:ADtoFP}.

Next, we insert \eqref{eq:PiModuli} into the cubic term of \eqref{eq:MSRAction}. The derivative acts on the two retarded fields as $i(\vk_2+\vk_3)_j$, and the polarization vectors are transverse, $\vk_3\cdot\Vh_3=0$. We obtain
\begin{equation}\label{eq:HydroCubic}
\begin{split}
\frac{1}{\ceff}S_{\text{hydro}}^{(3)} &= -\frac{1}{\ceff\,w_0}\int d^dx\;\xi_i\,\partial_j\left(\pi^i\pi^j\right)\\
&= -\frac{i}{d}\,\rH^{1-2d}\int_{k_1,k_2,k_3}(2\pi)^d\delta^{(d)}(k_1+k_2+k_3)\left(1-e^{\beta\vw_1}\right)\\
&\qquad\qquad\times\vk_2^2\,\vk_3^2\left(\Vh_1\cdot\Vh_2\right)\left(\vk_2\cdot\Vh_3\right)\PoX_{\text{P}}(k_1)\,\PoX_{\text{F}}(k_2)\,\PoX_{\text{F}}(k_3)\,.
\end{split}
\end{equation}
This term is of the form \eqref{eq:CubicDAA}. Symmetrizing over the two retarded fields, we read off the hydrodynamic prediction
\begin{equation}\label{eq:CHydro}
C_{\text{hydro}}(k_1|k_2,k_3) = -\frac{i}{d}\,\rH^{1-2d}\,\vk_2^2\,\vk_3^2\left[\left(\Vh_1\cdot\Vh_2\right)\left(\vk_2\cdot\Vh_3\right) + \left(\Vh_1\cdot\Vh_3\right)\left(\vk_3\cdot\Vh_2\right)\right]\,.
\end{equation}

The result \eqref{eq:VVVC4} is not identical to \eqref{eq:CHydro}, since it depends on the frequencies of the two retarded fields. In order to compare the two expressions, we trade these frequencies for the kernels of the corresponding fields. At leading order \eqref{eq:DesKernel} gives $\Kin_{1-d}(k) = \rH^{1-d}\left(-i\vw+\frac{\vk^2}{d\,\rH}\right)$, and therefore
\begin{equation}\label{eq:FreqKernel}
\vw_n = -\frac{i\,\vk_n^2}{d\,\rH} + i\,\rH^{d-1}\,\Kin_{1-d}(k_n)\,,\qquad n=2,3\,.
\end{equation}
Inserting this relation into \eqref{eq:VVVC4}, we find
\begin{equation}\label{eq:CDecomposition}
\begin{split}
C^{(4)}(k_1|k_2,k_3) &= -\frac{i}{d}\,\rH^{1-2d}\,\vk_2^2\,\vk_3^2\left[\left(\Vh_1\cdot\Vh_2\right)\left(\vk_2\cdot\Vh_3\right) + \left(\Vh_1\cdot\Vh_3\right)\left(\vk_3\cdot\Vh_2\right)\right]\\
&\quad
+i\,\rH^{1-d}\left[\Kin_{1-d}(k_3)\,\vk_2^2\left(\vk_2\cdot\Vh_3\right)\left(\Vh_1\cdot\Vh_2\right) + \Kin_{1-d}(k_2)\,\vk_3^2\left(\vk_3\cdot\Vh_2\right)\left(\Vh_1\cdot\Vh_3\right)\right.\\
&\qquad\qquad\quad
\left.+\left(\Vh_2\cdot\Vh_3\right)\left(\vk_2\cdot\Vh_1\right)\left(\Kin_{1-d}(k_2)\,\vk_3^2-\Kin_{1-d}(k_3)\,\vk_2^2\right)\right]\\
&= C_{\text{hydro}}(k_1|k_2,k_3) + i\,\rH^{1-d}\left[\mathfrak{B}_2\,\Kin_{1-d}(k_2) + \mathfrak{B}_3\,\Kin_{1-d}(k_3)\right]\,,
\end{split}
\end{equation}
with
\begin{equation}
\begin{split}
\mathfrak{B}_2 &= \vk_3^2\left[\left(\Vh_1\cdot\Vh_3\right)\left(\vk_3\cdot\Vh_2\right) + \left(\Vh_2\cdot\Vh_3\right)\left(\vk_2\cdot\Vh_1\right)\right]\,,\\
\mathfrak{B}_3 &= \vk_2^2\left[\left(\Vh_1\cdot\Vh_2\right)\left(\vk_2\cdot\Vh_3\right) - \left(\Vh_2\cdot\Vh_3\right)\left(\vk_2\cdot\Vh_1\right)\right]\,.
\end{split}
\end{equation}
Notice that the last term of \eqref{eq:VVVC4} does not contribute to the first line of \eqref{eq:CDecomposition}, since the two terms which it contains cancel against each other.

We see that $C^{(4)}$ and $C_{\text{hydro}}$ differ only by terms proportional to the kernels of the two retarded fields. These terms vanish when the retarded fields satisfy the dispersion relation of shear diffusion, $\Kin_{1-d}(k)=0$. They are proportional to the linearized equations of motion, and therefore they modify the evolution equation of the shear modes only at higher order in the amplitude. Moreover, once the vertex is attached to the Gaussian propagators of the moduli, the kernel of a retarded leg cancels the pole of that leg, so that these terms do not contribute to the residues of the correlation functions at the poles of shear diffusion. Once we impose the dispersion relation on the retarded fields, the Witten diagram therefore reproduces the advective term of the Navier-Stokes equation, including its coefficient.

Let us also comment on the orders of the different terms. The prediction $C_{\text{hydro}}$ is of fifth order in the momenta, while $C^{(4)}$ is of fourth order in the gradient expansion. The mismatch is explained by \eqref{eq:FreqKernel}: when the retarded fields satisfy the dispersion relation, their frequencies are of second order in the momenta. In the same way, the correction \eqref{eq:VVVC5} becomes of seventh order in the momenta.

Finally, we emphasize that the comparison involves no adjustable parameter. The normalization of the cubic vertex is that of the gravitational action, and the normalization of the moduli is fixed by the Gaussian action \eqref{eq:OnShell2}. Moreover, the hydrodynamic interaction does not arise from the terms of the Witten diagram which are regular at the horizon. Instead, it arises entirely from the localized contribution in \eqref{eq:HorCont}, i.e. from the horizon, where the two copies of the exterior are glued in the grSK geometry.

\bigbreak
\noindent \textbf{Comparison at seventh order.} The correction \eqref{eq:VVVC5} depends on the system through the constant $\Dfn{d-1}{2,0}(1)$, and once the retarded fields satisfy the dispersion relation of shear diffusion it is of seventh order in the momenta. At this order the hydrodynamic prediction receives contributions from the nonlinear part of the first-order viscous stress and from the second-order transport coefficients, while the third-order terms enter only from the ninth order on. Let us first relate $\Dfn{d-1}{2,0}(1)$ to these coefficients.

The second-order constitutive relation, which we review in Section~\ref{sec:TVVExample}, contains the coefficient $\tau_\omega$ of \eqref{eq:TauOmega}. In the variable $\ri=\rH/r$ this coefficient reads
\begin{equation}
\rH\,\tau_\omega = \int_0^1\frac{d\ri}{f(\ri)}\left(\ri-\ri^{d-1}\right)\,,
\end{equation}
with $f(\ri)=1-\ri^d$. When we add this integral to the one which defines $\Dfn{d-1}{2,0}(1)$ in \eqref{eq:DfnSol}, the factor $f(\ri)$ cancels, since $\ri-\ri^{1-d}=-\ri^{1-d}f(\ri)$, and the integrand reduces to $-\ri^{1-d}$. With the prescription of Appendix~\ref{App:GravSol2} for the power-law divergence at $\ri\rightarrow0$, the integral gives $1/(d-2)$, and we find
\begin{equation}\label{eq:DeltaTauOmega}
\Dfn{d-1}{2,0}(1) = \frac{1}{d-2}-\rH\,\tau_\omega\,,\qquad C^{(5)}(k_1|k_2,k_3) = 2i\mw_1\left(\frac{1}{d-2}-\rH\,\tau_\omega\right)C^{(4)}(k_1|k_2,k_3)\,.
\end{equation}
Up to a rational term, the constant of the correction is thus the transport coefficient $\tau_\omega$.

On the hydrodynamic side, two ingredients are needed beyond the leading order. First, in the Landau frame the viscous stress satisfies $\Pi^{0i}=\Pi^{ij}u_j/u^0$, so that the relation between the velocity and the momentum density $\pi^i=T^{0i}$ receives a second-order contribution from the first-order viscous stress. Second, the normalization of the response field in \eqref{eq:PiModuli} is multiplied by a factor $\mathcal{R}(k)$, which we fix by requiring that the quadratic part of the hydrodynamic action reproduces the kernel \eqref{eq:DesKernel} to second order. Using \eqref{eq:DeltaTauOmega}, we find
\begin{equation}\label{eq:RespNorm}
\mathcal{R}(k) = 1 + i\,\Dfn{d-1}{2,0}(1)\,\mw + \frac{d-1}{d(d-2)}\,\mq^2\,,
\end{equation}
where $\mw$ is the frequency of the response field.

On the gravitational side, with the dispersion relation imposed, the seventh order in the momenta receives contributions from \eqref{eq:VVVC4}, with the frequencies of the retarded fields given by the dispersion relation $\Kin_{1-d}(k)=0$ to fourth order, from \eqref{eq:VVVC5}, and from the part of $C^{(6)}$ which is linear in the frequencies. With the transport coefficients \eqref{eq:SecondOrderTC}, the hydrodynamic prediction coincides with the Witten diagram for every tensor structure, with no adjustable parameter. We verified this agreement for general $d$, identically in $\tau_\omega$, once $\Dfn{d-1}{2,0}(1)$ is expressed through \eqref{eq:DeltaTauOmega}. The intermediate results of this comparison are collected in Appendix~\ref{App:NextOrder}.

The comparison also clarifies the role of the correction \eqref{eq:VVVC5}. At seventh order, exactly half of $C^{(5)}$ is reproduced by the term of $\mathcal{R}(k_1)$ linear in the frequency, which originates in the term of the kernel \eqref{eq:DesKernel} quadratic in the frequency. The dependence on $\tau_\omega$ of the other half, together with that of the dispersion relation, is reproduced by the coefficients $\tau_\Pi$ and $\lambda_2$ of \eqref{eq:SecondOrderTC}. The nonlinear part of the first-order viscous stress therefore does not account for $C^{(5)}$ by itself, and the seventh order of the interaction of three shear modes probes the second-order transport of the plasma, as does the sixth order of the next example.

\subsection{TVV: the tensor stress sourced by two shear modes}\label{sec:TVVExample}
As a second example we consider the vertex $TVV$, with one tensor leg and two vector legs. We follow the steps of the previous example: we first write the Witten diagram in terms of general bulk-to-boundary propagators, we then evaluate the first two orders of its gradient expansion, and finally we compare the result with the prediction of hydrodynamics.

\bigbreak
\noindent \textbf{The Witten diagram.} As in the previous example, we focus our attention on the PFF contribution to the influence functional, now with the advanced label on the source of the tensor sector. We write this contribution as
\begin{equation}\label{eq:CubicTVV}
\begin{split}
\frac{1}{\ceff}\SWIF^{(3)}&\supset\frac{1}{2}\int_{k_1,k_2,k_3}(2\pi)^d\delta^{(d)}(k_1+k_2+k_3)\left(1-e^{\beta\vw_1}\right)C_T(k_1|k_2,k_3)\;\JoT_{\text{P}}(k_1)\,\PoX_{\text{F}}(k_2)\,\PoX_{\text{F}}(k_3)\,.
\end{split}
\end{equation}
The function $C_T$ is therefore determined by the diagram in which the tensor field is advanced and the two vector fields are retarded.

The relevant vertex for this calculation is the vertex $L_{TVV}$ of \eqref{eq:TVV-Vert}, which we express in Fourier domain as
\begin{equation}\label{eq:TVVFourier}
\begin{split}
\frac{1}{3!}L_{TVV}\rightarrow \frac{1}{r^{d+1}f(r)}\Big[&\mathfrak{A}_{\dq_2,\dq_3}\,\Phi_{\dq_1}\,\Km{X_{\dq_2}}{X_{\dq_3}} - \vk_{\dq_3}^2\left(\Vh_{\dq_2}\cdot\Th_{\dq_1}\cdot\Vh_{\dq_3}\right)X_{\dq_3}\,\Km{\Phi_{\dq_1}}{X_{\dq_2}} \\
&-\frac{1}{2}f(r)\,\vk_{\dq_2}^2\,\vk_{\dq_3}^2\left(\Vh_{\dq_2}\cdot\Th_{\dq_1}\cdot\Vh_{\dq_3}\right)\Phi_{\dq_1}X_{\dq_2}X_{\dq_3}\Big]\,,
\end{split}
\end{equation}
where, as in the previous example, the harmonics are taken to be entirely constant, and $\left(\Vh_{\dq_2}\cdot\Th_{\dq_1}\cdot\Vh_{\dq_3}\right)\equiv \Vh^{\dq_2}_i\,\Th^{\dq_1}_{ij}\,\Vh^{\dq_3}_j$. The first term collects the four terms of the vertex of the form $\Phi\,\mathcal{K}_-(X,X)$, and $\mathfrak{A}_{\dq_2,\dq_3}$ is the corresponding form factor, which is bilinear in the momenta:
\begin{equation}\label{eq:TVVFormA}
\begin{split}
\mathfrak{A}_{\dq_2,\dq_3} &= \frac{1}{2}\left(\Vh_{\dq_2}\cdot\Th_{\dq_1}\cdot\Vh_{\dq_3}\right)\left(\vk_{\dq_2}\cdot\vk_{\dq_3}-\vk_{\dq_1}^2\right) + \left(\vk_{\dq_1}\cdot\Vh_{\dq_3}\right)\left(\Vh_{\dq_2}\cdot\Th_{\dq_1}\cdot\vk_{\dq_3}\right) \\
&\quad
+\frac{1}{2}\left(\Vh_{\dq_2}\cdot\Vh_{\dq_3}\right)\left(\vk_{\dq_2}\cdot\Th_{\dq_1}\cdot\vk_{\dq_3}\right)\,.
\end{split}
\end{equation}

From this vertex, there are two Witten diagrams of interest, corresponding to the two possible assignments of the retarded labels. Since the differential operator $\mathcal{K}_-$ is symmetric under the exchange of fields, we can write their sum as
\begin{equation}\label{eq:CTContour}
\begin{split}
\left(1-e^{\beta\vw_1}\right)C_T(k_1|k_2,k_3) &= e^{\beta\vw_1}\oint \frac{dr}{r^{d+1}f(r)}\left[\left(\mathfrak{A}_{23}+\mathfrak{A}_{32}\right)\Gout_{d-1}(k_1)\Km{\Gin_{1-d}(k_2)}{\Gin_{1-d}(k_3)}\right. \\
&\qquad
\left.
-\left(\Vh_2\cdot\Th_1\cdot\Vh_3\right)\vk_3^2\,\Gin_{1-d}(k_3)\Km{\Gout_{d-1}(k_1)}{\Gin_{1-d}(k_2)} \right.\\
&\qquad
\left.
-\left(\Vh_2\cdot\Th_1\cdot\Vh_3\right)\vk_2^2\,\Gin_{1-d}(k_2)\Km{\Gout_{d-1}(k_1)}{\Gin_{1-d}(k_3)} \right.\\
&\qquad
\left.
-f(r)\,\vk_2^2\,\vk_3^2\left(\Vh_2\cdot\Th_1\cdot\Vh_3\right)\Gout_{d-1}(k_1)\Gin_{1-d}(k_2)\Gin_{1-d}(k_3)
\right]\,.
\end{split}
\end{equation}
Using the conservation of momentum and the transversality of the harmonics, the form factor of the first term can be written as
\begin{equation}\label{eq:TVVFormASym}
\begin{split}
\mathfrak{A}_{23}+\mathfrak{A}_{32} &= -\left(\Vh_2\cdot\Th_1\cdot\Vh_3\right)\left(\vk_2^2+\vk_3^2+\vk_2\cdot\vk_3\right) + \left(\vk_2\cdot\Vh_3\right)\left(\Vh_2\cdot\Th_1\cdot\vk_2\right) \\
&\quad
+\left(\vk_3\cdot\Vh_2\right)\left(\Vh_3\cdot\Th_1\cdot\vk_3\right) - \left(\Vh_2\cdot\Vh_3\right)\left(\vk_2\cdot\Th_1\cdot\vk_2\right)\,.
\end{split}
\end{equation}

Just as before, it will be useful to write the action of the differential operator $\mathcal{K}_{-}$ explicitly. We distinguish two separate cases:
\begin{equation}\label{eq:KTVV1}
\begin{split}
\Km{\Gin_{1-d}(k_2)}{\Gin_{1-d}(k_3)} &= \left(r^2f\partial_r \Gin_{1-d}(k_2)-i\vw_2 \Gin_{1-d}(k_2)\right)\left(r^2f\partial_r \Gin_{1-d}(k_3)-i\vw_3 \Gin_{1-d}(k_3)\right) \\
&\qquad
+\vw_2\vw_3\,\Gin_{1-d}(k_2)\Gin_{1-d}(k_3)\\
&= r^2 f(r)\left(r^2f\,\partial_r \Gin_{1-d}(k_2)\partial_r \Gin_{1-d}(k_3) - i\vw_3 \Gin_{1-d}(k_3)\partial_r \Gin_{1-d}(k_2)\right.\\
&\qquad\qquad\quad
\left.- i\vw_2 \Gin_{1-d}(k_2)\partial_r \Gin_{1-d}(k_3)\right)\,,
\end{split}
\end{equation}
and
\begin{equation}\label{eq:KTVV2}
\begin{split}
\Km{\Gout_{d-1}(k_1)}{\Gin_{1-d}(k_2)} &= e^{-\beta\vw_1\zeta}\left(r^2 f \partial_r\Gin_{d-1}(\bar{k}_1)+i\vw_1 \Gin_{d-1}(\bar{k}_1) \right)\\
&\qquad\qquad\times\left(r^2 f \partial_r\Gin_{1-d}(k_2)-i\vw_2 \Gin_{1-d}(k_2) \right) \\
&\qquad
+\vw_1\vw_2\, e^{-\beta\vw_1\zeta}\Gin_{d-1}(\bar{k}_1)\Gin_{1-d}(k_2) \\
&= r^2 f(r)e^{-\beta\vw_1\zeta}\left(r^2f\,\partial_r\Gin_{d-1}(\bar{k}_1)\partial_r \Gin_{1-d}(k_2)\right.\\
&\qquad\qquad
\left. - i\vw_2 \Gin_{1-d}(k_2)\partial_r \Gin_{d-1}(\bar{k}_1)+i\vw_1 \Gin_{d-1}(\bar{k}_1)\partial_r \Gin_{1-d}(k_2)\right)\\
&\qquad
+2\vw_1\vw_2\, e^{-\beta\vw_1\zeta}\Gin_{d-1}(\bar{k}_1)\Gin_{1-d}(k_2)\,,
\end{split}
\end{equation}
where we used the relation \eqref{eq:DPlusOut}. The situation is the same as in the previous example. If the differential operator acts on two ingoing propagators, then the singularity at the horizon is canceled exactly, and the integral can be reduced into a single-sheet expression right away. The same is true for the last term of \eqref{eq:CTContour}, which carries an explicit factor of $f(r)$. On the other hand, in the two cases where the operator acts on the outgoing propagator, we get a term where the pole at the horizon survives.

\bigbreak
\noindent\textbf{Localized horizon contribution.} The terms with explicit poles at $r=\rH$ are of the same form as in the previous example. The regular piece is now
\begin{equation}\label{eq:RegHorTVV}
F(r) = -\frac{2\vw_1\vw_2}{r^{d+1}} \Gin_{d-1}(\bar{k}_1)\Gin_{1-d}(k_2)\Gin_{1-d}(k_3)\,,
\end{equation}
and another contribution of the same form but with $k_2\leftrightarrow k_3$. The corresponding contour integral is given by \eqref{eq:HorCont}, i.e. by the single-sheet integral with an explicit regulator at the horizon together with the localized contribution. As before, the factor of $\vw_1^{-1}$ in the localized contribution reduces the order at which it contributes in the gradient expansion.

\bigbreak
\noindent \textbf{Gradient expansion.} We now evaluate the radial integral in the gradient expansion,
\begin{equation}\label{eq:CTExpansion}
C_T(k_1|k_2,k_3) = C_T^{(3)}(k_1|k_2,k_3) + C_T^{(4)}(k_1|k_2,k_3) + \cdots\,,
\end{equation}
where we notice that the form factors are of order $|\vk|^2$, while the differential operator contributes at order $\vw^2$. As in the previous example, we evaluate only the first two contributions in this expansion, which are governed by propagators of the form $\Gin_{\ann}\sim 1 - i\mw \Mser{\ann}{1,0}$.

At leading order, the contribution of the form \eqref{eq:KTVV1} vanishes identically, while only the last term in \eqref{eq:KTVV2} survives. This is precisely the term which produces a horizon contribution. Since in \eqref{eq:HorCont} the localized term contributes at one order less than the single-sheet integral, $C_T^{(3)}$ is entirely captured by the term localized at the horizon. Explicitly
\begin{equation}\label{eq:CT3}
\begin{split}
C_T^{(3)}(k_1|k_2,k_3) &= \left(\Vh_2\cdot\Th_1\cdot\Vh_3\right)\left[\vk_3^2\,\frac{\rH^2}{2i\vw_1}\left(-\frac{2\vw_1\vw_2}{\rH^{d+1}}\right) + \vk_2^2\,\frac{\rH^2}{2i\vw_1}\left(-\frac{2\vw_1\vw_3}{\rH^{d+1}}\right)\right]\\
&= i\rH^{1-d}\left(\Vh_2\cdot\Th_1\cdot\Vh_3\right)\left(\vk_3^2\,\vw_2+\vk_2^2\,\vw_3\right)\,.
\end{split}
\end{equation}

Next, let us compute $C_T^{(4)}$. At this order there are three different contributions, which we consider in turn.

The first contribution is the last term of \eqref{eq:CTContour}. This term is regular at the horizon and it contains no derivatives, so that at this order the propagators and the radial Boltzmann weight can be replaced by one. Using \eqref{eq:ContourDisc} we find
\begin{equation}\label{eq:CT4Ext}
-\vk_2^2\,\vk_3^2\left(\Vh_2\cdot\Th_1\cdot\Vh_3\right)\int_{\rH}^{\infty}\frac{dr}{r^{d+1}} = -\frac{\rH^{-d}}{d}\,\vk_2^2\,\vk_3^2\left(\Vh_2\cdot\Th_1\cdot\Vh_3\right)\,.
\end{equation}

The second contribution arises from the terms \eqref{eq:KTVV2}. In terms of the variable $\ri=\rH/r$, the first correction to the propagators satisfies $f\,\partial_{\ri}\Mser{\ann}{1,0} = 1-\ri^{\ann}$, see \eqref{eq:MSerSol}. At this order we then find
\begin{equation}\label{eq:KTVV2Grad}
\begin{split}
&\Gin_{1-d}(k_3)\Km{\Gout_{d-1}(k_1)}{\Gin_{1-d}(k_2)} \\
&\qquad= \vw_1\vw_2\left[\left(1-\ri^{d-1}\right)\left(1-\ri^{1-d}\right) - \left(1-\ri^{d-1}\right) - \left(1-\ri^{1-d}\right) + 2\right]\\
&\qquad= 2\vw_1\vw_2\,,
\end{split}
\end{equation}
where the first three terms in the bracket are the three terms of \eqref{eq:KTVV2} which are regular at the horizon. In contrast with the previous example, these terms cancel among themselves, and only the term with the pole remains. In addition, we have the localized horizon contribution expanded to next order in gradients, which is
\begin{equation}\label{eq:CT4Loc}
\begin{split}
&i\vw_2\rH^{1-d}\, e^{-\beta\vw_1\zeta(\rH+\epsilon)}\, \Gin_{d-1}(\bar{k}_1)\Gin_{1-d}(k_2)\Gin_{1-d}(k_3)\Big|_{r=\rH} \\
&\qquad= \rH^{-d}\left[-\vw_1\vw_2\left(\Mser{d-1}{1,0}(1)+\Mser{1-d}{1,0}(1)\right) -i\beta\rH\,\vw_1\vw_2\,\zeta(\rH+\epsilon)\right] \,,
\end{split}
\end{equation}
where we employed frequency conservation. Therefore, the total contribution of the terms \eqref{eq:KTVV2} to this order in the gradient expansion is
\begin{equation}\label{eq:CT4Pole}
\begin{split}
&-2\vw_1\left(\Vh_2\cdot\Th_1\cdot\Vh_3\right)\left[\vk_3^2\,\vw_2+\vk_2^2\,\vw_3\right]\left\{\int_{\rH+\epsilon}^{\infty}\frac{dr}{r^{d+1}f(r)}\right.\\
&\hspace{3.5cm}\left.
+\rH^{-d}\left(\frac{\Mser{d-1}{1,0}(1)+\Mser{1-d}{1,0}(1)}{2}+\frac{i\beta\rH}{2}\zeta(\rH+\epsilon)\right)\right\}\\
&=
2i\mw_1C_T^{(3)}(k_1|k_2,k_3)\left\{\int_{0}^{\ri_{\epsilon}}\frac{d\ri}{f(\ri)}\ri^{d-1}+\frac{1}{2}\int_0^1 \frac{d\ri}{f(\ri)}\left(1-\ri^{d-1}\right)\right.\\
&\hspace{3.5cm}\left.
+\frac{1}{2}\int_0^1 \frac{d\ri}{f(\ri)}\left(1-\ri^{1-d}\right)
+\frac{i\beta\rH}{2}\zeta(\rH+\epsilon)\right\}\\
&=
2i\mw_1C_T^{(3)}(k_1|k_2,k_3)\left\{\frac{1}{2}\int_{0}^{1}\frac{d\ri}{f(\ri)}\left(\ri^{d-1}-\ri^{1-d}\right)+\int_0^{\ri_{\epsilon}} \frac{d\ri}{f(\ri)}
+\frac{i\beta\rH}{2}\zeta(\rH+\epsilon)\right\}\\
&= i\mw_1\,\Dfn{d-1}{2,0}(1)\,C_T^{(3)}(k_1|k_2,k_3)\,.
\end{split}
\end{equation}
The steps are the same as in the previous example. The last two terms in the third line cancel against each other, and the integrals which contain $\ri^{1-d}$ are understood with the prescription of Appendix~\ref{App:GravSol2}. This contribution is of the same form as \eqref{eq:VVVC5}, with half the coefficient.

The third contribution arises from the first term of \eqref{eq:CTContour}. Since \eqref{eq:KTVV1} is regular at the horizon, we can use \eqref{eq:ContourDisc} directly. At this order we find
\begin{equation}\label{eq:KTVV1Grad}
\begin{split}
\Gout_{d-1}(k_1)\Km{\Gin_{1-d}(k_2)}{\Gin_{1-d}(k_3)} &= \vw_2\vw_3\left[-\left(1-\ri^{1-d}\right)^2 + 2\left(1-\ri^{1-d}\right)\right]\\
&= \vw_2\vw_3\left(1-\ri^{2-2d}\right)\,,
\end{split}
\end{equation}
and therefore this contribution is
\begin{equation}\label{eq:CT4Div}
\left(\mathfrak{A}_{23}+\mathfrak{A}_{32}\right)\vw_2\vw_3\int_{\rH}^{\infty}\frac{dr}{r^{d+1}f(r)}\left(1-\ri^{2-2d}\right) = \rH^{-d}\left(\mathfrak{A}_{23}+\mathfrak{A}_{32}\right)\vw_2\vw_3\int_0^1\frac{d\ri}{f(\ri)}\left(\ri^{d-1}-\ri^{1-d}\right)\,.
\end{equation}
This integral converges at the horizon, but it diverges at the boundary as $\ri^{2-d}$. It is important to notice the difference with the previous example. There, the integrals of this kind only appeared through the value $\Mser{1-d}{1,0}(1)$, which is defined by the prescription of Appendix~\ref{App:GravSol2}. Here, in contrast, the divergence is that of the radial integral of the vertex itself. It is produced by the product of the two vector propagators, each of which grows as $r^{d-2}$ at first order in the gradient expansion. Such a divergence must be removed by the counterterms which accompany the Dirichlet boundary conditions of the vector fields, see \eqref{eq:XModLim}, together with the boundary term \eqref{eq:TVV-Bdy}. We shall not evaluate these counterterms here. Instead, we simply discard the power-law divergence, as in the prescription of Appendix~\ref{App:GravSol2}. We notice that the integrand in \eqref{eq:CT4Div} is the one which defines the function $\Dfn{d-1}{2,0}$, and therefore with this prescription the integral is equal to $\Dfn{d-1}{2,0}(1)$.

In summary
\begin{equation}\label{eq:CT4}
\begin{split}
C_T^{(4)}(k_1|k_2,k_3) &= -\frac{\rH^{-d}}{d}\,\vk_2^2\,\vk_3^2\left(\Vh_2\cdot\Th_1\cdot\Vh_3\right) + i\mw_1\,\Dfn{d-1}{2,0}(1)\,C_T^{(3)}(k_1|k_2,k_3) \\
&\quad
+ \rH^{-d}\left(\mathfrak{A}_{23}+\mathfrak{A}_{32}\right)\vw_2\vw_3\,\Dfn{d-1}{2,0}(1)\,.
\end{split}
\end{equation}
We see that, while the leading contribution \eqref{eq:CT3} is localized at the horizon, the NLO contribution contains in addition integrals over the exterior of the black brane. As in the previous example, it depends on the details of the system via the function $\Dfn{d-1}{2,0}(1)$.

\bigbreak
\noindent \textbf{Comparison with hydrodynamics.} The tensor components of the stress tensor are not conserved densities, and in hydrodynamics they are determined by the constitutive relation. According to \eqref{eq:IdealConst}, the spatial stress contains the term $\pi^i\pi^j/w_0$. Two shear modes with momenta $k_2$ and $k_3$ therefore produce a stress with momentum $k_2+k_3$, which in general has a component along the tensor harmonics. This effect is absent at the Gaussian order, where the tensor components of the stress tensor respond only to their own source.

In the influence functional this effect appears through the coupling to the tensor source. A perturbation of the boundary metric, $\eta_{ij}\rightarrow\eta_{ij}+h_{ij}$, couples to the stress tensor as $\frac{1}{2}\int d^dx\,h_{ij}T^{ij}$. On the Schwinger--Keldysh contour, the part of this coupling which involves the difference source and the average stress tensor is
\begin{equation}\label{eq:SourceCoupling}
S_{\text{hydro}} \supset \frac{1}{2}\int d^dx\,h^{\text{d}}_{ij}\,T^{ij}_{\text{a}}\,,\qquad T^{ij}_{\text{a}}\supset\frac{\pi^i\pi^j}{w_0}\,.
\end{equation}
The relations \eqref{eq:ADtoFP} hold for the sources as well. In the advanced/retarded basis we therefore write
\begin{equation}\label{eq:hSource}
h^{\text{d}}_{ij}(t,\vx) = \int_k \Th_{ij}\,e^{-i\vw t+i\vk\cdot\vx}\left(1-e^{\beta\vw}\right)\JoT_{\text{P}}(k)\,,
\end{equation}
while the momentum density is given by \eqref{eq:PiModuli}. Inserting these expressions into \eqref{eq:SourceCoupling}, we obtain
\begin{equation}\label{eq:HydroCubicT}
\begin{split}
\frac{1}{\ceff}S_{\text{hydro}}^{(3)} &= \frac{1}{2\,\ceff\,w_0}\int d^dx\;h^{\text{d}}_{ij}\,\pi^i\pi^j\\
&= \frac{\rH^{-d}}{2d}\int_{k_1,k_2,k_3}(2\pi)^d\delta^{(d)}(k_1+k_2+k_3)\left(1-e^{\beta\vw_1}\right)\\
&\qquad\qquad\times\vk_2^2\,\vk_3^2\left(\Vh_2\cdot\Th_1\cdot\Vh_3\right)\JoT_{\text{P}}(k_1)\,\PoX_{\text{F}}(k_2)\,\PoX_{\text{F}}(k_3)\,.
\end{split}
\end{equation}
This term is of the form \eqref{eq:CubicTVV}, and we read off the hydrodynamic prediction
\begin{equation}\label{eq:CHydroT}
C_{T,\text{hydro}}(k_1|k_2,k_3) = \frac{\rH^{-d}}{d}\,\vk_2^2\,\vk_3^2\,\left(\Vh_2\cdot\Th_1\cdot\Vh_3\right)\,.
\end{equation}
As in the previous example, the coefficient is fixed by thermodynamics.

Although the vertices with one tensor leg are analytic in the frequency and momentum of that leg, the coupling \eqref{eq:CubicTVV} is of physical interest: it is the coupling through which pairs of hydrodynamic modes contribute to the correlation functions of the tensor components of the stress tensor, and which is responsible for their long-time tails \cite{Kovtun:2003vj,Caron-Huot:2009kyg}.

The prediction \eqref{eq:CHydroT} is of fourth order in the momenta. In order to compare it with the Witten diagram, let us consider the leading term \eqref{eq:CT3} together with the first term of \eqref{eq:CT4}, and trade the frequencies of the two retarded fields for the corresponding kernels by means of \eqref{eq:FreqKernel}. We find
\begin{equation}\label{eq:CTDecomposition}
\begin{split}
\widehat{C}_{T}(k_1|k_2,k_3) &\equiv \left(\Vh_2\cdot\Th_1\cdot\Vh_3\right)\left[-\frac{\rH^{-d}}{d}\,\vk_2^2\,\vk_3^2 + i\,\rH^{1-d}\left(\vk_3^2\,\vw_2+\vk_2^2\,\vw_3\right)\right]\\
&= \left(\Vh_2\cdot\Th_1\cdot\Vh_3\right)\left[-\frac{\rH^{-d}}{d}\,\vk_2^2\,\vk_3^2 + \frac{2\,\rH^{-d}}{d}\,\vk_2^2\,\vk_3^2 - \vk_3^2\,\Kin_{1-d}(k_2)-\vk_2^2\,\Kin_{1-d}(k_3)\right]\\
&= C_{T,\text{hydro}}(k_1|k_2,k_3) - \left(\Vh_2\cdot\Th_1\cdot\Vh_3\right)\left[\vk_3^2\,\Kin_{1-d}(k_2)+\vk_2^2\,\Kin_{1-d}(k_3)\right]\,.
\end{split}
\end{equation}
As in the previous example, the Witten diagram reproduces the hydrodynamic prediction up to terms proportional to the linearized equations of motion of the shear modes, and the comparison involves no adjustable parameter.

The orders of the different terms are again explained by the dispersion relation. When the retarded fields satisfy it, their frequencies are of second order in the momenta. The third-order term \eqref{eq:CT3} then becomes of fourth order in the momenta, as the first term of \eqref{eq:CT4}, and their sum reduces to $C_{T,\text{hydro}}$. In the same way, the second and the third terms of \eqref{eq:CT4}, which contain two frequencies, become of sixth order in the momenta. In particular, the term in which the divergence at the boundary was discarded does not affect the comparison at this order.

It is instructive to consider the two contributions in the second line of \eqref{eq:CTDecomposition} separately. When the shear modes satisfy their dispersion relation, the integral over the exterior \eqref{eq:CT4Ext} gives $-C_{T,\text{hydro}}$, with the opposite sign to the hydrodynamic result, while the contribution \eqref{eq:CT3}, which is localized at the horizon, gives $+2\,C_{T,\text{hydro}}$. The correct constitutive relation is thus obtained only when the horizon contribution is included.

\bigbreak
\noindent \textbf{Comparison at sixth order: second-order transport.} The agreement found above involves only the ideal part of the constitutive relation, whose coefficient is fixed by thermodynamics. The next order of the comparison is more informative, since it involves the transport coefficients of the plasma. Let us now determine which terms of the hydrodynamic stress tensor contribute to $C_T$ at sixth order in the momenta, and compare them with the Witten diagram.

As for three shear modes in Section~\ref{sec:VVVExample}, the sixth order receives contributions from the nonlinear part of the first-order viscous stress and from the second-order terms with two spatial derivatives, while the third-order terms contribute only from the eighth order on. This is different for the retarded correlators of the shear modes expanded about the shear pole, where second-order and third-order transport coefficients enter at the same order in the momenta \cite{Arnold:2011ja}, since $C_T$ is a coefficient of the influence functional and it has no hydrodynamic pole.

The second-order constitutive relation of a conformal fluid dual to Einstein gravity was determined in general dimension in \cite{Haack:2008cp,Bhattacharyya:2008mz}. In the parameterization of \cite{Baier:2007ix}, the transport coefficients are
\begin{equation}\label{eq:SecondOrderTC}
\eta = \ceff\,\rH^{d-1}\,,\qquad \tau_\Pi = \frac{1}{\rH}-\tau_\omega\,,\qquad \lambda_1 = \frac{\eta}{2\rH}\,,\qquad \lambda_2 = -2\eta\,\tau_\omega\,,\qquad \lambda_3 = 0\,,
\end{equation}
where
\begin{equation}\label{eq:TauOmega}
\tau_\omega = \frac{1}{\rH}\int_1^\infty \frac{y^{d-2}-1}{y\left(y^d-1\right)}\,dy\,.
\end{equation}
At $d=4$ these values were also obtained from retarded three-point functions of the stress tensor \cite{Arnold:2011ja,Saremi:2011nh}. We insert this constitutive relation into the coupling \eqref{eq:SourceCoupling}, with the velocity $u^i=\pi^i/w_0$ of two shear modes of the form \eqref{eq:PiModuli}. When the shear modes satisfy their dispersion relation, the sixth order of the hydrodynamic prediction reads
\begin{equation}\label{eq:CHydroT6}
\begin{split}
C_{T,\text{hydro}}\Big|_{\vk^6} &= \frac{\rH^{-d-2}}{d^2}\,\vk_2^2\,\vk_3^2\left[\left(\rH\tau_\omega-\frac{1}{2}\right)\left(\mathfrak{A}_{23}+\mathfrak{A}_{32}\right)\right.\\
&\qquad\qquad\left.+\left(\Vh_2\cdot\Th_1\cdot\Vh_3\right)\left(\left(\vk_2^2+\vk_3^2\right)\left(\frac{1}{d}+\rH\tau_\omega-\frac{1}{2}\right)-\vk_2\cdot\vk_3\right)\right]\,,
\end{split}
\end{equation}
where $\mathfrak{A}_{23}+\mathfrak{A}_{32}$ is the form factor \eqref{eq:TVVFormASym}.

On the gravitational side, the sixth order receives contributions from the terms of \eqref{eq:CT4} with two frequencies, from the terms of $C_T^{(5)}$ with one frequency, and from the terms of $C_T^{(6)}$ without frequencies. In addition, the leading term \eqref{eq:CT3} contributes once its frequencies are expressed through the momenta to fourth order, by means of the dispersion relation $\Kin_{1-d}(k)=0$ with the kernel \eqref{eq:DesKernel}. We evaluated these contributions with the propagators of Appendix~\ref{App:GravSol2} to second order in the gradient expansion, with the contour prescription \eqref{eq:HorCont}, and with the prescription of Appendix~\ref{App:GravSol2} for the power-law divergences at the boundary. The details of this evaluation are given in Appendix~\ref{App:NextOrder}, where all the radial integrals are evaluated in closed form for general $d$. The result coincides with \eqref{eq:CHydroT6} for every tensor structure and identically in $d$, with the transport coefficients \eqref{eq:SecondOrderTC} and with no adjustable parameter. This includes the structure multiplied by $\mathfrak{A}_{23}+\mathfrak{A}_{32}$, to which the integral \eqref{eq:CT4Div} contributes through the finite remainder of the minimal subtraction scheme. The agreement at this order therefore supports this scheme, together with the argument on the counterterms of Section~\ref{sec:WittenEval}.

It is important to notice that this comparison can be performed for arbitrary momenta and polarizations of the three legs. This is possible because the designer scalars are invariant under linearized diffeomorphisms, and their ingoing propagators are regular at the horizon, where the grSK construction requires only continuity and no boundary condition is imposed, see \eqref{eq:InBdyCond}. In contrast, the bulk-to-boundary propagators of the shear components of the metric in radial gauge contain pure-gauge contributions which are not analytic at the horizon. For this reason, the three-point functions of \cite{Arnold:2011ja} were evaluated only in the limits of vanishing momentum or vanishing frequency of the shear modes, in which these contributions drop out. Similarly, in the partially on-shell approach of \cite{Blake:2026jue} the hydrodynamic fields are defined relative to the horizon, and boundary conditions for the metric must be imposed there.

\subsection{VVS: two shear modes sourcing a sound mode}\label{sec:VVSExample}
As a third example we consider the vertex $VVS$, with two vector legs and one scalar leg. In contrast with the previous examples, this vertex couples two different hydrodynamic modes, and it describes how a pair of shear modes sources a sound mode. The scalar leg introduces two new features. First, the vertex is written in terms of the fields $\PhE$, $\PhO$ and $\PhW$, which are related to the designer scalar $\MZ$ by the differential operators \eqref{eq:ThetaField} and \eqref{eq:Zfield}, and these operators contain the function $\Lk(r)$. Second, the vertex contains explicit factors of $1/f(r)^2$, and as a consequence the integrand of the Witten diagram has a double pole at the horizon. We follow the same steps as in the previous examples. We first write the Witten diagram in terms of general bulk-to-boundary propagators, we then show how the double pole is reduced to a simple pole, we evaluate the diagram in the gradient expansion, and finally we compare the result with the prediction of hydrodynamics.

\bigbreak
\noindent \textbf{The Witten diagram.} As before, we focus our attention on the PFF contribution to the influence functional, now with the advanced label on the scalar leg. We write this contribution as
\begin{equation}\label{eq:CubicVVS}
\frac{1}{\ceff}\SWIF^{(3)}\supset\frac{1}{2}\int_{k_1,k_2,k_3}(2\pi)^d\delta^{(d)}(k_1+k_2+k_3)\left(1-e^{\beta\vw_1}\right)C_S(k_1|k_2,k_3)\;\PoZ_{\text{P}}(k_1)\,\PoX_{\text{F}}(k_2)\,\PoX_{\text{F}}(k_3)\,,
\end{equation}
where the factor of $1/2$ is again the symmetry factor associated to the two retarded fields. The function $C_S$ is therefore determined by the diagram in which the scalar field is advanced and the two vector fields are retarded.

The relevant vertex for this calculation is the vertex $L_{VVS}$ of \eqref{eq:VVS-Vert}. As in the previous examples, we take the harmonics to be entirely constant, so that in the Fourier domain the derivatives act on the fields as $\partial_v\rightarrow-i\vw$ and $\partial_i\rightarrow i\vk_i$, with the frequency and momentum of the corresponding field. In particular, the contraction of the second kinematic structure $\VVS_{(2)\,ij}$ with the derivatives $\partial^j X^{\dq_2}\,\partial^i X^{\dq_3}$ produces the form factor $-\left(\vk_{\dq_3}\cdot\Vh_{\dq_2}\right)\left(\vk_{\dq_2}\cdot\Vh_{\dq_3}\right)$. We then express the vertex as
\begin{equation}\label{eq:VVSFourier}
\frac{1}{3!}L_{VVS}\rightarrow \frac{1}{2\,r^{2d}f(r)^2}\Big[(d-1)\left(\Vh_{\dq_2}\cdot\Vh_{\dq_3}\right)\mathfrak{L}_1 - \left(\vk_{\dq_3}\cdot\Vh_{\dq_2}\right)\left(\vk_{\dq_2}\cdot\Vh_{\dq_3}\right)\mathfrak{L}_2\Big]\,,
\end{equation}
where $\mathfrak{L}_1$ is the bracket which multiplies $\VVS_{(1)}$ in \eqref{eq:VVS-Vert}, with the replacements $\pipi X^{\dq}\rightarrow-\vk_{\dq}^2X^{\dq}$, $\left(\partial_jX^{\dq_2}\right)\left(\partial^jX^{\dq_3}\right)\rightarrow-\left(\vk_{\dq_2}\cdot\vk_{\dq_3}\right)X^{\dq_2}X^{\dq_3}$ and $\left(\partial_j\PhO^{\dq_1}\right)\left(\partial^j\,\cdot\,\right)\rightarrow-\left(\vk_{\dq_1}\cdot\vk_{\dq_3}\right)\PhO^{\dq_1}\left(\,\cdot\,\right)$, and
\begin{equation}\label{eq:VVSL2}
\mathfrak{L}_2 = \PhE^{\dq_1}\Kp{X^{\dq_2}}{X^{\dq_3}}-\left(2\,\PhO^{\dq_1}\,\DPlus X^{\dq_3} + (d-1)\,r\,f(r)\,\PhW^{\dq_1}\,\parv X^{\dq_3}\right)\parv X^{\dq_2}\,.
\end{equation}

Since the scalar field is the advanced one, it is represented by the outgoing propagator, while the two vector fields are represented by ingoing propagators. Using \eqref{eq:ZSol}, \eqref{eq:ThetaField}, \eqref{eq:Zfield} and the relation \eqref{eq:DPlusOut}, the fields of the scalar leg are
\begin{equation}\label{eq:VVSOutLeg}
\begin{split}
\PhW^{\text{out}}(k_1) &= \frac{e^{-\beta\vw_1\zeta}}{\Lk(r)}\left(r\left(r^2f\partial_r+i\vw_1\right)+\frac{\vk_1^2}{d-1}\right)\Gin_{\MZ}(\bar{k}_1)\,,\\
\PhE^{\text{out}}(k_1) &= e^{-\beta\vw_1\zeta}\left(r^2f\partial_r+i\vw_1\right)\left[\frac{r}{\Lk(r)}\left(r^2f\partial_r+i\vw_1-\frac{1}{2}r^2f'\right)\Gin_{\MZ}(\bar{k}_1)\right]\,,\\
\PhO^{\text{out}}(k_1) &= -i\vw_1\,e^{-\beta\vw_1\zeta}\,\frac{r}{\Lk(r)}\left(r^2f\partial_r+i\vw_1-\frac{1}{2}r^2f'\right)\Gin_{\MZ}(\bar{k}_1)\,,
\end{split}
\end{equation}
where $\Lk(r)$ is evaluated at the momentum $\vk_1$. From this vertex there are two Witten diagrams of interest, corresponding to the two possible assignments of the retarded labels to the vector legs. We write their sum as
\begin{equation}\label{eq:CSContour}
\begin{split}
\left(1-e^{\beta\vw_1}\right)C_S(k_1|k_2,k_3) &= e^{\beta\vw_1}\oint\frac{dr}{2\,r^{2d}f(r)^2}\Big[\\
&\qquad
(d-1)\left(\Vh_2\cdot\Vh_3\right)\Big(\mathfrak{L}_1\big[\Phi^{\text{out}}(k_1);\Gin_{1-d}(k_2),\Gin_{1-d}(k_3)\big]+\left(2\leftrightarrow3\right)\Big)\\
&\qquad
-\left(\vk_3\cdot\Vh_2\right)\left(\vk_2\cdot\Vh_3\right)\Big(\mathfrak{L}_2\big[\Phi^{\text{out}}(k_1);\Gin_{1-d}(k_2),\Gin_{1-d}(k_3)\big]\\
&\qquad\qquad
+\left(2\leftrightarrow3\right)\Big)\Big]\,,
\end{split}
\end{equation}
where the notation means that the fields $\PhE^{\dq_1}$, $\PhO^{\dq_1}$ and $\PhW^{\dq_1}$ are replaced by \eqref{eq:VVSOutLeg}, while $X^{\dq_2}$ and $X^{\dq_3}$ are replaced by the ingoing propagators in the order indicated. Accordingly, we decompose
\begin{equation}\label{eq:CSStructures}
C_S(k_1|k_2,k_3) = \left(\Vh_2\cdot\Vh_3\right)C_{S,1}(k_1|k_2,k_3) + \left(\vk_3\cdot\Vh_2\right)\left(\vk_2\cdot\Vh_3\right)C_{S,2}(k_1|k_2,k_3)\,.
\end{equation}

In the previous examples we wrote the action of the differential operators explicitly, distinguishing the case in which they act on two ingoing propagators from the case in which they act on an outgoing and an ingoing propagator. In this way it was manifest which terms are regular at the horizon and which terms produce a pole. The vertex \eqref{eq:VVS-Vert} contains a large number of terms and, once the fields \eqref{eq:VVSOutLeg} are inserted, each of them becomes a lengthy expression, so we shall not write them out one by one. The intermediate results of the evaluation are collected in Appendix~\ref{App:VVSDetails}.

The present channel is, however, simpler in one respect, since only the scalar leg is outgoing. Therefore every term of \eqref{eq:CSContour} carries the same radial Boltzmann weight $e^{-\beta\vw_1\zeta}$. Since the operators $\DPlus$ and $\partial_v$ do not generate singular factors when they act on the outgoing propagator, the integrand of \eqref{eq:CSContour} is of the form $e^{-\beta\vw_1\zeta}\mathcal{A}(r)/f(r)^2$, with $\mathcal{A}(r)$ regular at the horizon. The horizon contributions are then determined by the expansion of $\mathcal{A}(r)$ around $r=\rH$, and the single-sheet integrand is written out explicitly at each order of the gradient expansion below.

\bigbreak
\noindent\textbf{Double pole at the horizon.} The factor of $1/f(r)^2$ in \eqref{eq:VVSFourier} is not compensated by the structures of the vertex, and the coefficient $\mathcal{A}(\rH)$ of the double pole does not vanish. Near the horizon, each propagator is equal to its value at $r=\rH$ times the regular solution of \eqref{eq:EOMX}, respectively \eqref{eq:EOMZ}, expanded around the horizon and normalized to one there. This expansion is exact in the frequencies and momenta, while the values at the horizon are fixed by the normalization of the propagators at the boundary. Evaluating $\mathcal{A}(\rH)$ in this way, we find that it is proportional to $\vw_1\vw_2\vw_3$ for both structures in \eqref{eq:CSStructures}. The prescription \eqref{eq:HorCont} applies to simple poles, so we first reduce the double pole to a simple one. From \eqref{eq:grSKsol} we have
\begin{equation}
\frac{d}{dr}e^{-\beta\vw_1\zeta} = \frac{2i\vw_1}{r^2f(r)}\,e^{-\beta\vw_1\zeta}\,,
\end{equation}
and therefore, for any constant $c$,
\begin{equation}\label{eq:DoublePoleTrade}
e^{-\beta\vw_1\zeta}\,\frac{\mathcal{A}(r)}{f(r)^2} = \frac{d}{dr}\left[\frac{c\,e^{-\beta\vw_1\zeta}}{f(r)}\right] + e^{-\beta\vw_1\zeta}\,\frac{\mathcal{A}(r)-c\left(\frac{2i\vw_1}{r^2}-f'(r)\right)}{f(r)^2}\,.
\end{equation}
We choose the constant such that $c\left(\frac{2i\vw_1}{\rH^2}-f'(\rH)\right)=\mathcal{A}(\rH)$. With this choice the numerator of the second term vanishes at the horizon, and the second term has at most a simple pole. The first term is a total derivative, and its contour integral is given by its values at the two boundaries. Since $f\rightarrow1$ at both boundaries, and $\zeta$ takes the values $0$ and $1$ there by \eqref{eq:ZBdy}, we find
\begin{equation}
\oint dr\,\frac{d}{dr}\left[\frac{c\,e^{-\beta\vw_1\zeta}}{f(r)}\right] = c\left(e^{-\beta\vw_1}-1\right)\,,
\end{equation}
which, together with the prefactor $e^{\beta\vw_1}$ of \eqref{eq:CSContour}, contributes exactly $c$ to $C_S$. The double pole thus produces a finite contribution, which is determined by the value $\mathcal{A}(\rH)$ at the horizon. For the two structures of \eqref{eq:CSStructures} we find, in terms of the dimensionless variables \eqref{eq:dimlessFM}, $c_1=\mathcal{N}\,\hat{c}_1$ and $c_2=\mathcal{N}\,\hat{c}_2$, with
\begin{equation}\label{eq:VVScTrade}
\hat{c}_1 = -\rH^{6-2d}\,\frac{\mw_1\mw_2\mw_3\left(i\left(\mq_2^2+\mq_3^2\right)-(d-1)\mw_1\right)}{\mq_1^2+\frac{d(d-1)}{2}}\,,\qquad \hat{c}_2 = \rH^{4-2d}\,\frac{2i\,\mw_1\mw_2\mw_3}{\mq_1^2+\frac{d(d-1)}{2}}\,,
\end{equation}
where the denominator is $\Lk(\rH)/\rH^2$ at the momentum $\vk_1$. The functions $\hat{c}_1$ and $\hat{c}_2$ are exact in the frequencies and momenta, and the prefactor is the product of the values of the three propagators at the horizon,
\begin{equation}\label{eq:VVSNorm}
\mathcal{N} = \Gin_{\MZ}(\rH,\bar{k}_1)\,\Gin_{1-d}(\rH,k_2)\,\Gin_{1-d}(\rH,k_3) = 1-i\left(\mw_2+\mw_3\right)\left(\Mser{d-1}{1,0}(1)+\Mser{1-d}{1,0}(1)\right)+\cdots\,,
\end{equation}
which follows from \eqref{eq:GinExp} and frequency conservation, with the functions of Appendix~\ref{App:GravSol2} evaluated at the horizon.

Since the vertex has a double pole at the horizon, the vanishing of the terms with three retarded fields, and of those with three advanced fields, is not guaranteed by the argument of Section~\ref{sec:WittenEval}. We have checked that the residue at the horizon of both kinds of terms vanishes identically in the frequencies and momenta, for both structures of \eqref{eq:CSStructures}. The details of this check are given in Appendix~\ref{App:Unitarity}.

\bigbreak
\noindent\textbf{Localized horizon contribution.} The second term of \eqref{eq:DoublePoleTrade} is of the form $e^{-\beta\vw_1\zeta}F(r)/f(r)$, with
\begin{equation}
F(r) = \frac{1}{f(r)}\left[\mathcal{A}(r)-c\left(\frac{2i\vw_1}{r^2}-f'(r)\right)\right]
\end{equation}
regular at the horizon, and it is treated with \eqref{eq:HorCont}, as in the previous examples. Altogether we obtain
\begin{equation}\label{eq:CSDecomp}
C_S(k_1|k_2,k_3) = c + \int_{\rH+\epsilon}^{\infty}\frac{dr}{f(r)}\,e^{-\beta\vw_1\zeta}F(r) + \frac{\rH^2F(\rH)}{2i\vw_1}\,e^{-\beta\vw_1\zeta(\rH+\epsilon)}\,,
\end{equation}
that is, the trade term, the single-sheet integral with an explicit regulator at the horizon, and the localized contribution. As before, the factor of $\vw_1^{-1}$ reduces the order at which the localized contribution appears in the gradient expansion. The value $F(\rH)$ contains the same prefactor $\mathcal{N}$ as the constant $c$. Because of the factor of $\vw_1^{-1}$, the first-order term of $\mathcal{N}$ already contributes at the order following the leading one, and it must be kept in the gradient expansion below.

\bigbreak
\noindent \textbf{Gradient expansion.} We now evaluate \eqref{eq:CSDecomp} in the gradient expansion. The vector propagators are given by \eqref{eq:GinExp} with the functions $\Mser{1-d}{m,2n}$ of Appendix~\ref{App:GravSol2}, and the scalar propagator by \eqref{eq:GinExp} with \eqref{eq:ZSolGrad}. The function $1/\Lk(r)$ in \eqref{eq:VVSOutLeg} is expanded in powers of $\vk_1^2$ at fixed $r$, as in \cite{He:2022jnc}. With this expansion, the terms of $1/\Lk(r)$ which grow at large $r$ cancel against the momentum dependence of $\Gin_{\MZ}$, and we have checked that the fields $\Theta$ and $\PhW$ reproduce the asymptotic behavior found in \cite{He:2022jnc}. In terms of the variable $\ri=\rH/r$, every contribution to $C_{S,1}$ carries the overall factor $\rH^{6-2d}$ and every contribution to $C_{S,2}$ the factor $\rH^{4-2d}$. We therefore write the single-sheet integral in \eqref{eq:CSDecomp} as $\rH^{6-2d}\int_0^{\ri_\epsilon}d\ri\,j(\ri)$, respectively $\rH^{4-2d}\int_0^{\ri_\epsilon}d\ri\,j(\ri)$, where $\ri_{\epsilon}=\rH/(\rH+\epsilon)$ and the integrand $j(\ri)$ is dimensionless. By \eqref{eq:grSKsol}, the radial Boltzmann weight is
\begin{equation}\label{eq:BoltzI}
e^{-\beta\vw_1\zeta(\ri)} = 1-2i\mw_1\,I(\ri)+\cdots\,,\qquad I(\ri)=\int_0^{\ri}\frac{d\ri'}{f(\ri')}\,.
\end{equation}

The form factor $\left(\Vh_2\cdot\Vh_3\right)$ is of zeroth order in the momenta, while $\left(\vk_3\cdot\Vh_2\right)\left(\vk_2\cdot\Vh_3\right)$ is of second order. Therefore $C_{S,1}$ dominates, and we consider it first. We notice that a second-order correction to any of the three propagators first enters the integrand at fourth order, and a third-order correction not before the fifth. As a consequence, the leading nontrivial order of $C_{S,1}$, which is the fourth, requires the propagators to second order.

At third order, the trade term vanishes for the first structure, and only the localized contribution and the single-sheet integral remain. The integrand of the latter is a single power of $\ri$, and we find
\begin{equation}\label{eq:CS13}
\begin{split}
C_{S,1}^{(3)}(k_1|k_2,k_3) &= \rH^{6-2d}\,\frac{2i(d-4)}{d}\,\mw_2\mw_3\left(\mw_2+\mw_3\right) + \rH^{6-2d}\int_0^{\ri_{\epsilon}}d\ri\,\frac{4i(d-4)}{d}\,\frac{\mw_2\mw_3\left(\mw_2+\mw_3\right)}{\ri^3}\\
&= \rH^{6-2d}\,\frac{2i(d-4)}{d}\,\mw_2\mw_3\left(\mw_2+\mw_3\right)\left[1+2\int_0^{1}\frac{d\ri}{\ri^3}\right] = 0\,.
\end{split}
\end{equation}
The integral is regular at the horizon, but it diverges at the boundary as $\ri^{-2}$. As in the previous example, we discard this power-law divergence with the prescription of Appendix~\ref{App:GravSol2}, which does not leave a constant term, and with this prescription the integral is equal to $-\frac{1}{2}$. We see that, in contrast with the previous examples, the localized contribution does not give the leading order by itself. Instead, at third order it is canceled exactly by the single-sheet integral.

Next, let us compute $C_{S,1}^{(4)}$. At this order the radial Boltzmann weight \eqref{eq:BoltzI} contributes through its first correction, both in the localized contribution and in the single-sheet integral, and we have
\begin{equation}\label{eq:CS14Pieces}
C_{S,1}^{(4)}(k_1|k_2,k_3) = c_1^{(4)} + H^{(4)} - 2i\mw_1\,I(\ri_\epsilon)\,H^{(3)} + \rH^{6-2d}\int_0^{\ri_{\epsilon}}d\ri\left[j^{(4)}(\ri)-2i\mw_1\,I(\ri)\,j^{(3)}(\ri)\right]\,,
\end{equation}
where $H^{(n)}$ and $j^{(n)}$ denote the localized contribution and the single-sheet integrand at order $n$, so that $H^{(3)}$ and $j^{(3)}$ are the two terms of the first line of \eqref{eq:CS13}. It will be useful to organize the different terms according to the kinematic structures
\begin{equation}
\begin{split}
&\mathcal{S}_1 = \mq_2^2\,\mw_3^2+\mq_3^2\,\mw_2^2\,,\qquad \mathcal{S}_2 = \left(\mq_2^2+\mq_3^2\right)\mw_2\mw_3\,,\qquad \mathcal{S}_3 = \frac{\vk_2\cdot\vk_3}{\rH^2}\,\mw_2\mw_3\,,\\
&\mathcal{W} = \mw_2\mw_3\left(\mw_2+\mw_3\right)^2\,.
\end{split}
\end{equation}
The terms at the horizon are
\begin{equation}\label{eq:CS14Hor}
\begin{split}
c_1^{(4)}+H^{(4)} &= \rH^{6-2d}\left[\frac{2}{d(d-1)}\,\mathcal{S}_1-\frac{2(d-4)}{d(d-1)}\,\mathcal{S}_2-\frac{4(d-3)}{d(d-1)}\,\mathcal{S}_3\right.\\
&\qquad\qquad\left.+\left(\frac{4}{d}+\frac{2(d-4)}{d}\left(\Mser{d-1}{1,0}(1)+\Mser{1-d}{1,0}(1)\right)\right)\mathcal{W}\right]\,,\\
-2i\mw_1\,I(\ri_\epsilon)\,H^{(3)} &= -\rH^{6-2d}\,\frac{4(d-4)}{d}\,\mathcal{W}\,I(\ri_\epsilon)\,,
\end{split}
\end{equation}
where we used frequency conservation. In the first line, the term with $\Mser{d-1}{1,0}(1)+\Mser{1-d}{1,0}(1)$ is the first-order term of the prefactor \eqref{eq:VVSNorm} multiplying the leading localized contribution $H^{(3)}$, and the other terms are the fourth-order terms of $\hat{c}_1$ and of the localized contribution computed with the propagators normalized at the horizon. The single-sheet integrand contains the functions $\Mser{d-1}{1,0}$, $\Dfn{d-1}{2,0}$ of the scalar propagator and $\Mser{1-d}{1,0}$, $\Dfn{1-d}{2,0}$ of the vector propagators, together with the function $I$ of the radial Boltzmann weight. The second-order functions $\Mser{\ann}{2,0}$ and $\Mser{\ann}{0,2}$ enter only through their derivatives, which are given by \eqref{eq:MSerSol}. From \eqref{eq:MSerSol} and \eqref{eq:DfnSol}, together with the prescription of Appendix~\ref{App:GravSol2}, we have $\Mser{1-d}{1,0}=\Mser{d-1}{1,0}+\Dfn{d-1}{2,0}$ and $\Dfn{1-d}{2,0}=-\Dfn{d-1}{2,0}$. Using these relations, the functions drop out of the coefficients of the structures $\mathcal{S}_a$, while in the coefficient of $\mathcal{W}$ they combine into a single function. We find
\begin{equation}\label{eq:CS14Integrand}
j^{(4)}(\ri)-2i\mw_1\,I(\ri)\,j^{(3)}(\ri) = \sum_{a=1}^{3}\mathcal{S}_a\,j_a(\ri)+\mathcal{W}\,j_{\mathcal{W}}(\ri)\,,
\end{equation}
with
\begin{equation}\label{eq:CS14ja}
\begin{split}
j_1(\ri) &= -\frac{4(d-4)}{d^2}\,\ri^{-3}-\frac{2(d-2)^3}{d^2(d-1)}\,\ri^{d-3}\,,\\
j_2(\ri) &= -\frac{8\left(d^3-7d^2+13d-4\right)}{d^2(d-1)(d-2)}\,\ri^{-3}-\frac{4(d-3)}{(d-1)(d-2)}\,\ri^{-d-1}-\frac{2(d-2)^3}{d^2(d-1)}\,\ri^{d-3}\,,\\
j_3(\ri) &= -\frac{8(d-3)(d-4)}{d(d-1)(d-2)}\,\ri^{-3}-\frac{8(d-3)}{(d-1)(d-2)}\,\ri^{-d-1}\,,
\end{split}
\end{equation}
and
\begin{equation}\label{eq:CS14jW}
\begin{split}
j_{\mathcal{W}}(\ri) &= \frac{2(d-4)}{d\,\ri^2}\,\frac{\ri^{d-1}+\ri}{f(\ri)}+\frac{4(d-3)}{d-2}\,\ri^{-d-1}+\frac{4(d-4)}{d\,\ri^3}\,\mathcal{F}(\ri)\,,\\
\mathcal{F}(\ri) &= 2\left(\Mser{d-1}{1,0}(\ri)-I(\ri)\right)+\Dfn{d-1}{2,0}(\ri)-\frac{\ri^{2-d}}{d-2}\,.
\end{split}
\end{equation}

The coefficients of the structures $\mathcal{S}_a$ are integrals of powers of $\ri$. They converge at the horizon, and the powers $\ri^{-3}$ and $\ri^{-d-1}$ diverge at the boundary. Discarding these divergences with the prescription of Appendix~\ref{App:GravSol2}, the integral of $\ri^{p}$ from $0$ to $1$ is equal to $1/(p+1)$. Together with the first line of \eqref{eq:CS14Hor}, we find for the three structures
\begin{equation}\label{eq:CS14Sa}
\begin{split}
\mathcal{S}_1&:\quad \frac{2}{d(d-1)}+\frac{2(d-4)}{d^2}-\frac{2(d-2)^2}{d^2(d-1)} = 0\,,\\
\mathcal{S}_2&:\quad -\frac{2(d-4)}{d(d-1)}+\frac{4\left(d^3-7d^2+13d-4\right)}{d^2(d-1)(d-2)}+\frac{4(d-3)}{d(d-1)(d-2)}-\frac{2(d-2)^2}{d^2(d-1)} = 0\,,\\
\mathcal{S}_3&:\quad -\frac{4(d-3)}{d(d-1)}+\frac{4(d-3)(d-4)}{d(d-1)(d-2)}+\frac{8(d-3)}{d(d-1)(d-2)} = 0\,.
\end{split}
\end{equation}
We see that the three coefficients vanish, so that at fourth order the contributions with momenta cancel between the horizon and the single-sheet integral, and only the term with four frequencies remains.

For the coefficient of $\mathcal{W}$ we notice that, by \eqref{eq:MSerSol} and \eqref{eq:DfnSol}, the function $\mathcal{F}$ satisfies
\begin{equation}
\frac{d\mathcal{F}}{d\ri} = -\frac{\ri^{d-1}+\ri}{f(\ri)}\,,
\end{equation}
so that the first and the last terms of $j_{\mathcal{W}}$ combine into a total derivative. The coefficient of $\mathcal{W}$ in $C_{S,1}^{(4)}$ is then
\begin{equation}\label{eq:CS14W}
\begin{split}
&\frac{4}{d}+\frac{2(d-4)}{d}\left(\Mser{d-1}{1,0}(1)+\Mser{1-d}{1,0}(1)\right)-\frac{4(d-4)}{d}\,I(\ri_\epsilon)\\
&\qquad+\int_0^{\ri_\epsilon}d\ri\left[\frac{d}{d\ri}\left(-\frac{2(d-4)}{d\,\ri^2}\,\mathcal{F}(\ri)\right)+\frac{4(d-3)}{d-2}\,\ri^{-d-1}\right]\\
&=\frac{4}{d}+\frac{2(d-4)}{d}\left(2\Mser{d-1}{1,0}(1)+\Dfn{d-1}{2,0}(1)\right)-\frac{4(d-4)}{d}\,I(\ri_\epsilon)\\
&\qquad-\frac{2(d-4)}{d}\left[2\Mser{d-1}{1,0}(1)-2I(\ri_\epsilon)+\Dfn{d-1}{2,0}(1)-\frac{1}{d-2}\right]-\frac{d-4}{d}-\frac{4(d-3)}{d(d-2)}\\
&=\frac{6-d}{d}\,.
\end{split}
\end{equation}
In the second line, we used $\Mser{1-d}{1,0}(1)=\Mser{d-1}{1,0}(1)+\Dfn{d-1}{2,0}(1)$, and the upper limit of the integral gives the value of $\mathcal{F}$ at the horizon, where the functions $\Mser{d-1}{1,0}$ and $\Dfn{d-1}{2,0}$ are regular while $I(\ri_\epsilon)$ diverges logarithmically. At the boundary, $\mathcal{F}(\ri)\simeq-\frac{1}{2}\ri^2$, which gives the term $-\frac{d-4}{d}$, and the last integral is understood with the prescription of Appendix~\ref{App:GravSol2}. The two terms which contain $I(\ri_\epsilon)$ cancel against each other, so that, as in the previous examples, the logarithmic divergence of the single-sheet integral is compensated by the localized contribution. In the same way, the values $\Mser{d-1}{1,0}(1)$ and $\Dfn{d-1}{2,0}(1)$ at the horizon cancel between the single-sheet integral and the prefactor $\mathcal{N}$ of the localized contribution.

Collecting the three contributions, we find that the leading contribution of the first structure is
\begin{equation}\label{eq:CS14}
C_{S,1}^{(4)}(k_1|k_2,k_3) = \frac{6-d}{d}\,\rH^{2-2d}\,\vw_2\vw_3\left(\vw_2+\vw_3\right)^2\,.
\end{equation}
We see that the leading contribution of the first structure is entirely determined by kinematic factors, as in the previous examples. The values of the functions $\Mser{d-1}{1,0}$ and $\Dfn{d-1}{2,0}$ at the horizon appear separately in the single-sheet integral and in the normalization of the localized contribution, but they cancel in the sum.

\bigbreak
\noindent\textbf{The second structure.} Since the form factor $\left(\vk_3\cdot\Vh_2\right)\left(\vk_2\cdot\Vh_3\right)$ is of second order in the momenta, the second structure contributes at fifth order at the earliest, i.e. at the same order as the first correction to $C_{S,1}$. This corresponds to the leading term of $C_{S,2}$ itself, which is of third order. At this order only the first-order propagators enter, and the single-sheet integrand contains no special functions. With $\mathcal{W}_3=\mw_2\mw_3\left(\mw_2+\mw_3\right)$, the trade term and the localized contribution are
\begin{equation}
c_2^{(3)} = -\rH^{4-2d}\,\frac{4i}{d(d-1)}\,\mathcal{W}_3\,,\qquad H^{(3)} = \rH^{4-2d}\left[-\frac{i}{d(d-1)}\left(\mq_2^2\,\mw_3+\mq_3^2\,\mw_2\right)+\frac{2i}{d^2}\,\mathcal{W}_3\right]\,,
\end{equation}
while the single-sheet integrand is
\begin{equation}\label{eq:CS23j}
\begin{split}
j^{(3)}(\ri) &= -\frac{i\,\mathcal{W}_3}{d(d-1)}\,\frac{\ri^{d-3}\left[d\left(\ri^{2d}-2\ri^{d}+\ri^2\right)-2\ri^d\left(\ri^d-1\right)\right]}{f(\ri)^2}\\
&= -\frac{i\,\mathcal{W}_3}{d(d-1)}\left[\frac{d}{d\ri}\left(\frac{1-\ri^{-2}}{f(\ri)}\right)-2\ri^{-3}+(d-2)\,\ri^{d-3}\right]\,.
\end{split}
\end{equation}
The first line has an apparent double pole at the horizon. In the second line it is written as a total derivative, whose argument is finite at the horizon, plus powers of $\ri$. The argument of the total derivative is equal to $-\frac{2}{d}$ at the horizon, and its finite part at the boundary is equal to $1$. Discarding the power-law divergences at the boundary as before, the integral of \eqref{eq:CS23j} is then
\begin{equation}
\int_0^{1}d\ri\,j^{(3)}(\ri) = -\frac{i\,\mathcal{W}_3}{d(d-1)}\left[-\frac{2}{d}-1+1+1\right] = -\frac{i(d-2)}{d^2(d-1)}\,\mathcal{W}_3\,,
\end{equation}
and, adding the three contributions, we find
\begin{equation}\label{eq:CS23}
C_{S,2}^{(3)}(k_1|k_2,k_3) = -\frac{i\,\rH^{1-2d}}{d(d-1)}\left(\vk_2^2\,\vw_3+\vk_3^2\,\vw_2+3\vw_2\vw_3\left(\vw_2+\vw_3\right)\right)\,.
\end{equation}

We have thus evaluated the diagram at its leading nontrivial order. In order to compare it with hydrodynamics, however, we shall also need a part of the next two orders of $C_{S,1}$. The reason is the dispersion relation of the shear modes. When the retarded fields satisfy it, their frequencies are of second order in the momenta, and a term with $m$ frequencies at order $n$ of the gradient expansion becomes of order $n+m$ in the momenta. We shall see below that the hydrodynamic prediction for $C_{S,1}$ is of sixth order in the momenta. With the dispersion relation imposed, this order receives contributions from the terms of $C_{S,1}^{(3)}$ with three frequencies, from the terms of $C_{S,1}^{(4)}$ with two frequencies, from the terms of $C_{S,1}^{(5)}$ with one frequency, and from the terms of $C_{S,1}^{(6)}$ without frequencies. The first ones vanish by \eqref{eq:CS13}, and the second ones vanish by \eqref{eq:CS14}, whose only term has four frequencies and is therefore of eighth order in the momenta.

The terms of $C_{S,1}^{(5)}$ linear in the frequencies and the terms of $C_{S,1}^{(6)}$ without frequencies are computed in the same way as $C_{S,1}^{(4)}$. They require the propagators to the orders $\vw\vk^2$ and $\vk^4$, i.e. the functions $\Mser{\ann}{1,2}$ and $\Mser{\ann}{0,4}$, but these functions drop out of the integrands. The trade term does not contribute, since the constant $c_1$ of \eqref{eq:VVScTrade} contains three frequencies, and neither does the correction to the radial Boltzmann weight, since the integrand which it multiplies vanishes at the corresponding order. The localized contribution enters $C_{S,1}^{(5)}$ but not $C_{S,1}^{(6)}$. The single-sheet integrands are finite sums of the powers $\ri^{-3}$, $\ri^{-d-1}$, $\ri^{d-3}$, $\ri^{d-1}$ and $\ri^{2d-3}$, with no pole at the horizon. Discarding the power-law divergences at the boundary with the prescription of Appendix~\ref{App:GravSol2}, as before, we find
\begin{equation}\label{eq:CS156}
\begin{split}
C_{S,1}^{(5)}(k_1|k_2,k_3) &\supset -\frac{i\,\rH^{1-2d}}{2d^2(d-1)^2}\Big[\vk_3^2\,\vw_2\Big(2\left(d^2-9d+12\right)\left(\vk_2\cdot\vk_3\right)+2(d-2)(d-3)\,\vk_2^2\\
&\qquad\qquad\qquad\qquad\quad -4(2d-3)\,\vk_3^2\Big)+\left(2\leftrightarrow3\right)\Big]\,,\\
C_{S,1}^{(6)}(k_1|k_2,k_3) &\supset \frac{(d-3)(d-4)}{d^3(d-1)^2}\,\rH^{-2d}\,\vk_1^2\,\vk_2^2\,\vk_3^2\,,
\end{split}
\end{equation}
where $\vk_1^2=\left(\vk_2+\vk_3\right)^2$ by momentum conservation. The localized contribution and the single-sheet integrands at these orders are given in Appendix~\ref{App:VVSDetails}.

\bigbreak
\noindent \textbf{Comparison with hydrodynamics.} Let us now compare these results with the prediction of hydrodynamics. As in the previous examples, the relevant nonlinearity is the term of the ideal constitutive relation \eqref{eq:IdealConst} which is quadratic in the momentum density. Both the term $\pi^i\pi^j/w_0$ and the term proportional to $\delta^{ij}$ have a longitudinal component. Therefore two shear modes with momenta $\vk_2$ and $\vk_3$ source the longitudinal momentum density at momentum $\vk_2+\vk_3$, i.e. a sound mode. In contrast with the previous examples, the advanced field is now the sound modulus, and we first need the response field of the sound mode together with its normalization.

The hydrodynamic equations are the conservation equations of energy and momentum, $\partial_t\delta\varepsilon+\partial_i\pi^i=0$ and \eqref{eq:ConsEqs}, with the spatial stress \eqref{eq:IdealConst} supplemented by the linear viscous stress. In the Schwinger--Keldysh effective theory \cite{Crossley:2015evo,Kovtun:2012rj,Jain:2020zhu} they follow from the action
\begin{equation}\label{eq:MSRActionS}
\begin{split}
S_{\text{hydro}} &= -\int d^dx\left[\xi_{\varepsilon}\left(\partial_t\delta\varepsilon+\partial_i\pi^i\right)+\xi_i\left(\partial_t\pi^i+\partial_jT^{ij}\right)\right]+\cdots\,,\\
T^{ij} &= \delta^{ij}\left[p_0 + \frac{\delta\varepsilon}{d-1} - \frac{\pi^k\pi^k}{(d-1)\,w_0}\right] + \frac{\pi^i\pi^j}{w_0} - \eta\left(\partial^iu^j+\partial^ju^i-\frac{2}{d-1}\,\delta^{ij}\,\partial_ku^k\right)+\cdots\,,
\end{split}
\end{equation}
where $u^i=\pi^i/w_0$ and $\eta/w_0=1/(d\,\rH)$, as in \eqref{eq:NSeq}. This action generalizes \eqref{eq:MSRAction} to the energy density, with its own response field $\xi_{\varepsilon}$.

The parameterization \eqref{eq:STParam} fixes the average fields in terms of the scalar modulus. Using $\Sh_i=\frac{1}{|\vk|}\partial_i\Sh=\frac{i\vk_i}{|\vk|}\Sh$ from \eqref{eq:HarDes}, $\delta\varepsilon=\ceff\,T_{00}$ and $\pi^i=-\ceff\,T_{0i}$, together with \eqref{eq:ADtoFP}, we write
\begin{equation}\label{eq:SoundModuli}
\begin{split}
\delta\varepsilon(t,\vx) &= -\ceff\int_k \frac{\vk^2}{d-1}\,e^{-i\vw t+i\vk\cdot\vx}\,\PoZ_{\text{F}}(k)\,,\qquad
\pi^i(t,\vx) = -\ceff\int_k \frac{\vw\,\vk^i}{d-1}\,e^{-i\vw t+i\vk\cdot\vx}\,\PoZ_{\text{F}}(k)\,,\\
\xi_i(t,\vx) &= n_Z\int_k \vk_i\,e^{-i\vw t+i\vk\cdot\vx}\left(1-e^{\beta\vw}\right)\PoZ_{\text{P}}(k)\,,
\end{split}
\end{equation}
where, as in \eqref{eq:PiModuli}, we kept only the retarded part of the average fields and the advanced part of the response field. The average fields in \eqref{eq:SoundModuli} satisfy the energy equation identically, $-i\vw\,\delta\varepsilon+i\vk_i\pi^i=0$, since the parameterization \eqref{eq:STParam} was chosen in such a way that the conservation equations are identically satisfied. The energy equation is linear in the densities, and \eqref{eq:STParam} is linear in the moduli. As a consequence, the term with $\xi_{\varepsilon}$ vanishes identically, also at cubic order, and the sound mode enters the action only through the longitudinal part of $\xi_i$, whose normalization $n_Z$ remains to be fixed.

As for the shear modes, the normalization is fixed by the Gaussian action. Inserting \eqref{eq:SoundModuli} into the quadratic part of \eqref{eq:MSRActionS}, including the viscous stress, we obtain
\begin{equation}\label{eq:HydroQuadZ}
\begin{split}
\frac{1}{\ceff}S_{\text{hydro}}^{(2)} &= \int_k\left(1-e^{-\beta\vw}\right)\vk^2\,\PoZ_{\text{P}}(-k)\left(-\frac{i\,n_Z}{d-1}\right)\left(-\vw^2+\frac{\vk^2}{d-1}-i\ns\,\frac{\vk^2\,\vw}{\rH}\right)\PoZ_{\text{F}}(k)\\
&= \int_k\left(1-e^{-\beta\vw}\right)\vk^2\,\PoZ_{\text{P}}(-k)\,\Kin_{\MZ}(k)\,\PoZ_{\text{F}}(k)\,,
\end{split}
\end{equation}
where in the second line we recognized the scalar kernel of \eqref{eq:OnShell2}, $\Kin_{\MZ}=\frac{\rH^{2-d}}{d(d-1)^2}\KSound$, at first order in the gradient expansion \eqref{eq:SoundKernel}, with the choice
\begin{equation}\label{eq:nZ}
n_Z = \frac{i\,\rH^{-d}}{d(d-1)}\,.
\end{equation}
The coefficient of $\vw^2$ fixes $n_Z$. The other two terms are then a check, and in particular the term with $\ns$, which arises from the viscous stress, reproduces the attenuation of sound \eqref{eq:SoundKernel}.

Next, we insert \eqref{eq:SoundModuli} and the momentum density of the shear modes \eqref{eq:PiModuli} into the cubic term of \eqref{eq:MSRActionS}. The derivative acts on the two retarded fields as $i(\vk_2+\vk_3)_j=-i\vk_{1\,j}$, and the polarization vectors are transverse. Hence the contractions with the response field give $\vk_1\cdot\Vh_2=-\vk_3\cdot\Vh_2$ and $(\vk_2+\vk_3)\cdot\Vh_3=\vk_2\cdot\Vh_3$ for the first term, and $\vk_1\cdot(\vk_2+\vk_3)=-\vk_1^2$ for the term proportional to $\delta^{ij}$. We obtain
\begin{equation}\label{eq:HydroCubicS}
\begin{split}
\frac{1}{\ceff}S_{\text{hydro}}^{(3)} &= -\frac{1}{\ceff\,w_0}\int d^dx\;\xi_i\,\partial_j\left(\pi^i\pi^j-\frac{\delta^{ij}}{d-1}\,\pi^k\pi^k\right)\\
&= \frac{i\,n_Z}{d}\,\rH^{-d}\int_{k_1,k_2,k_3}(2\pi)^d\delta^{(d)}(k_1+k_2+k_3)\left(1-e^{\beta\vw_1}\right)\\
&\qquad\qquad\times\vk_2^2\,\vk_3^2\left[\left(\vk_3\cdot\Vh_2\right)\left(\vk_2\cdot\Vh_3\right)-\frac{\vk_1^2}{d-1}\left(\Vh_2\cdot\Vh_3\right)\right]\PoZ_{\text{P}}(k_1)\,\PoX_{\text{F}}(k_2)\,\PoX_{\text{F}}(k_3)\,,
\end{split}
\end{equation}
where the first term in the square bracket comes from $\pi^i\pi^j$ and the second one from the term proportional to $\delta^{ij}$. This term is of the form \eqref{eq:CubicVVS}. The square bracket is already symmetric under the exchange of the two retarded fields, and with \eqref{eq:nZ} we read off the hydrodynamic prediction
\begin{equation}\label{eq:CHydroS}
C_{S,\text{hydro}}(k_1|k_2,k_3) = -\frac{2\,\rH^{-2d}}{d^2(d-1)}\,\vk_2^2\,\vk_3^2\left[\left(\vk_3\cdot\Vh_2\right)\left(\vk_2\cdot\Vh_3\right)-\frac{\vk_1^2}{d-1}\left(\Vh_2\cdot\Vh_3\right)\right]\,.
\end{equation}
In terms of the decomposition \eqref{eq:CSStructures}, the two structures are
\begin{equation}\label{eq:CHydroS12}
C_{S,1,\text{hydro}}(k_1|k_2,k_3)=\frac{2\,\rH^{-2d}}{d^2(d-1)^2}\,\vk_1^2\,\vk_2^2\,\vk_3^2\,,\qquad C_{S,2,\text{hydro}}(k_1|k_2,k_3)=-\frac{2\,\rH^{-2d}}{d^2(d-1)}\,\vk_2^2\,\vk_3^2\,.
\end{equation}
The first one is of sixth order in the momenta, and the second one multiplies a form factor of second order. As in the previous examples, the prediction involves no free parameter, since the coefficient of the nonlinear term is fixed by thermodynamics and the normalization of the moduli by the Gaussian action.

\bigbreak
\noindent \textbf{The second structure.} Let us first consider $C_{S,2}$. We trade the frequencies of the two retarded fields for the corresponding kernels by means of \eqref{eq:FreqKernel}, which gives $\vk_2^2\,\vw_3+\vk_3^2\,\vw_2=-\frac{2i}{d\,\rH}\,\vk_2^2\vk_3^2+i\,\rH^{d-1}\left(\vk_3^2\,\Kin_{1-d}(k_2)+\vk_2^2\,\Kin_{1-d}(k_3)\right)$. Inserting this relation into \eqref{eq:CS23}, we find
\begin{equation}\label{eq:CS2Decomposition}
\begin{split}
C_{S,2}^{(3)}(k_1|k_2,k_3) &= -\frac{i\,\rH^{1-2d}}{d(d-1)}\Big[-\frac{2i}{d\,\rH}\,\vk_2^2\,\vk_3^2+i\,\rH^{d-1}\left(\vk_3^2\,\Kin_{1-d}(k_2)+\vk_2^2\,\Kin_{1-d}(k_3)\right)\\
&\qquad\qquad\qquad\quad +3\vw_2\vw_3\left(\vw_2+\vw_3\right)\Big]\\
&= C_{S,2,\text{hydro}}(k_1|k_2,k_3)+\frac{\rH^{-d}}{d(d-1)}\left(\vk_3^2\,\Kin_{1-d}(k_2)+\vk_2^2\,\Kin_{1-d}(k_3)\right)\\
&\quad -\frac{3i\,\rH^{1-2d}}{d(d-1)}\,\vw_2\vw_3\left(\vw_2+\vw_3\right)\,.
\end{split}
\end{equation}
When the shear modes satisfy their dispersion relation, $\vw_n=-\frac{i\vk_n^2}{d\,\rH}$ at leading order, the last term becomes
\begin{equation}
-\frac{3i\,\rH^{1-2d}}{d(d-1)}\,\vw_2\vw_3\left(\vw_2+\vw_3\right) = \frac{3\,\rH^{-2d-2}}{d^4(d-1)}\,\vk_2^2\,\vk_3^2\left(\vk_2^2+\vk_3^2\right)\,,
\end{equation}
which is of higher order in the momenta than $C_{S,2,\text{hydro}}$ and is to be compared with higher-order terms of hydrodynamics, which we do not consider here. At the order of $C_{S,2,\text{hydro}}$ the comparison is complete, since the part of $C_{S,2}^{(4)}$ without frequencies vanishes. We see that, as in the previous examples, the second structure reproduces the hydrodynamic prediction up to terms proportional to the linearized equations of motion of the shear modes, with no adjustable parameter.

\bigbreak
\noindent \textbf{The first structure.} For $C_{S,1}$ we collect the contributions of sixth order in the momenta discussed above. By \eqref{eq:CS13} and \eqref{eq:CS14}, the third and the fourth order do not contribute, and only the terms \eqref{eq:CS156} remain. The kernel terms produced by the trade \eqref{eq:FreqKernel} have the same interpretation as for the second structure, and we shall only write the terms which survive when the shear modes satisfy their dispersion relation, $\vw_n=-\frac{i\vk_n^2}{d\,\rH}$. We find
\begin{equation}\label{eq:CS1OnShell}
\begin{split}
C_{S,1}\Big|_{\vk^6} &= -\frac{d^2-9d+12}{d^3(d-1)^2}\,\rH^{-2d}\,\vk_1^2\,\vk_2^2\,\vk_3^2+\frac{(d-3)(d-4)}{d^3(d-1)^2}\,\rH^{-2d}\,\vk_1^2\,\vk_2^2\,\vk_3^2\\
&= \frac{2\,\rH^{-2d}}{d^2(d-1)^2}\,\vk_1^2\,\vk_2^2\,\vk_3^2\,,
\end{split}
\end{equation}
where the two terms of the first line come from $C_{S,1}^{(5)}$ and $C_{S,1}^{(6)}$, respectively. This result coincides with $C_{S,1,\text{hydro}}$ in \eqref{eq:CHydroS12}.

We conclude that both structures of the Witten diagram reproduce the hydrodynamic prediction \eqref{eq:CHydroS} at sixth order in the momenta, up to terms proportional to the linearized equations of motion of the shear modes. As in the previous examples, the comparison involves no adjustable parameter, since the cubic vertex is normalized by the gravitational action and the moduli by the Gaussian action \eqref{eq:OnShell2}.

\subsection{VSS: two sound modes sourcing a shear mode}\label{sec:VSSExample}
In Section~\ref{sec:VVSExample} we compared the vertex $VVS$ with hydrodynamics, and we found that both structures agree with the hydrodynamic prediction. Both structures depend on the treatment of the scalar leg, i.e. on the fields $\PhE$, $\PhO$ and $\PhW$ built from $\Gin_{\MZ}$ through the function $\Lk(r)$, and on the normalization of the scalar line. In order to test the same machinery on a different vertex, in this section we evaluate the vertex $VSS$ in the channel in which the shear mode carries the advanced label and the two sound modes are retarded. In this channel the hydrodynamic prediction does not depend on the normalization of the scalar line, since the response field belongs to the shear mode, while it depends quadratically on the parameterization \eqref{eq:STParam} of the sound mode. We follow the steps of Section~\ref{sec:VVSExample}. We first write the Witten diagram, we then evaluate it at the two lowest nontrivial orders of the gradient expansion, and finally we compare the result with ideal hydrodynamics. Throughout, frequencies and momenta are counted as being of the same order, $\vw\sim|\vk|\sim\varepsilon$, and $d$ is kept general.

\bigbreak
\noindent \textbf{The Witten diagram.} We write the PFF contribution with the advanced label on the vector leg as
\begin{equation}\label{eq:CubicVSS}
\frac{1}{\ceff}\SWIF^{(3)}\supset\frac{1}{2}\int_{k_1,k_2,k_3}(2\pi)^d\delta^{(d)}(k_1+k_2+k_3)\left(1-e^{\beta\vw_1}\right)C_V(k_1|k_2,k_3)\;\PoX_{\text{P}}(k_1)\,\PoZ_{\text{F}}(k_2)\,\PoZ_{\text{F}}(k_3)\,,
\end{equation}
where the factor of $1/2$ is the symmetry factor of the two retarded sound fields. The kinematic structure of \eqref{eq:VSS-Vert} is $\VSS_{(1)\,i}=\Vh^{\dq_1}_i\Sh^{\dq_2}\Sh^{\dq_3}$, contracted with a spatial derivative of a field with the label $\dq_2$. With constant harmonics this derivative produces the factor $i\left(\vk_{\dq_2}\cdot\Vh_{\dq_1}\right)$, and since the polarization of the shear mode is transverse, $\vk_1\cdot\Vh_1=0$, we have $\vk_3\cdot\Vh_1=-\vk_2\cdot\Vh_1$. There is therefore a single structure,
\begin{equation}\label{eq:CVStructure}
C_V(k_1|k_2,k_3) = \left(\vk_2\cdot\Vh_1\right)\mathcal{C}(k_1|k_2,k_3)\,,
\end{equation}
and the function $\mathcal{C}$ is antisymmetric under the exchange of the two retarded legs.

In the Fourier domain we express the vertex as
\begin{equation}\label{eq:VSSFourier}
\frac{1}{3!}L_{VSS}\rightarrow \frac{i\,r^{1-2d}}{6f(r)^2}\left(\vk_{\dq_2}\cdot\Vh_{\dq_1}\right)\mathfrak{L}\big[X^{\dq_1};\Phi^{\dq_2},\Phi^{\dq_3}\big]\,,
\end{equation}
where $\mathfrak{L}$ is the bracket of \eqref{eq:VSS-Vert} with the spatial derivative removed from the fields with the label $\dq_2$,
\begin{equation}\label{eq:VSSBracket}
\begin{split}
\mathfrak{L}\big[X;\Phi^{\dq_2},\Phi^{\dq_3}\big] &= 3(d-1)\,\PhE^{\dq_2}\left(\Mp{X}{\PhW^{\dq_3}}-r f(r)\left(\parv X\right)\PhW^{\dq_3}\right)\\
&\quad -6(d-2)\,\PhO^{\dq_2}\left(\Kp{X}{\PhW^{\dq_3}}+f(r)\,\vk_1^2\,X\,\PhW^{\dq_3}-\frac{d-3}{d-2}\,\vw_1^2\,X\,\PhW^{\dq_3}\right)\\
&\quad +\frac{6}{r}\,\PhO^{\dq_2}\left(\vk_1^2\,X+(d-1)\,r\,\DPlus X\right)\PhE^{\dq_3}\\
&\quad +3\,\PhW^{\dq_2}\Big((d-3)\Mp{X}{\PhE^{\dq_3}}-(d-1)(d-2)\,r f(r)\Mp{X}{\PhW^{\dq_3}}\\
&\qquad\qquad\quad +\left(f(r)\left(d^2-d-4\right)-d(d-3)\right)r\left(\DPlus X\right)\PhO^{\dq_3}\Big)\,,
\end{split}
\end{equation}
and we used $\pipi X^{\dq_1}\rightarrow-\vk_1^2X^{\dq_1}$ and $\parv^2X^{\dq_1}\rightarrow-\vw_1^2X^{\dq_1}$.

The vector field is the advanced one and it is represented by the outgoing propagator, $X^{\text{out}}(k_1)=e^{-\beta\vw_1\zeta}\,\Gin_{1-d}(\bar{k}_1)$, on which $\DPlus$ acts as $e^{-\beta\vw_1\zeta}\left(r^2f\partial_r+i\vw_1\right)$ by \eqref{eq:DPlusOut} and $\parv$ as $-i\vw_1$. The two scalar legs are ingoing, and by \eqref{eq:ThetaField} and \eqref{eq:Zfield} their fields are
\begin{equation}\label{eq:VSSInLeg}
\begin{split}
\PhW^{\text{in}}(k_n) &= \frac{1}{\Lambda_{k_n}(r)}\left(r\left(r^2f\partial_r-i\vw_n\right)+\frac{\vk_n^2}{d-1}\right)\Gin_{\MZ}(k_n)\,,\\
\PhE^{\text{in}}(k_n) &= \left(r^2f\partial_r-i\vw_n\right)\left[\frac{r}{\Lambda_{k_n}(r)}\left(r^2f\partial_r-i\vw_n-\frac{1}{2}r^2f'\right)\Gin_{\MZ}(k_n)\right]\,,\\
\PhO^{\text{in}}(k_n) &= -i\vw_n\,\frac{r}{\Lambda_{k_n}(r)}\left(r^2f\partial_r-i\vw_n-\frac{1}{2}r^2f'\right)\Gin_{\MZ}(k_n)\,,
\end{split}
\end{equation}
with $n=2,3$. From this vertex there are two Witten diagrams of interest, corresponding to the two assignments of the labels $\dq_2$, $\dq_3$ to the sound legs. By \eqref{eq:CVStructure} they enter with opposite signs, and we write their sum as
\begin{equation}\label{eq:CVContour}
\begin{split}
\left(1-e^{\beta\vw_1}\right)\mathcal{C}(k_1|k_2,k_3) &= e^{\beta\vw_1}\oint dr\,\frac{i\,r^{1-2d}}{6f(r)^2}\Big(\mathfrak{L}\big[X^{\text{out}}(k_1);\Phi^{\text{in}}(k_2),\Phi^{\text{in}}(k_3)\big]\\
&\qquad\qquad\qquad\qquad\quad -\mathfrak{L}\big[X^{\text{out}}(k_1);\Phi^{\text{in}}(k_3),\Phi^{\text{in}}(k_2)\big]\Big)\,.
\end{split}
\end{equation}
As in Section~\ref{sec:VVSExample}, only one leg is outgoing, so that every term carries the same radial Boltzmann weight $e^{-\beta\vw_1\zeta}$ and the integrand is of the form $e^{-\beta\vw_1\zeta}\mathcal{A}(r)/f(r)^2$, with $\mathcal{A}(r)$ regular at the horizon. We therefore use the same decomposition \eqref{eq:CSDecomp} into the trade term of the double pole, the single-sheet integral and the localized contribution.

Since the vertex contains explicit poles at the horizon, the argument of Section~\ref{sec:WittenEval} for the vanishing of the term with three retarded fields requires, in addition, that the residue at the horizon of the integrand with three ingoing propagators vanishes. We have checked that this residue vanishes identically in the frequencies and momenta, using the regular solutions of \eqref{eq:EOMX} and \eqref{eq:EOMZ} expanded around the horizon. The same holds for the term with three advanced fields. In both cases the residue of the third line of \eqref{eq:VSSBracket} is nonzero, and it cancels the residue of the other terms. We describe this check in Appendix~\ref{App:Unitarity}.

\bigbreak
\noindent \textbf{Orders of the gradient expansion.} Inserting the propagators \eqref{eq:GinExp} to second order, with $1/\Lambda_{k_n}(r)$ expanded in $\vk_n^2$ at fixed $r$, we find that the integrand of \eqref{eq:CVContour} vanishes identically up to third order. Marking the corrections of the propagators of a given order, we have also checked that a second-order correction of any of the three propagators first enters the integrand at fourth order, and that a third-order correction does not enter at fourth order. The two lowest nontrivial orders of $\mathcal{C}$ are therefore determined by the propagators to second order. Under the rescaling $r\rightarrow\lambda r$, $\rH\rightarrow\lambda\rH$, $\vw\rightarrow\lambda\vw$, $\vk\rightarrow\lambda\vk$, the measure $dr$ times the integrand of \eqref{eq:CVContour} scales as $\lambda^{5-2d}$, so that in terms of the dimensionless variables \eqref{eq:dimlessFM} every contribution to $\mathcal{C}$ carries the factor $\rH^{5-2d}$.

\bigbreak
\noindent \textbf{Horizon contributions.} The coefficient $\mathcal{A}(\rH)$ of the double pole does not vanish generically,\footnote{For $d=3$ the coefficient $\mathcal{A}(\rH)$ vanishes identically in the frequencies and momenta, so that the trade constant $c$ is zero and the integrand has at most a simple pole at the horizon. For $d>3$ the trade constant starts at fourth order.} and we reduce it to a simple pole by \eqref{eq:DoublePoleTrade}. As in Section~\ref{sec:VVSExample}, we evaluate the trade constant $c$ and the localized contribution from the regular solutions of \eqref{eq:EOMX} and \eqref{eq:EOMZ} expanded around the horizon, which are exact in the frequencies and momenta, times the values of the three propagators at the horizon,
\begin{equation}\label{eq:VSSNorm}
\mathcal{N}_V = \Gin_{1-d}(\rH,\bar{k}_1)\,\Gin_{\MZ}(\rH,k_2)\,\Gin_{\MZ}(\rH,k_3) = 1-i\left(\mw_2+\mw_3\right)\left(\Mser{d-1}{1,0}(1)+\Mser{1-d}{1,0}(1)\right)+\cdots\,.
\end{equation}
We find that the trade constant and the localized contribution of \eqref{eq:CSDecomp} both start at fourth order.

\bigbreak
\noindent \textbf{Third order.} Since the integrand, the trade constant and the localized contribution all vanish at third order, we have
\begin{equation}\label{eq:CV3}
\mathcal{C}^{(3)}(k_1|k_2,k_3) = 0\,.
\end{equation}
It is instructive to see how the localized contribution cancels at this order. We split the bracket \eqref{eq:VSSBracket} into its ten terms, in the order in which they are written. We denote by 1a and 1b the two terms of the first line, by 2a, 2b and 2c the three terms of the second line, and by 3a and 3b the terms of the third line with $\vk_1^2X$ and with $\DPlus X$, respectively. In the last two lines, 4a and 4b are the terms with the two structures $\mathcal{M}_+$, and 5 is the term with $\left(\DPlus X\right)\PhO^{\dq_3}$. The localized contribution of each term at third order has the form $\rH^{5-2d}\left[a\left(\mq_3^2\mw_2-\mq_2^2\mw_3\right)+b\,\mw_2\mw_3\left(\mw_2-\mw_3\right)\right]$, with the coefficients of Table~\ref{tab:VSSTerms}. The terms 2b, 2c, 3a and 4b do not contribute at this order. The terms of the first, second, fourth and fifth lines add up to
\begin{equation}\label{eq:CV3Rest}
\rH^{5-2d}\left[\frac{\mq_3^2\,\mw_2-\mq_2^2\,\mw_3}{2d(d-1)}+\frac{\mw_2\mw_3\left(\mw_2-\mw_3\right)}{d^2}\right]\,,
\end{equation}
and this is canceled exactly by the term 3b.
\begin{table}[h]
\centering
\begin{tabular}{c|c|c}
term & $a$ & $b$ \\ \hline
1a & $\frac{1}{2d(d-1)^2}$ & $0$ \\
1b & $-\frac{1}{2d(d-1)^2}$ & $-\frac{1}{d^2(d-1)}$ \\
2a & $\frac{d-2}{d(d-1)^3}$ & $\frac{2(d-2)}{d^2(d-1)}$ \\
3b & $-\frac{1}{2d(d-1)}$ & $-\frac{1}{d^2}$ \\
4a & $0$ & $-\frac{d-3}{d^2(d-1)}$ \\
5 & $\frac{d^2-4d+5}{2d(d-1)^3}$ & $\frac{1}{d^2(d-1)}$
\end{tabular}
\caption{Contributions of the terms of \eqref{eq:VSSBracket} to the localized contribution at third order, in units of $\rH^{5-2d}$. The terms 2b, 2c, 3a and 4b give no contribution at this order, and the sum of the column entries vanishes.}
\label{tab:VSSTerms}
\end{table}

\bigbreak
\noindent \textbf{Fourth order.} At fourth order the three contributions of \eqref{eq:CSDecomp} are present. Since the single-sheet integrand and the localized contribution vanish at third order, the correction of the radial Boltzmann weight does not contribute, and
\begin{equation}\label{eq:CV4Pieces}
\mathcal{C}^{(4)}(k_1|k_2,k_3) = c^{(4)} + H^{(4)} + \rH^{5-2d}\int_0^{\ri_\epsilon}d\ri\,j^{(4)}(\ri)\,,
\end{equation}
with the notation of \eqref{eq:CS14Pieces}. Although the localized contribution in \eqref{eq:CSDecomp} carries a factor of $\vw_1^{-1}$, $H^{(4)}$ has no pole at $\vw_1=0$. Once the relations $\Mser{1-d}{1,0}=\Mser{d-1}{1,0}+\Dfn{d-1}{2,0}$ and $\Dfn{1-d}{2,0}=-\Dfn{d-1}{2,0}$ of Section~\ref{sec:VVSExample} are used, the single-sheet integrand contains only the function $\Dfn{d-1}{2,0}$ of Appendix~\ref{App:GravSol2}. At the boundary, the terms proportional to $1/\ri$, which would give a logarithmic divergence, cancel between the different lines of \eqref{eq:VSSBracket}. The remaining power-law divergences are discarded with the prescription of Appendix~\ref{App:GravSol2}. We have evaluated \eqref{eq:CV4Pieces} in this way, and we do not write the full expression, since only the part which remains when the sound modes satisfy their dispersion relation enters the comparison below.

\bigbreak
\noindent \textbf{Hydrodynamics.} Let us now derive the hydrodynamic prediction for the channel \eqref{eq:CubicVSS}. In this channel the response field is the one of the shear mode, and the two average fields are those of the sound modes. We consider ideal hydrodynamics, i.e. the action \eqref{eq:MSRActionS} without the viscous stress. Expanding the ideal stress tensor of a conformal fluid, $T^{\mu\nu}=p\left(\eta^{\mu\nu}+d\,u^\mu u^\nu\right)$, to second order in $\delta\varepsilon$ and $\pi^i$, we recover \eqref{eq:IdealConst}, with no terms quadratic in $\delta\varepsilon$ and no terms of the form $\delta\varepsilon\,\pi^i$. The average fields of the sound modes are given by \eqref{eq:SoundModuli}, where we now multiply the scalar terms of \eqref{eq:STParam} by a constant $\chi$, equal to one in \eqref{eq:STParam}, in order to keep track of the normalization of the parameterization,
\begin{equation}
\delta\varepsilon(t,\vx) = -\chi\,\ceff\int_k \frac{\vk^2}{d-1}\,e^{-i\vw t+i\vk\cdot\vx}\,\PoZ_{\text{F}}(k)\,,\qquad
\pi^i(t,\vx) = -\chi\,\ceff\int_k \frac{\vw\,\vk^i}{d-1}\,e^{-i\vw t+i\vk\cdot\vx}\,\PoZ_{\text{F}}(k)\,,
\end{equation}
while the response field of the shear mode is the first line of \eqref{eq:PiModuli}. The energy equation is satisfied identically by the average fields, and the term $\xi_i\partial_t\pi^i$ is linear in them, so that the cubic term of the action comes only from the spatial stress. The term proportional to $\delta^{ij}$ in \eqref{eq:IdealConst} gives $\xi_i\partial_i\left(\pi^k\pi^k\right)$, which vanishes since $\vk_1\cdot\Vh_1=0$. The term $\pi^i\pi^j/w_0$, with the derivative acting on the two retarded fields as $i\left(\vk_2+\vk_3\right)_j$, gives
\begin{equation}
\begin{split}
\frac{1}{\ceff}S_{\text{hydro}}^{(3)} &= -\frac{1}{\ceff\,w_0}\int d^dx\;\xi_i\,\partial_j\left(\pi^i\pi^j\right)\\
&= -\frac{i\chi^2\rH^{1-2d}}{d(d-1)^2}\int_{k_1,k_2,k_3}(2\pi)^d\delta^{(d)}(k_1+k_2+k_3)\left(1-e^{\beta\vw_1}\right)\\
&\qquad\qquad\times\left(\vk_2\cdot\Vh_1\right)\vw_2\vw_3\left(\vk_2\cdot\vk_3+\vk_3^2\right)\PoX_{\text{P}}(k_1)\,\PoZ_{\text{F}}(k_2)\,\PoZ_{\text{F}}(k_3)\,.
\end{split}
\end{equation}
Symmetrizing over the two retarded fields and using $\vk_3\cdot\Vh_1=-\vk_2\cdot\Vh_1$, we read off
\begin{equation}\label{eq:CVHydro}
C_{V,\text{hydro}}(k_1|k_2,k_3) = \left(\vk_2\cdot\Vh_1\right)\frac{i\chi^2\,\rH^{1-2d}}{d(d-1)^2}\,\vw_2\vw_3\left(\vk_2^2-\vk_3^2\right)\,.
\end{equation}
This term is of fourth order in the gradient expansion of $\mathcal{C}$, it does not depend on the normalization $n_Z$ of the sound response field, and it is proportional to $\chi^2$. The first viscous corrections enter at fifth order, and the fluctuation terms of the action do not contribute to the PFF term.

Before comparing, we notice that a redefinition of the shear moduli quadratic in the sound moduli, $\delta\PoX_{\text{F}}(-k_1)\propto\alpha\left(\vk_2\cdot\Vh_1\right)\PoZ_{\text{F}}(k_2)\PoZ_{\text{F}}(k_3)$, changes $\mathcal{C}$ by $\Kin_{1-d}(-k_1)\,\vk_1^2\,\alpha$ through the Gaussian action. The lowest redefinition which is local in the densities is $\delta\pi^i\propto\pi^i\delta\varepsilon$, which gives $\vk_1^2\alpha\propto\vw_2\vk_3^2-\vw_3\vk_2^2$, and at fourth order this shift is proportional to $\vw_2\vw_3\left(\vk_2^2-\vk_3^2\right)$ once the frequencies are traded for the kernels as below. Therefore the coefficient of \eqref{eq:CVHydro}, and with it the value of $\chi$, cannot be tested in this channel, while the structure of the Witten diagram can.

\bigbreak
\noindent \textbf{Comparison.} We trade the frequencies of the retarded sound modes for their kernels by means of \eqref{eq:SoundKernel}, i.e. $\vw_n^2=\frac{\vk_n^2}{d-1}-i\ns\,\frac{\vk_n^2\vw_n}{\rH}-\rH^2\KSound(k_n)$ up to fourth order, and we keep only the terms which do not contain the kernels. At third order the result vanishes by \eqref{eq:CV3}, in agreement with hydrodynamics, which has no term at this order. At fourth order, the terms without kernels are antisymmetric under the exchange of the two sound modes, and they could contain the three structures
\begin{equation}\label{eq:VSSOnShellBasis}
\vw_2\vw_3\left(\vk_2^2-\vk_3^2\right)\,,\qquad \left(\vk_2^2-\vk_3^2\right)\left(\vk_2^2+\vk_3^2\right)\,,\qquad \left(\vk_2^2-\vk_3^2\right)\vk_2\cdot\vk_3\,.
\end{equation}
We find that the coefficients of the second and of the third structure vanish, and that no other structure appears. The Witten diagram therefore contains only the first structure, which is the one of the hydrodynamic prediction \eqref{eq:CVHydro}. As discussed above, the coefficient of this structure is changed by a redefinition of the moduli local in the densities, and it does not test the value of $\chi$.

We conclude that the Witten diagram agrees with ideal hydrodynamics in this channel at the two orders computed.

\section{Discussion}\label{sec:Discussion}
In this paper we computed the cubic terms of the Wilsonian influence functional of a neutral conformal plasma from Einstein gravity on the grSK geometry. We expanded the gravitational action to cubic order in the designer scalars of the tensor, vector and scalar perturbations, and we organized the result into ten vertices, labeled by the $SO(d-2)$ harmonics of their legs. Since the vector and scalar fields are held fixed at the boundary through their moduli, the Witten diagrams of these vertices give directly the cubic terms of the influence functional, as in the Gaussian analysis of \cite{Ghosh:2020lel,He:2022jnc}.

The evaluation of the Witten diagrams follows a small number of rules, which we described in Section~\ref{sec:WittenEval}. Because of the explicit poles of the vertices at the horizon, the contour integral receives a contribution localized at the horizon \cite{Loganayagam:2022teq}, in addition to the integral over a single copy of the exterior \cite{Jana:2020vyx,Loganayagam:2022zmq}. A double pole is first reduced to a simple one by means of a total derivative. The same poles turn unitarity and the KMS condition into non-trivial conditions on the vertices, which for the vertices $TTS$, $TVS$, $VVS$, $VSS$ and $SSS$ require the cancellation of the residues of different terms. With these rules, any other term of the cubic influence functional reduces, at each order in the gradient expansion, to integrals of the functions of Appendix~\ref{App:GravSol2} over the exterior, together with horizon contributions which are exact in the frequencies and momenta.

We tested this construction in four channels. Once we impose the dispersion relations of the retarded fields, the leading order of each channel reproduces the cubic term of the hydrodynamic action which follows from the ideal constitutive relation. This comparison involves no adjustable parameter, since the vertices are normalized by the gravitational action and the moduli by the Gaussian action. In the channel of two sound modes sourcing a shear mode only the structure of this term is tested, since its coefficient can be changed by a redefinition of the moduli which is local in the densities. For the tensor stress sourced by two shear modes and for three shear modes, the comparison extends to the next order, sixth and seventh in the momenta respectively, where the Witten diagrams reproduce the second-order constitutive relation of \cite{Haack:2008cp,Bhattacharyya:2008mz}. In particular, the constant $\Dfn{d-1}{2,0}(1)$ which appears in \eqref{eq:VVVC5} is related to the transport coefficient $\tau_\omega$ by \eqref{eq:DeltaTauOmega}. The next orders of the channels with sound modes give access to the cubic interactions of the hydrodynamic modes beyond the ideal terms which we used as a test.

Let us conclude by discussing some features of these results, and the directions in which our analysis can be extended.

\bigbreak
\noindent \textbf{Relation to partially on-shell actions.} In our construction the constraint equations are solved by the designer scalars, and the influence functional depends on the moduli, which are the boundary values of gauge-invariant fields. In the partially on-shell approach of \cite{Bu:2025zad,Blake:2026jue}, instead, the constraints are left unimposed, and they are recovered as the equations of motion of the hydrodynamic fields. In \cite{Blake:2026jue} these fields are the relative diffeomorphisms between the horizon and the two asymptotic boundaries, and integrating them out puts the gravitational action fully on shell. We therefore expect the two descriptions to lead to the same correlation functions of the stress tensor. On the other hand, the relation between the moduli and the hydrodynamic fields, and between the corresponding actions, is not known.

This relation was raised as an open question in \cite{Blake:2026jue}. In the case of \cite{Bu:2025zad}, the cubic action was derived at zeroth order in derivatives, in terms of the boundary data of the metric. Once it is written in terms of the hydrodynamic fields, it could be compared directly with our vertices.

\bigbreak
\noindent \textbf{The role of the horizon.} The grSK geometry has no interior, and the horizon is not one of its boundaries. Nevertheless, the boundary theory knows that the state is thermal through the behavior of the solutions at the horizon, where the two copies of the exterior are glued together. At the Gaussian order this information is carried by the branch point of $\zeta(r)$ at $r=\rH$, which enters the outgoing propagators \eqref{eq:GoutDef} and produces the statistical factors of the influence functional \eqref{eq:OnShell2}. At the cubic order the same gluing produces the contributions localized at the horizon. These arise whenever a derivative coupling acts on an outgoing leg, see \eqref{eq:DPlusOut}, and their coefficients depend only on the values of the propagators at the horizon. Since they carry a factor of $\vw_1^{-1}$, they always contribute at the lowest order of the gradient expansion, which, once the retarded fields satisfy their dispersion relations, is the order of ideal hydrodynamics.

In our examples the horizon is always involved in the ideal interactions, although it does not determine them by itself. For three shear modes the leading order is given by the horizon alone. For the tensor stress sourced by two shear modes, the horizon gives twice the hydrodynamic result and the integral over the exterior subtracts it once. For two sound modes sourcing a shear mode, the localized contribution cancels at third order in the gradient expansion and enters only at fourth order.

This observation suggests a more specific form of the relation with the partially on-shell approach discussed above. In \cite{Blake:2026jue,Blake:2026axf} the hydrodynamic fields are anchored at the horizon, where boundary conditions on the metric select the action, and the diffeomorphisms which preserve these conditions act as symmetries of the action. In our construction no condition is imposed at the horizon, so that the information which is fixed there by the horizon conditions must be carried by the solutions themselves. We therefore expect the horizon conditions of \cite{Blake:2026jue} to be reflected in the contributions localized at the horizon. If this expectation is correct, the localized terms of the cubic vertices computed here would provide a concrete target for the extension of the horizon conditions beyond linear order, which was left open in \cite{Blake:2026jue,Blake:2026axf}. We leave this question for future work.

\bigbreak
\noindent \textbf{Non-dissipative second-order transport.} In Section~\ref{sec:TVVExample} the transport coefficients \eqref{eq:SecondOrderTC} entered the comparison at sixth order as an input. We can also ask the converse question, namely which combinations of these coefficients are determined by the Witten diagram itself. To this end, we keep the shear viscosity at the value \eqref{eq:SecondOrderTC}, which is fixed by the Gaussian action, and we leave $\tau_\Pi$, $\lambda_1$, $\lambda_2$ and $\lambda_3$ arbitrary in the constitutive relation. When the shear modes satisfy their dispersion relation, the sixth order of $C_T$ then depends on three combinations of these coefficients, and its agreement with the Witten diagram requires
\begin{equation}\label{eq:SecondOrderFixed}
\lambda_2 = -2\eta\,\tau_\omega\,,\qquad \eta\,\tau_\Pi-2\lambda_1 = -\eta\,\tau_\omega\,,\qquad 4\lambda_1+\lambda_3 = \frac{2\eta}{\rH}\,.
\end{equation}
Eliminating $\tau_\omega$ from the first two conditions, we find
\begin{equation}\label{eq:HYRelation}
2\eta\,\tau_\Pi-4\lambda_1-\lambda_2 = 0\,.
\end{equation}

This is the universal relation which was shown in \cite{Haack:2008xx} to hold for conformal plasmas with a dual description in two-derivative gravity, and which persists at the next order in the inverse 't Hooft coupling of $\mathcal{N}=4$ SYM \cite{Grozdanov:2014kva}. In our computation it follows from the cubic influence functional, with $\tau_\Pi$ left free and for any value of $\tau_\omega$. The same three combinations \eqref{eq:SecondOrderFixed}, and no other, are fixed by the seventh order of the interaction of three shear modes of Section~\ref{sec:VVVExample}, so that \eqref{eq:HYRelation} also follows from this channel. At $d=4$, the coefficients $\lambda_1$ and $\lambda_2$ were obtained from retarded three-point functions in \cite{Arnold:2011ja,Saremi:2011nh}, where $\tau_\Pi$ is determined by the two-point function.

The relation \eqref{eq:HYRelation} can be understood within the classification of hydrodynamic transport of \cite{Haehl:2015pja}. There, the non-dissipative constitutive relations which follow from a scalar functional of the hydrodynamic fields, which the authors call Class L, satisfy two relations among the second-order coefficients of a conformal fluid. They state that the coefficient of a dissipative term quadratic in the shear tensor vanishes, and that the same is true of a non-dissipative term bilinear in the shear and the vorticity tensors, which is not generated by such a functional. In flat space the curvature coefficient $\kappa$ does not contribute, and the two relations combine into \eqref{eq:HYRelation} \cite{Haehl:2015pja}. Our result is therefore consistent with Class L, but it cannot test the two relations separately, which would require the coupling of the fluid to the curvature of the background.

It was also noticed in \cite{Haehl:2015pja} that, in the derivation of \cite{Haack:2008xx}, the combination \eqref{eq:HYRelation} is given by a quantity evaluated at the horizon, which vanishes in two-derivative gravity. It would be interesting to understand whether, in our computation, \eqref{eq:HYRelation} can be traced to the contributions localized at the horizon discussed above.

\bigbreak
\noindent \textbf{Exchange diagrams.} At quartic order in the amplitudes, the influence functional receives two kinds of contributions at tree level. The first kind are the contact diagrams of the quartic vertices of the gravitational action. The second kind are the exchange diagrams, in which two of the cubic vertices of Section~\ref{sec:Vertices} are joined by a bulk-to-bulk propagator.

Together with the cubic terms, the quartic terms determine the four-point functions of the stress tensor at leading order at large $\ceff$. They also control the non-Gaussian cumulants of the hydrodynamic fluctuations, whose evolution has been studied within hydrodynamics in \cite{An:2020vri}.

In addition, the quartic terms allow for a new test of the holographic construction. Expanding the ideal constitutive relation to third order in the densities, we obtain quartic terms of the hydrodynamic action whose coefficients are fixed by thermodynamics. As for the examples of this paper, the comparison of these terms with the Witten diagrams would involve no adjustable parameter, and it would test the exchange diagrams together with the quartic contact vertices.

We notice that the technology required for the exchange diagrams is already available. It was argued in \cite{Loganayagam:2022zmq} that tree-level exchange diagrams of designer scalars on the grSK geometry can be computed from the ingoing boundary-to-bulk propagator alone. Just as the contact diagrams, they reduce to integrals over a single copy of the exterior. For the gravitational perturbations, the internal lines carry the designer scalars of the three sectors of Section~\ref{sec:backgeo}, with the moduli held fixed at the boundary, and the vertices are those of Section~\ref{sec:Vertices}.

The new element is that the explicit poles of the vertices at the horizon now appear at two points of the radial integrals. We expect them to be treated by the localized contributions of Section~\ref{sec:WittenEval}.

\bigbreak
\noindent \textbf{Loops and long-time tails.} The influence functional computed in this paper is proportional to $\ceff$, and it follows from the classical gravitational action. The statistical fluctuations of hydrodynamics, however, are suppressed by the entropy density, i.e. by $1/\ceff$, and their nonlinear effects correspond to loops in the bulk \cite{Kovtun:2003vj,Caron-Huot:2009kyg}.

At tree level, the fluctuations enter the influence functional through its PPF terms, which describe the non-Gaussian couplings of the noise to the hydrodynamic modes. In the effective field theory of \cite{Haehl:2015uoc,Haehl:2018lcu}, which is formulated in the limit of high temperature, these couplings are determined at first order in gradients by the shear and bulk viscosities and by their dependence on the temperature. It was suggested in \cite{Haehl:2018lcu} that these predictions be verified by a direct computation of the correlation functions. The PPF term of the vertex $VVV$ of Section~\ref{sec:VVVExample}, expanded at small $\beta\vw$, could provide such a test.

At leading order in $\beta\vw$, the contributions of \eqref{eq:VVVC4} to the terms with two difference fields cancel between the PFF and the PPF terms, so that these terms start with \eqref{eq:VVVC5}, at the order of the first-order noise couplings of \cite{Haehl:2018lcu}. Their comparison depends on the relation between the moduli and the fields of \cite{Haehl:2018lcu} beyond linear order. On the one hand, in \cite{Haehl:2018lcu} the momentum density contains a contribution of the fluctuations. On the other hand, the terms of \eqref{eq:CDecomposition} which are proportional to the kernels of the retarded fields correspond to a redefinition of the response field, which in turn shifts the noise couplings. We leave a complete comparison, which would also involve noise couplings of second order in gradients that are not given explicitly in \cite{Haehl:2018lcu}, for future work.

The best known nonlinear effect of the fluctuations is the long-time tail. The coupling of the stress tensor to pairs of sound and shear modes produces a power-law decay at late times of its correlation functions at zero wavenumber \cite{Kovtun:2003vj}. In holography, this decay is reproduced by a one-loop computation in Einstein gravity \cite{Caron-Huot:2009kyg}.

From the point of view of the effective action, the long-time tail is a one-loop diagram of the boundary theory, built from the cubic vertices of the influence functional and the Gaussian propagators of the moduli. The vertex $TVV$ of Section~\ref{sec:TVVExample} is precisely the coupling of a pair of shear modes to the tensor components of the stress tensor. The vertices $TVS$ and $TSS$ give the corresponding couplings to pairs which contain sound modes. With our results we therefore have the vertices of this one-loop diagram beyond the ideal order, and it would be interesting to compare the resulting corrections to the tail with a loop computation in the bulk.

Rules for bulk loops on the grSK geometry have recently been proposed for scalar fields with non-derivative interactions \cite{Loganayagam:2025ell}. Their extension to the derivative interactions of gravity would allow for such a comparison.

\section*{Acknowledgements}
We are grateful to Levin Specht, who took part in the initial stages of this project and wrote a first code for the computation of the cubic vertices, which served as a reference for the code used in this work. JV would also like to thank Mukund Rangamani for useful discussions. JV is supported by the Deutsche Forschungsgemeinschaft (DFG) under Grant No 406116891 within the Research Training Group RTG 2522/1. LC would like to thank Mario Flory for the encouragement to seek research opportunities abroad, as well as for additional support. LC's work is supported by the Polish National Science Centre (NCN) grant 2021/42/E/ST2/00234. LC was also supported by the European Union's Erasmus+ programme (Project No. 2024-1-PL01-KA131-HED-000228791). LC is grateful to colleagues at Friedrich Schiller University Jena for their warm hospitality during the stay, when most of LC's contribution to this work was carried out.

The mathematica files necessary to reproduce our work are openly available at \cite{Chawla:2026code}. Some of the calculations of this paper were done with the AI model Claude (Anthropic) through the Wolfbook VS Code extension (\url{https://github.com/vanbaalon/wolfbook}), and checked by the authors. In particular, we employed Claude code to evaluate the Witten diagrams for VSS and VVS vertices following the scheme implemented in VVV and TVV vertices as developed by the authors, as well as for a thorough check of unitarity and KMS conditions for all the vertices. Claude was also used in the writing of the draft.

\appendix

\section{Planar harmonics}\label{App:Har}
Here we present some basic definitions regarding the planar harmonics of $\mathbb{R}^{d-1,1}$. These planar harmonics are defined to be eigenfunctions of the operators $i\partial_v$ and $-i\vec{\nabla}$ with eigenvalues $\vw$ and $\vk$, respectively. Furthermore, we require them to carry a representation of $SO(d-2)$. For our purposes here it suffices to consider scalar, vector and tensor representations: $\{\Sh(v,\vx|\vw,\vk),\Vh^{\alpha}_i(v,\vx|\vw,\vk),\Th^{\sigma}_{ij}(v,\vx|\vw,\vk)\}$, where the vector and tensor harmonics are required to be transverse:
\begin{equation}\label{eq:TransvCond}
\partial_i\Vh^{i}_{\alpha}(v,\vx|\vw,\vk) = 0\,, \qquad \partial_i\Th^{ij}_{\sigma}(v,\vx|\vw,\vk) = 0\,,
\end{equation}
and the tensor harmonics are also required to be symmetric in spatial indices and traceless. It is then easy to see that there are $N_V=d-2$ independent vector harmonics and $N_T=\frac{d(d-3)}{2}$ tensor harmonics, while there is a single scalar harmonic given simply by a plane wave: $\Sh(v,\vx|\vw,\vk) = e^{-i\vw v+i\vk\cdot\vx}$.

These harmonics are also constructed such as to satisfy orthonormality relations of the form:
\begin{equation}\label{eq:OrtHar}
\begin{split}
\int d^{d}x \,\Sh^{*}(v,\vx|\vw',\vk')\,\Sh(v,\vx|\vw,\vk) &= (2\pi)^{d}\delta(\vw-\vw')\delta^{d-1}(\vk-\vk')\,,\\
\int d^{d}x \,\left(\Vh_i^{\alpha}(v,\vx|\vw',\vk')\right)^{*}\,\Vh^{i\,\beta}(v,\vx|\vw,\vk) &= (2\pi)^{d}\delta(\vw-\vw')\delta^{d-1}(\vk-\vk')\delta^{\alpha\beta}\,,\\
\frac{1}{2}\int d^{d}x \,\left(\Th^{\sigma}_{ij}(v,\vx|\vw',\vk')\right)^{*}\,\Th^{ij\, \sigma'}(v,\vx|\vw,\vk) &= (2\pi)^{d}\delta(\vw-\vw')\delta^{d-1}(\vk-\vk')\delta^{\sigma\sigma'}\,,\\
\end{split}
\end{equation}
which enforce momentum and frequency conservation.

Finally, we also introduce descendant harmonics of the vector and scalar harmonics, given by:
\begin{equation}\label{eq:HarDes}
\Vh^{\alpha}_{ij} =-\frac{i}{|\vk|}\left(\partial_i\Vh^{\alpha}_j + \partial_j\Vh^{\alpha}_i\right) \,,  \quad \Sh_i = \frac{1}{k}\partial_i \Sh\,, \quad \ShT_{ij} = \frac{1}{k^2}\left(\partial_i\partial_j - \frac{\delta_{ij}}{d-1}\vec{\partial}^2\right)\Sh\,.
\end{equation}
These descendant harmonics allow us to decompose $SO(d-1)$ tensor structures into their longitudinal and transversal components.

Finally, we note that these harmonics have been defined with respect to the ingoing time coordinate $v$. At the AdS boundary, however, $v$ coincides with the Schwarzschild time coordinate $t$; we shall therefore use $t$ to denote the boundary time coordinate, reserving $v$ for the associated ingoing bulk time.

\section{Solutions to equations of motion}\label{App:GravSol2}
In this appendix we summarize the solutions to equations \eqref{eq:EOMT}, \eqref{eq:EOMX}, and \eqref{eq:EOMZ}. The first two of these equations are of the designer form \eqref{eq:EOMDes}, which in terms of the dimensionless variables \eqref{eq:dimlessFM} reads
\begin{equation}\label{eq:EOMDesDimless}
\frac{1}{r^{\ann}}\DPlus\left(r^{\ann}\DPlus\Phi_{\ann}\right)+ \rH^2\left(\mw^2-\mq^2 f\right)\Phi_{\ann} = 0\,,
\end{equation}
with $\ann=d-1,1-d$ for tensor and vector perturbations, respectively. It will be useful to do a change of variables $\ri=\frac{\rH}{r}$\footnote{For the equation of motion of scalar perturbations we also perform a re-definition $\Lk(r) = \rH^2\Lk(\ri)$.}.

Using the parameterization \eqref{eq:GinExp}, and expanding the equation of motion order by order in frequency and momenta, we can determine the functions $\Mser{\ann}{m,2n}(\ri)$ up to fourth order as:

\begin{equation}\label{eq:MSerSol}
\begin{split}
\Mser{\ann}{1,0}(\ri) &= \int_{0}^{\ri}\frac{d\ri'}{f(\ri')} (1-\ri'^{\ann})\,,\\ 
\Mser{\ann}{2,0}(\ri) &= -\int_{0}^{\ri} \frac{d\ri'}{f(\ri')}\ri'^{\ann}\Dfnh{\ann}{2,0}(\ri')\,,\\ 
\Mser{\ann}{0,2}(\ri) &= \frac{1}{1-\ann}\int_{0}^{\ri} \frac{d\ri'}{f(\ri')} \ri'\left(1-\ri'^{\ann-1}\right)\,,\\ 
\Mser{\ann}{3,0}(\ri) &= 2\int_{0}^{\ri} \frac{d\ri'}{f(\ri')} \ri'^{\ann}\Mserh{\ann}{2,0}(\ri')\,, \\ 
\Mser{\ann}{1,2}(\ri) &= 2\int_{0}^{\ri} \frac{d\ri'}{f(\ri')} \ri'^{\ann}\Mserh{\ann}{0,2}(\ri')\,, \\ 
\Mser{\ann}{4,0}(\ri) &=  2\int_{0}^{\ri} \frac{d\ri'}{f(\ri')} \ri'^{\ann}\left[\Mserh{\ann}{3,0}(\ri') + \frac{1}{2}\Dfnh{\ann}{3,0}(\ri')\right]\,, \\ 
\Mser{\ann}{2,2}(\ri) &= 2\int_{0}^{\ri} \frac{d\ri'}{f(\ri')} \ri'^{\ann}\left[\Mserh{\ann}{1,2}(\ri') - \frac{1}{1-\ann}\left(\Dfnh{\ann}{1,2}(\ri')-\Mserh{\ann}{2,0}(\ri')\right)\right]\,,\\
\Mser{\ann}{0,4}(\ri) &= \frac{1}{1-\ann} \int_0^{\ri}\frac{d\ri'}{f(\ri')} \ri'^{\ann}\left[\Mserh{\ann}{0,2}(\ri')-\Mserh{2-\ann}{0,2}(\ri')\right]\,,
\end{split}
\end{equation}
where we introduced the notation $\hat{F}(\ri)\equiv F(\ri)-F(1)$ in order to guarantee regularity of the solution at the horizon.

 The special functions $\Dfn{\ann}{n,m}$ are similarly defined in terms of integrals as
\begin{equation}\label{eq:DfnSol}
\begin{split}
\Dfn{\ann}{2,0}(\ri) &= \int^{\ri} \frac{d\ri'}{f(\ri')}\left(\ri'^{\ann}-\ri'^{-\ann}\right)\,,\\ 
\Dfn{\ann}{1,2}(\ri) &= \int^{\ri} \frac{d\ri'}{f(\ri')}\ri' \Dfnh{\ann}{2,0}(\ri')\,,\\ 
\Dfn{\ann}{3,0}(\ri) &= \int^{\ri} \frac{d\ri'}{f(\ri')}\ri'^{\ann}\Dfnh{\ann}{2,0}(\ri')^2\,.\\ 
\end{split}
\end{equation}

In these definitions we took care not to specify the lower limit of the integrals, since they do not converge in the limit $\ri\rightarrow0$. The condition we employ to fix this remaining ambiguity is to fix the asymptotic behavior as $\ri\rightarrow0$ so that there are no constant contributions. For instance
\begin{equation}
\Dfn{\ann}{2,0}(\ri) = \frac{1}{\ann-1}\ri^{1-\ann} + \frac{1}{1+\ann}\ri^{1+\ann} + \cdots\,,
\end{equation}
where the ellipsis stands for terms of at least order $\ri$. With this condition, the value $\Dfn{\ann}{2,0}(1)$ is fully determined.

The solution for the scalar perturbations can be written almost entirely in terms of the same functions as the tensor perturbations:
\begin{equation}\label{eq:ZSolGrad}
\begin{split}
\Mser{\MZ}{m,0}(\ri) &= \Mser{d-1}{m,0}(\ri)\,, \\ 
\Mser{\MZ}{0,2}(\ri) &= -\frac{d-3}{d-1}\Mser{d-1}{0,2}(\ri)\,,\\ 
\Mser{\MZ}{1,2}(\ri) &= -\frac{d-3}{d-1}\Mser{d-1}{1,2}(\ri) + \frac{4(d-2)}{d(d-1)}\Mser{d-1}{0,2}(\ri)\,, \\ 
\Mser{\MZ}{2,2}(\ri) &= -\frac{d-3}{d-1}\Mser{d-1}{2,2}(\ri) + \frac{4}{d(d-1)}\left(\Mser{d-1}{0,2}(\ri)-\Mser{d-1}{2,0}(\ri)\right) \\
&\quad
+\frac{2}{d(d-1)}\left(\Dfn{\MZ}{2,2}(\ri)+2\Dfn{d-1}{1,2}(\ri)-\frac{1}{d-2}\frac{\ri^{4-d}}{d-4}\right)\,, \\ 
\Mser{\MZ}{0,4}(\ri) &= \frac{(d-3)^2}{(d-1)^2}\Mser{d-1}{0,4}(\ri) + \frac{4(d-3)}{d(d-1)^2}\Mser{d-1}{0,2}(\ri) + \frac{2}{d(d-1)^2(d-2)}\Dfn{\MZ}{0,4}(\ri)\,,
\end{split}
\end{equation}
where the two new functions are
\begin{equation}\label{eq:DfnZ}
\begin{split}
\Dfn{\MZ}{0,4}(\ri) &= \int^{\ri}\frac{d\ri'}{f(\ri')}\ri'^{d-1}\left(1-\ri'^{4-2d}\right)\,, \\ 
\Dfn{\MZ}{2,2}(\ri) &= \int^{\ri}\frac{d\ri'}{f(\ri')}\ri'^{d-1}\left[2\Dfnh{\MZ}{0,4}(\ri) - \frac{1}{d-2}\left(1-\ri^{4-d}\right)\right]\,,
\end{split}
\end{equation}
which together with the explicit term in $\Mser{\MZ}{2,2}(\ri)$ are responsible for the divergent behavior of the field $\MZ(\ri)$ in the limit $\ri\rightarrow0$.

For the purpose of evaluating the on-shell gravitational action, we need to compute the boundary limit of the conjugate momentum. For $\ann=d-1,1-d$, the evaluation of the conjugate momenta to fourth order in the gradient expansion is
\begin{equation}\label{eq:DesKernel}
\begin{split}
\frac{1}{\rH^{\ann+1}}\Kin_{\ann}(\omega,k) &= -\frac{1}{\rH^{\ann+1}}\lim_{r\rightarrow\infty}\left( \pi_{\ann} + \text{c.t.}\right) \\ 
&=
-i\mw + \frac{\mq^2}{1-\ann} + \Dfn{\ann}{2,0}(1)\mw^2 -2i\Mser{\ann}{0,2}(1)\mw\mq^2 - 2i\Mser{\ann}{2,0}(1)\mw^3\\
&\quad
+\left[\Mser{\ann}{0,2}(1)-\Mser{2-\ann}{0,2}(1)\right]\frac{\mq^4}{1-\ann} - \left[2\Mser{\ann}{3,0}(1)-\Dfn{\ann}{3,0}(1)\right]\mw^4 \\ 
&\quad 
+2\left[\Mser{\ann}{1,2}(1) + \frac{\Mser{\ann}{2,0}(1)+\Dfn{\ann}{1,2}(1)}{\ann-1}\right]\mw^2\mq^2\,,
\end{split}
\end{equation}
while for the scalar mode the kernel is given in \eqref{eq:SoundKernel}.

\section{Cubic order perturbations of the gravitational action in xAct}\label{App:IntVert}
In this appendix, we explain the technical aspects of the calculation of gravitational interaction vertices presented in the section \ref{sec:Vertices}. We perform the computations with \texttt{xAct}, a suite of packages for tensor computer algebra in Wolfram Mathematica \cite{xAct}. This framework gives us the advantage of manipulating abstract tensors in arbitrary dimension, and includes an additional layer of component based calculations. Below we describe the ingredients needed to obtain the interaction vertices and how each is implemented in our code. While we keep the index conventions of footnote~\ref{fn:conventions} throughout this appendix, with $A, B, \ldots$ running over the full $(d+1)$-dimensional bulk spacetime, note that the code uses Greek letters for these indices.

\paragraph{Geometric Setup.} We set up the geometry of the problem with \texttt{xTensor},
the abstract tensor calculus package of the \texttt{xAct} suite. \texttt{xTensor} allows manifolds of
arbitrary dimension to be defined, with the dimension given
either as a positive integer or as a symbolic constant, and
it also handles products of such manifolds. A metric is defined on a manifold by introducing a symmetric tensor, specifying the sign of its determinant, and naming its associated covariant derivative. The corresponding Levi-Civita connection\footnote{\texttt{xTensor} treats the Christoffel
symbols as a genuine tensor, namely the difference between
two covariant derivatives. The reference derivative is the
`partial' derivative \texttt{PD}, an arbitrary but fixed
flat, torsion-free covariant derivative. This lets any
covariant derivative of a tensor be rewritten as \texttt{PD} acting on that tensor plus Christoffel terms. In \texttt{xTensor}, the derivative \texttt{PD} is written without reference to coordinates; the companion package \texttt{xCoba} complements this construction by defining `partial' derivatives adapted to particular coordinate systems.} and the associated curvature tensors are then generated automatically.

To construct the background solution of \eqref{eq:BHSol},
we exploit its warped product structure.
Formally, the background spacetime is a product manifold $M = M_1 \times M_2$
of a two-dimensional orbit space $M_1$
and a $(d-1)$-dimensional Riemannian manifold $M_2$,
with line element
\begin{equation}
  ds^2 = g_{AB}\,dx^A dx^B
  = g_{1\,ab}(x^c)\,dx^a dx^b
  + \rho^2(x^c)\,g_{2\,ij}\,dx^i dx^j ,
\end{equation}
where the warp factor $\rho$ is a scalar function on $M_1$.

We first define $M_1$ with \texttt{DefManifold},
giving it dimension $2$,
and then $M_2$, whose dimension $d-1$ is symbolic,
with $d$ declared as a constant
through \texttt{DefConstantSymbol}.
Using \texttt{DefMetric}, we define on $M_1$
a metric $g_{1\,ab}$ of Lorentzian signature,
$\operatorname{sign}(\det g_1) = -1$,
whose components are left unspecified.\footnote{%
The components of $g_1$ are fixed later
by introducing ingoing coordinates on $M_1$.}
On $M_2$, we define a flat Euclidean metric $g_{2\,ij}$
with $\operatorname{sign}(\det g_2) = +1$.
Flatness is imposed with the option
\texttt{FlatMetric $\rightarrow$ True},
so all curvature tensors of $g_2$ vanish identically. We then construct the product manifold $M$
with \texttt{DefManifold} from its factors $M_1$ and $M_2$.
The warped product metric $g_{AB}$
is defined with \texttt{DefProductMetric}.
This command takes the tangent bundles of the two factors
together with a scale factor for each:
$1$ for $M_1$ and $\rho$ for $M_2$.
Each block of the metric is multiplied by the square of its scale factor, which produces the factor $\rho^2$ in front of $g_{2\,ij}$ in the line element above. The scale factor of $M_2$ is thus the warping function $\rho$.\footnote{%
In practice, we first specify a chart of ingoing coordinates
on $M_1$ and then take the coordinate scalar \texttt{r[]}
as the scale factor, so that $\rho = r$.
A warped product metric can, however, be defined
without a prior choice of coordinates.}

The Gibbons--Hawking term in \eqref{eq:EHAction} also requires the geometry of a cutoff surface near the asymptotic boundary. In the code, we encode this surface through its unit normal: a covector $n_A$ on $M$ defined with \texttt{DefTensor} and normalized as $g^{AB}n_A n_B = +1$. Together with the metric $g_{AB}$, the unit normal is all that this surface's induced metric and extrinsic curvature require. The location of the cutoff surface enters only later, when the components of $n_A$ are fixed to describe a particular surface on which the Gibbons–Hawking term is then evaluated.

From $n_A$, we construct the induced metric $\tilde{\gamma}_{AB}$
with the option \texttt{InducedFrom} $\rightarrow$ $\{g,n\}$ of \texttt{DefMetric},
fixing its signature by $\operatorname{sign}(\det\tilde{\gamma}) = -1$.
\texttt{xTensor} does not introduce
a separate $d$-dimensional manifold for the surface.
Instead, it defines the induced metric
as a tensor on $M$ orthogonal to the unit normal,
\begin{equation}\label{eq:InducedAbs}
  \tilde{\gamma}_{AB}
  = g_{AB} - \frac{n_A n_B}{g^{CD}n_C n_D}
  = g_{AB} - n_A n_B \,,
  \qquad
  \tilde{\gamma}_{AB}\, n^B = 0 \,,
\end{equation}
where $n^A = g^{AB}n_B$. Its pullback to the cutoff surface
gives the induced metric used in the main text,
which carries indices intrinsic to the surface. The trace of the extrinsic curvature,
which appears in the Gibbons--Hawking term,
then reduces to the divergence of the unit normal,
\begin{equation}\label{eq:KTrace}
  K = \tilde{\gamma}^{AB}\,\nabla_A n_B
  = \nabla^A n_A \,,
\end{equation}
since $n^B \nabla_A n_B
= \tfrac{1}{2}\nabla_A\!\left(n^B n_B\right) = 0$ for a normal of constant norm.\footnote{The symbol $\nabla$ represents the covariant derivative associated with the metric $g_{AB}$.} In our code, we directly implement the second equality of \eqref{eq:KTrace} to express the trace of the extrinsic curvature.
\paragraph{Coordinate Charts and Canonicalization.} In Section \ref{sec:backgeo}, the metric perturbations were decomposed into designer scalars and planar harmonics using ingoing Eddington–Finkelstein coordinates adapted to the AdS$_{d+1}$ black brane. To implement this decomposition, we work with the \texttt{xCoba} package that allows us to define coordinate charts and perform computations involving tensor components.

We define a chart, \texttt{chart1}, on the orbit space $M_1$ by declaring the coordinates $v$ and $r$ as scalar fields and assigning them the component indices $0$ and $1$, respectively.\footnote{The background metric in \eqref{eq:BHSol} does not depend on the spatial coordinates, so raising and lowering indices with it introduces no explicit dependence on them. Moreover, when working with the metric perturbations, we implicitly absorb the plane wave into the designer scalars and keep spatial derivatives acting on it in symbolic form rather than evaluating them. Therefore, no coordinate chart on $M_2$ needs to be specified.} To specify the components of the metric $g_{1\, ab}$ in these coordinates, we construct a matrix array $\{\{-r^2\,f(r), 1\}, \{1, 0\}\}$ and assign it to $g_1$ in the $\{\partial_v, \partial_r\}$ basis by means of the \texttt{MetricInBasis} command. Along with the chart, \texttt{xCoba} defines a `partial' derivative, \texttt{PDchart1}. This is a flat, torsion-free covariant derivative, called the \textit{parallel derivative}\footnote{The parallel derivative is defined for both coordinate and non-coordinate bases. In the latter case, the derivative is flat but has non-vanishing torsion, and the associated Christoffel tensor is not symmetric in its covariant indices.} in the \texttt{xCoba} documentation. It comes with a Christoffel tensor, \texttt{ChristoffelPDchart1}, which encodes the difference between the actions of \texttt{PDchart1} and \texttt{PD} on tensors. We identify \texttt{PDchart1} with \texttt{PD} by taking the local coordinates of the chart to be adapted to \texttt{PD}, and we accordingly declare \texttt{ChristoffelPDchart1} to vanish. In practice, we implement this identification through replacement rules that substitute \texttt{PDchart1} for every occurrence of \texttt{PD} carrying abstract or chart indices on $M_1$. We then define a new Christoffel tensor, \texttt{ChristoffelCD1PDchart1}, that relates the covariant derivative of $g_1$ directly to \texttt{PDchart1}, and use the \texttt{MetricCompute}\footnote{The \texttt{MetricCompute} command is central to computations in \texttt{xCoba} because it calculates and stores components of all the curvature tensors associated to a metric in a chart.} command to compute and store its components from the metric components. Finally, we replace the abstract Christoffel tensor \texttt{ChristoffelCD1} of the metric $g_1$ by \texttt{ChristoffelCD1PDchart1}.

Working with partial derivatives in a particular coordinate basis, however, comes at a price: it interferes with the algorithm concerning the canonicalization of tensorial expressions in the \texttt{xTensor} framework. To bring an expression to its canonical form, \texttt{xTensor} utilizes the command \texttt{ToCanonical}\footnote{For details of the canonicalization procedure, see the \texttt{xTensor} documentation \cite{xAct}.} which involves (among other steps) sorting factors within each term and permuting free indices following the companion package \texttt{xPerm}. When an expression contains a metric together with a derivative that is not compatible with it, \texttt{ToCanonical} switches to a more careful but considerably slower internal routine, which rewrites the offending derivative in terms of the Levi-Civita connection and thereby generates a large number of Christoffel tensors. This is precisely the situation we encounter here, and in practice the canonicalization then either fails or becomes prohibitively slow. A brute-force fix to this problem was devised in \cite{Specht}. First, the partial derivatives of the pre-defined tensors are themselves defined as new tensors; the original expressions are then rewritten in terms of these new tensors and canonicalized with \texttt{ToCanonical}; finally, the new tensors are replaced back by the corresponding partial derivatives of the original tensors. In our code, this procedure is implemented in the routine \texttt{MyToCanonical}. Although this is an admittedly crude fix to the canonicalization problem, it works remarkably well, especially in the calculation of the vertices where hundreds of terms must be canonicalized before the result can be brought into a manageable form.
\paragraph{Perturbations of the metric and hypersurface quantities.}
In the \texttt{xPert} package of the \texttt{xAct} suite,
perturbations of the metric and of other tensor fields
are represented as abstract tensors.
The command \texttt{DefMetricPerturbation} introduces
a perturbation parameter $\epsilon$
and a symmetric rank-$(0,2)$ tensor
that represents the metric perturbation to arbitrary order.
The perturbative order is specified by an additional label index,
as in \texttt{h[LI[n], -A, -B]}.
Since we work with linearized perturbations in this work,
all perturbations of order higher than one are set to zero
by the replacement rule \texttt{bgfield}.

The \texttt{Perturbation} command,
with the perturbative order as its second argument,
returns the perturbation of a given expression.
If a perturbation has been explicitly defined for a tensor,
as for the metric through \texttt{DefMetricPerturbation},
the command returns the corresponding perturbation tensor directly.
Otherwise, it returns an unexpanded perturbation $\Delta^{n}[T]$.
Here $T$ denotes the tensor and $n$ the perturbative order.
For the inverse metric and the curvature tensors,
the command \texttt{ExpandPerturbation} expresses
these unexpanded perturbations
in terms of the metric perturbation
by means of the explicit expansion formulas implemented in \texttt{xPert}.
The rule \texttt{bgfield} is applied afterwards.

Since \texttt{DefMetricPerturbation} applies to an arbitrary metric,
the perturbation of the induced metric,
denoted \texttt{h$\gamma$} in our code,
is defined in the same manner.
This definition is, however, formal:
it does not relate \texttt{h$\gamma$}
to the perturbation of the spacetime metric.
The induced metric is constructed from the spacetime metric
and the unit normal to the hypersurface.
Its perturbation is therefore determined
by the perturbations of both quantities.
To express the perturbation of the induced metric
in terms of \texttt{h},
the perturbation of the unit normal must first be constructed, as described next.

In the previous subsection,
we constructed an ingoing coordinate chart on the orbit space.
In these coordinates,
the hypersurface near the asymptotic boundary
of the background spacetime
is a surface of constant $r$.
Up to orientation,
its unit normal is therefore fixed by the gradient of $r$,
\begin{equation}\label{eq:NormalAbs}
  n_A
  = \frac{\partial_A r}
         {\sqrt{g^{BC}\,\partial_B r\,\partial_C r}}
  = \frac{\partial_A r}{\sqrt{g^{11}}}\,.
\end{equation}
Equation~\eqref{eq:NormalAbs} gives the unperturbed unit normal
in the ingoing chart.
Its perturbations come from perturbing
the inverse metric in the denominator.
To compute them,
we define a routine \texttt{npert[expr, pertorder]},
whose first argument is the expression to be perturbed,
and second argument is the perturbative order.
The routine first expands the inverse metric
up to the desired $n$-th order in perturbations:
\begin{align}
  g_{\text{pert}}^{BC}
  &= g^{BC}
   - \epsilon\, h^{BC}
   + \epsilon^{2}\, h^{BD} h_{D}{}^{C}
   - \cdots + (-1)^{n} \epsilon^{n}\,
     h^{BA_{1}} h_{A_{1}}{}^{A_{2}}
     \cdots h_{A_{n-1}}{}^{C}\,.
\end{align}
Next, it replaces the abstract indices $B$ and $C$
with the chart index $1$.
Finally, it inserts the resulting expression
into Eq.~\eqref{eq:NormalAbs}
and expands it as a power series
in the perturbation parameter $\epsilon$.
The coefficient of $\epsilon^{n}$
is the $n$-th order perturbation of the unit normal
divided by $n!$.
In practice,
we do not define the background unit normal separately and read it off as the zeroth-order term of this series.
With the perturbations of both the metric $g$
and the unit normal available,
we define a replacement rule, \texttt{h$\gamma$Rule},
that expresses the perturbations of the induced metric
\texttt{h$\gamma_{AB}$} in terms of them.%
\footnote{%
  The perturbation of the Gibbons--Hawking term
  requires the perturbation of the determinant
  of the induced metric.
  This involves tensors with mixed index positions,
  such as \texttt{h$\gamma_{A}{}^{B}$},
  and traces, such as \texttt{h$\gamma_{A}{}^{A}$}.
  To handle such terms,
  we first lower all indices with $g$
  and then apply \texttt{h$\gamma$Rule}.%
}
\paragraph{Decomposition of linearized metric perturbations.}
Now that we have set up the treatment of perturbations with the \texttt{xPert} package,
we describe how our code includes the decomposition of the metric perturbations
into the tensor, vector and scalar sectors discussed in Section~\ref{sec:backgeo}.
In particular, we construct the fields and harmonics that appear in
\eqref{eq:TensorPert}, \eqref{eq:VectorPert} and \eqref{eq:ScalarPert},
and implement the properties of harmonics.

For the tensor perturbations, we encode the scalar field%
\footnote{As discussed just before Section~\ref{sec:Vertices},
the plane-wave dependence is assumed to sit implicitly in the dynamical fields
rather than in the harmonic functions.}
$\Phi_{\sigma}(v,r,\vec{x})$ with the \texttt{DefTensor} command.
We define it on $M$ as an abstract scalar, \texttt{Phi[LI[k]]}, that carries a label index \texttt{LI[k]},
which accounts for both the polarization index and the momentum dependence%
\footnote{The label index for dynamical fields is equivalent to the super-index $\dq$
introduced in \eqref{eq:SINotation}.}.

We define a tensor harmonic, \texttt{THarm[LI[k], -A, -B]}, as a symmetric $(0,2)$-tensor on $M$%
\footnote{Although the tensor harmonics live on the plane $\mathbb{R}^{d-1,1}$,
we define them as general tensors with full spacetime indices.
We keep track of the particular index structure of the harmonics
when we apply the replacement rules for each perturbation sector.}
with a label index \texttt{LI[k]} that accounts for the polarization index and the momentum label%
\footnote{\texttt{xAct} gives no specific role to a label index \texttt{LI[k]}. Its meaning becomes apparent from the context in which it is used, for example in the implementation of the transversality condition.
This flexibility spares us from tracking separate indices for the fields and for the harmonics.}.
We implement the tracelessness condition as an additional rule
that sets any tensor harmonic whose two spatial indices
are contracted with each other to zero.
As discussed above, the harmonics are constant tensors,
and we impose this with rules that set to zero
any \texttt{PD} or \texttt{PDchart1} operator
acting on a tensor harmonic with spatial indices.
Finally, we define a routine that implements the transversality condition
and can be used for both the tensor and the vector harmonics.
The routine \texttt{transv[harmonic\_, field\_]} takes the name of the harmonic
as its first argument and the corresponding field as its second.
It defines a rule that sets an expression to zero when two conditions hold.
First, the expression is the product of a harmonic carrying a label index \texttt{LI[k]}
and a \texttt{PD} operator acting on a field with the same label index.
Second, one of the spatial indices of the harmonic
is contracted with the spatial index of \texttt{PD}.
Here, the label index serves as a marker.
On the field, it tracks the momentum vector that would appear
if the spatial derivative were computed explicitly.
On the harmonic, it marks the momentum that the harmonic must be transverse to.
In practice, \texttt{transv} contains several more rules of this kind.
They account for terms with covariant or contravariant index placement
on the harmonic and the \texttt{PD} operator,
and for expressions including more partial derivatives or metrics
that appear alongside the harmonic and the \texttt{PD} acting on the field.
We call this routine once for each harmonic and its corresponding field,
so that \texttt{xAct} stores all these rules
and can apply them in later computations.

We now turn to the vector perturbations.
We use the \texttt{DefTensor} command to define two abstract scalar fields on $M$,
\texttt{Psiv[LI[k]]} and \texttt{Psir[LI[k]]},
which carry the field content of the vector perturbations.
These fields are related to the single designer scalar $X^{\alpha}(v,r,\vec{x})$ by
\begin{align}
    \Psi_v^{\alpha}(v,r,\vec{x})
    &= \frac{1}{r^{d-1}} \DPlus X^{\alpha}(v,r,\vec{x})\,,
    \qquad
    \Psi_r^{\alpha}(v,r,\vec{x})
    = -\frac{1}{r^{d-1}} \frac{d}{d r} X^{\alpha}(v,r,\vec{x})\,,
\end{align}
and they appear in \eqref{eq:VectorPert}.
We find it convenient to package these two fields
into an auxiliary field \texttt{Aux[LI[k], -B]},
which we define as a covector on $M$.
We then define replacement rules that set its $0$-component to $\Psi_v$
and its $1$-component to $\Psi_r$, where $0$ and $1$ are the component indices from the chart,
and that set all its other components to zero. The advantage of packaging $\Psi_v$ and $\Psi_r$ into the \texttt{Aux} field
is that the perturbed gravitational action can be simplified
in a covariant form,
in which \texttt{xAct} handles a single covector
instead of two separate scalars.
Only at the end do we apply the replacement rules
that expand \texttt{Aux} in terms of $\Psi_v$ and $\Psi_r$.

We define the vector harmonic \texttt{VHarm[LI[k], -A]}
as a covector on $M$ with a label index \texttt{LI[k]}.
Here, the label index carries the vector polarization
and labels the momentum that the harmonic is transverse to.
Again, we declare the harmonics to be constant
by requiring every partial derivative acting on them to vanish.
The transversality condition needs no new machinery,
because the routine \texttt{transv} already does the work.
We call it three times, each time with \texttt{VHarm} as the first argument
and with \texttt{Psiv}, \texttt{Psir} and \texttt{Aux}, in turn, as the second.

For the scalar perturbations, the scalar harmonics carry no structure
and reduce to the constant function $1$,
since the plane-wave dependence has been moved into the fields.
This simpler structure, however, gives a lot of freedom
in how the fields are organized,
as discussed around \eqref{eq:ScalarPert} in the main text.
We define the abstract scalar fields
\texttt{PhE[LI[k]]}, \texttt{PhO[LI[k]]} and \texttt{PhW[LI[k]]}
on $M$, each with a label index.
Following the structure of the scalar perturbations in \eqref{eq:ScalarPert},
we then organize them into an auxiliary symmetric $(0,2)$-tensor
\texttt{S[LI[k], -A, -B]} on $M$.

Next, we implement replacement rules
that package \eqref{eq:ScalarPert} into \texttt{S}.
We first impose block-diagonality,
so that every component of \texttt{S}
that mixes indices from $M_1$ and $M_2$ is set to zero.
The spatial sector of \texttt{S} is set to
\begin{align}
    S^k_{ij} := \frac{\PhW^{k}}{r^{d-4}}\, g_{2\,ij}\,.
\end{align}
The orbit-space sector of \texttt{S}
is specified through \texttt{SvrToValues}, which sets
\begin{align}
    S^k_{00} &:= \frac{1}{r^{d-3}}
    \left(\PhE^{k} - r f(r)\, \PhW^{k}\right)\,, \\
    S^k_{01} &:= \frac{1}{r^{d-1} f(r)}
    \left(\PhO^{k} - \PhE^{k} + r f(r)\, \PhW^{k}\right)\,, \\
    S^k_{11} &:= -\frac{1}{r^{d+1} f(r)^{2}}
    \left(2\left(\PhO^{k} - \PhE^{k}\right)
    + (d-1)\, r f(r)\, \PhW^{k}\right)\,.
\end{align}
It also defines replacement rules that express the components of \texttt{S}
with contravariant or mixed chart indices
in terms of these covariant components.
As in the vector sector, the idea behind this packaging
is to simplify the perturbed gravitational action in covariant form.
Only towards the end of the calculation do we expand \texttt{S},
using its spatial components and \texttt{SvrToValues}.
\paragraph{Calculation rules: tagging, perturbation sectors, and partial integration.}
We have built all the ingredients needed
to perturb the gravitational action \eqref{eq:EHAction}
to an arbitrary order.\footnote{We perturb the Einstein--Hilbert and Gibbons--Hawking terms of the gravitational action, but not the counterterms, for the reasons discussed at the end of Section~\ref{sec:WittenEval}.}
Along the way, we have also built the fields and harmonics
that decompose the metric perturbations
into the tensor, vector and scalar sectors.
The next step is to assign each type of perturbation
its scalar fields and harmonics,
and to insert this parametrization
into the cubic order gravitational action.

The gravitational action expanded to cubic order in metric perturbations
has hundreds of terms, summed together, of the schematic form:
\begin{equation}
  hhh\,, \qquad
  hh\,\nabla h\,, \qquad
  h\,\nabla h\,\nabla h\,, \qquad
  \ldots
\end{equation}
There is a lot of freedom in how each of these terms
can be expressed in the harmonic sectors.
Suppose we want a tensor--vector--scalar contribution.
In principle, any of the factors $h$ or $\nabla h$ in a term
can carry any of the perturbation sectors,
and nothing fixes which factor carries which sector.
A replacement rule acting on \texttt{h} cannot resolve this,
because it replaces all three copies of \texttt{h} in a term
with the same sector.

To extract the distinct sector contributions systematically, we split the perturbation tensor \texttt{h[LI[1], -A, -B]} into three ordered copies, \texttt{h1[LI[1], -A, -B]}, \texttt{h2[LI[1], -A, -B]} and \texttt{h3[LI[1], -A, -B]}, one for each factor of the perturbation in a term. This is implemented by the routine \texttt{taghTag}, which acts on a single term of the summed expression. It collects the factors of the term that contain the perturbation, either bare or acted on by derivatives, and splits powers of the bare perturbation into separate factors. It then replaces the perturbation in these factors with \texttt{h1}, \texttt{h2} and \texttt{h3}, in the order in which they appear in the product.%
\footnote{%
This order is the canonical ordering of factors in Mathematica
and carries no physical meaning.
The labelling only requires that each copy of the perturbation
carries a distinct tag.
If a term does not contain exactly three factors
of the perturbation,
\texttt{taghTag} returns it unchanged and issues a warning.}
The routine \texttt{TagExpr[expr\_]} expands the expression, applies \texttt{taghTag} to each term, and sums the terms back. After tagging, every term of the cubic order action contains each of \texttt{h1}, \texttt{h2} and \texttt{h3} exactly once. A sector can therefore be chosen independently for each of them.

For each tagged tensor and each sector, we then define two sets of replacement rules. The first set discards the components of a tagged tensor that do not belong to the desired sector by setting them to zero.
For the tensor sector, these are all components carrying an index on $M_1$. For the vector sector, they are the components with both indices on $M_1$ or both on $M_2$. For the scalar sector, they are the components that mix indices from $M_1$ and $M_2$. Each rule is written for abstract indices as well as for chart indices of \texttt{chart1}.
The second set expresses a tagged tensor's components that belong to the desired sector in terms of its fields and harmonics. For example,
\begin{itemize}
  \item In the tensor sector,
  the spatial components of \texttt{h1} are replaced by
  \texttt{r[]\^{}2 Phi[LI[k1]] THarm[LI[k1], i, j]}.
  \item In the vector sector,
  the mixed components are replaced by
  \texttt{r[]\^{}2 Aux[LI[k1], a] VHarm[LI[k1], i]}.
  \item In the scalar sector,
  \texttt{h1} is replaced as a whole
  by \texttt{S[LI[k1], ...]}.
\end{itemize}
The rules for \texttt{h2} and \texttt{h3} are the same,
with the labels \texttt{k2} and \texttt{k3}.
At this step, the label index \texttt{LI[1]},
which marks the perturbative order,
is replaced by the label index \texttt{LI[ki]}
of the dynamical fields.

To obtain the tensor--vector--scalar contribution,
for instance,
we apply the tensor rules to \texttt{h1},
the vector rules to \texttt{h2}
and the scalar rules to \texttt{h3}.
Each term of the result then contains
\texttt{Phi[LI[k1]]}, \texttt{Aux[LI[k2]]}
and \texttt{S[LI[k3]]}.
Since the three fields carry distinct label indices,
the contribution of each assignment of sectors
to \texttt{h1}, \texttt{h2} and \texttt{h3}
can be identified unambiguously.

The distinct label indices are also
what make the transversality condition work correctly.
The rules defined by \texttt{transv}
set a contraction to zero only when the harmonic
and the field acted on by \texttt{PD}
carry the same label index.
A tensor harmonic \texttt{THarm[LI[k1], i, j]}
is therefore treated as transverse
only to the momentum of \texttt{Phi[LI[k1]]},
and not to the momenta of the other two fields.

Since the three sectors are distinct, there are six assignments of them $($$TVS,$ $TSV,$ $STV,$ $VTS,$ $VST,$ $SVT)$
to \texttt{h1}, \texttt{h2} and \texttt{h3}, and we compute contributions from all of them. Because the three factors of perturbation in the cubic action do not enter on the same footing, contributions from different assignments are not equivalent upon relabeling \texttt{LI[ki]}. For instance, in a term of the form $h_1 \nabla h_2 \, h_3$,
the derivative acts only on the sector
assigned to \texttt{h2}.
Each assignment therefore gives
a distinct contribution,
and the tensor--vector--scalar vertex
is the sum of all of them.
The six results also place the fields
on different label indices.
For example, the TVS ordering gives
\texttt{Phi[LI[k1]]}, \texttt{Aux[LI[k2]]}
and \texttt{S[LI[k3]]},
whereas exchanging the sectors of \texttt{h1} and \texttt{h2}, \textit{i.e.} VTS ordering,
gives \texttt{Aux[LI[k1]]}, \texttt{Phi[LI[k2]]}
and \texttt{S[LI[k3]]}.
Terms that differ by a renaming
of the label indices
are therefore not recognized as like expressions,
and the sum cannot be simplified in this form.
We therefore sum the six results
and symmetrize over
\texttt{LI[k1]}, \texttt{LI[k2]} and \texttt{LI[k3]}
with \texttt{xSymmetrize}.
This brings every term
to a common labelling of the fields,
so that like terms combine
and the vertex is obtained
as a single expression.%
\footnote{%
Since the label indices are summed over in the action,
this symmetrization does not change its value.}

\texttt{xAct} cannot integrate,
so we work with the integrand of the action alone.
It then treats terms that differ by a total derivative
as different,
and they neither combine nor cancel.
We fix this with partial integration rules
that move a derivative from a field
onto the rest of the term.
The rule \texttt{PIiRule} does this
for two spatial derivatives on a field, schematically,
\begin{equation}
  Y\, \partial_i \partial^i F
  \;\rightarrow\;
  -\left(\partial_i Y\right) \partial^i F \,,
\end{equation}
where $F$ is a dynamical field
and $Y$ is a composite term containing two dynamical fields.\footnote{In vertex calculations, every term with dynamical fields is also multiplied by a prefactor, which is either a constant or a function of the radial coordinate $r$. These prefactors do not affect the rules for partial integration with respect to the spatial coordinates or $v$, since they do not depend on either.} In principle, this partial integration also produces a total-derivative term, $\partial_i \left( Y\, \partial^i F \right)$, which we omit from these rules because it vanishes. In a vertex calculation, the only spatial dependence of the full expression comes from a product of three plane waves. A spatial derivative acting on it therefore gives an overall factor proportional to $\vec{k}_1 + \vec{k}_2 + \vec{k}_3$, and this sum is zero by momentum conservation at the vertex. The rule \texttt{PIvRule} does the same for derivatives along $v$.
As another example, the rule \texttt{PIvRule3} manipulates terms of the form $c\, F F\, \partial_v F$ with $\partial_v c = 0$,
to become a total $v$-derivative
after symmetrizing over the label indices, and they vanish due to the requirement of energy conservation at a vertex. In the \textit{Partial Integration Rules} section of the code, we define rules of this kind that apply to all vertices. At the start of each vertex computation, we then list the partial integration rules needed to simplify that vertex.

\section{Details of the comparisons beyond the leading order}\label{App:NextOrder}
In this appendix we collect the ingredients of the comparisons at the next order in Sections~\ref{sec:VVVExample} and \ref{sec:TVVExample}, at the level of detail needed to reproduce them. Throughout we set $\rH=1$, so that the frequencies and momenta stand for $\mw$ and $\mq$, and we use the variable $\ri=\rH/r$.

\bigbreak
\noindent\textbf{Propagators.} At the orders considered, the propagators enter only through the functions $\Mser{\ann}{1,0}$ and $\Mser{\ann}{0,2}$ of \eqref{eq:MSerSol}, for $\ann=1-d$ and, for the tensor leg, $\ann=d-1$. We kept the second-order functions $\Mser{\ann}{2,0}$, $\Mser{\ann}{1,2}$ and $\Mser{\ann}{0,4}$ as unknown functions, and we verified that they drop out of all the terms used below. The four functions which remain can be written in closed form,
\begin{equation}\label{eq:MClosed}
\begin{split}
\Mser{1-d}{1,0}(\ri) &= I(\ri)-J(\ri)+\frac{\ri^{2-d}}{d-2}\,,\qquad \Mser{1-d}{0,2}(\ri) = \frac{\ri^{2-d}}{d(d-2)}\,,\\
\Mser{d-1}{1,0}(\ri) &= I(\ri)+\frac{1}{d}\log\left(1-\ri^d\right)\,,\qquad \Mser{d-1}{0,2}(\ri) = \frac{1}{2-d}\left(J(\ri)+\frac{1}{d}\log\left(1-\ri^d\right)\right)\,,
\end{split}
\end{equation}
where $I(\ri)$ is the function of \eqref{eq:BoltzI} and
\begin{equation}
I(\ri) = \ri\;{}_2F_1\left(1,\tfrac{1}{d};1+\tfrac{1}{d};\ri^d\right)\,,\qquad J(\ri) = \int_0^{\ri}\frac{\ri'\,d\ri'}{f(\ri')} = \frac{\ri^2}{2}\;{}_2F_1\left(1,\tfrac{2}{d};1+\tfrac{2}{d};\ri^d\right)\,.
\end{equation}
The expressions \eqref{eq:MClosed} satisfy \eqref{eq:MSerSol}, and they contain no constant term at $\ri\rightarrow0$, as required by the prescription of Appendix~\ref{App:GravSol2}. Their values at the horizon which enter the kernel \eqref{eq:DesKernel} are $\Mser{1-d}{0,2}(1)=\frac{1}{d(d-2)}$ and $\Mser{d+1}{0,2}(1)=-\frac{1}{2d}$.

\bigbreak
\noindent\textbf{Horizon poles.} In both examples the integrand has a simple pole at the horizon, and it can be written as $e^{-\beta\vw_{\text{A}}\zeta}F(r)/f(r)$, where $F$ is regular at $r=\rH$ and $\vw_{\text{A}}$ is the frequency of the outgoing legs, $\vw_{\text{A}}=\vw_1$ for the PFF term and $\vw_{\text{A}}=-\vw_1$ for the PPF term. In the variable $\ri$, the radial Boltzmann weight is $e^{-2i\vw_{\text{A}}I(\ri)}$. Subtracting $F(1)$ from the integrand of the single-sheet integral in \eqref{eq:HorCont}, the logarithmic divergences at the horizon cancel identically against the localized contribution, and the contour integral reduces to
\begin{equation}\label{eq:SimplePoleExact}
\frac{F(1)}{2i\vw_{\text{A}}} + \int_0^1\frac{d\ri}{f(\ri)}\left[\frac{F(1/\ri)}{\ri^2}-F(1)\right]e^{-2i\vw_{\text{A}}I(\ri)}\,,
\end{equation}
up to the overall factor of \eqref{eq:HorCont}. This expression is exact in the frequencies and momenta. The power-law divergences of the integral at $\ri\rightarrow0$ are discarded with the prescription of Appendix~\ref{App:GravSol2}, i.e. the negative powers of the Laurent series of the integrand at $\ri=0$ are integrated as $\ri^{p+1}/(p+1)$ evaluated at $\ri=1$. Since $F$ is regular at the horizon, $F(1)$ is obtained by setting $\ri=1$ in $F$ once its numerator and denominator have been brought together.

\bigbreak
\noindent\textbf{Kinematics.} The form factors depend on the momenta and polarizations, which are related by momentum conservation and by the transversality of the harmonics. We evaluated them on explicit rational momenta and polarizations in four spatial dimensions which satisfy these relations, while the frequencies were kept as symbols. Rescaling all momenta by a common factor $q$, the order of a term in the momenta can be read from its power of $q$, and, once the retarded fields satisfy the dispersion relation of shear diffusion, the frequencies count as two powers of $q$.

\bigbreak
\noindent\textbf{Three shear modes at seventh order.} On the gravitational side we expand the propagators with a counting parameter in which $\vw$ and $\vk$ have weight one and the form factors are not counted, so that \eqref{eq:VVVC4}, \eqref{eq:VVVC5} and $C^{(6)}$ are of first, second and third order in this parameter. The leading term \eqref{eq:VVVC4} is evaluated with the frequencies of the retarded fields given by the dispersion relation to fourth order in the momenta. Solving $\Kin_{1-d}(k)=0$ with the kernel \eqref{eq:DesKernel}, the values given above, $\Dfn{1-d}{2,0}(1)=-\Dfn{d-1}{2,0}(1)$ and \eqref{eq:DeltaTauOmega}, we find
\begin{equation}\label{eq:ShearDisp4}
\vw_n=-\frac{i}{d}\,\vk_n^2+\frac{i\left(2\tau_\omega-1\right)}{2d^2}\,\vk_n^4\,.
\end{equation}
At $d=4$, where $\tau_\omega=\frac{1}{2}\log2$, the coefficient of $\vk_n^4$ is $-\frac{i}{32}\left(1-\log2\right)$ in units of $\pi T$, the value of \cite{Baier:2007ix}. The correction \eqref{eq:VVVC5} is already of seventh order with the leading dispersion relation, and it enters without further changes.

The part of $C^{(6)}$ which is linear in the frequencies receives a localized contribution and a contribution from the single-sheet integral in \eqref{eq:SimplePoleExact}. At this order the propagators enter through $\Mser{1-d}{1,0}$ and $\Mser{1-d}{0,2}$, and $\Mser{1-d}{1,0}$ drops out of both contributions. Moreover, the numerator of the single-sheet integrand is proportional to $\ri^{d-1}\left(1-\ri^d\right)$, so that the factor $1/f(\ri)$ cancels and the integral is elementary for general $d$. Collecting the two contributions, we find
\begin{equation}\label{eq:VVVC6Lin}
\begin{split}
C^{(6)}\Big|_{\vw}(k_1|k_2,k_3) = \;&\frac{i}{d^2}\Big[\mathfrak{M}_{2|13}\left(\vk_1^2\vw_3+\vk_3^2\vw_2+\vk_3^2\vw_3\right)+\mathfrak{M}_{3|12}\left(\vk_1^2\vw_2+\vk_2^2\vw_2+\vk_2^2\vw_3\right)\\
&\quad-\mathfrak{M}_{1|23}\left(\vk_3^2\vw_2-\vk_2^2\vw_3\right)\Big]+\frac{i\left(\vk_1^2+\vk_2^2+\vk_3^2\right)}{d(d-2)}\left(\mathfrak{M}_{2|13}\,\vw_3+\mathfrak{M}_{3|12}\,\vw_2\right)\,,
\end{split}
\end{equation}
where the term in square brackets comes from the single-sheet integral and the last term from the localized contribution. Finally, every term of the integrand of the Witten diagram carries at least one frequency, so that $C^{(7)}$ has no term without frequencies.

On the hydrodynamic side we write the shear modes in flat space with the velocity $u^i$ of two modes of the form \eqref{eq:PiModuli}, corrected at second order as $u^i=\left(\pi^i-\Pi^{ij}u_j\right)/w_0$, where $\Pi^{ij}$ is the first-order viscous stress. This is the relation $\Pi^{0i}=\Pi^{ij}u_j/u^0$ of the Landau frame. The second-order stress tensor with the coefficients \eqref{eq:SecondOrderTC} is then expanded to second order in the amplitudes, and $C$ is read off from the coupling $-\xi_i\,\partial_jT^{ij}$ at the vertex, with the response field of \eqref{eq:PiModuli} multiplied by $\mathcal{R}(k_1)$ of \eqref{eq:RespNorm}. Since the hydrodynamic vertex has no frequency at fifth order, the leading dispersion relation $\vw_n=-\frac{i}{d}\vk_n^2$ suffices on this side.

With $\Dfn{d-1}{2,0}(1)$ expressed through \eqref{eq:DeltaTauOmega}, every contribution on both sides is a rational function of $d$ and $\tau_\omega$. We evaluated the two sides at six choices of the momenta and polarizations, keeping $d$ and $\tau_\omega$ as symbols, and their difference at seventh order vanishes identically. Without the contribution of \eqref{eq:VVVC5}, the difference does not vanish. Splitting both sides into their contributions, the term of $\mathcal{R}(k_1)$ linear in the frequency equals one half of $C^{(5)}$ once the dispersion relation is imposed. Moreover, the only contributions which depend on $\tau_\omega$ are $C^{(5)}$, the correction to the dispersion relation in $C^{(4)}$, the term of $\mathcal{R}(k_1)$ linear in the frequency, and the second-order terms of the stress tensor.

\bigbreak
\noindent\textbf{The tensor stress at sixth order.} We write the integrand of \eqref{eq:CTContour} in the variable $\ri$, with the outgoing tensor propagator evaluated at the frequency $-\vw_1$ after the radial Boltzmann weight has been extracted, and with the operators acting on it as in \eqref{eq:DPlusOut}. In this case we count $\vw$, $\vk^2$ and the form factor $\mathfrak{A}_{23}+\mathfrak{A}_{32}$ with weight two, so that, once the dispersion relation is imposed, the weight is the order in the momenta. After the factor $f(r)$ of the vertex is combined with the derivatives of the $\Mser{\ann}{m,2n}$ functions, no negative power of $f$ remains, and the integrand has a simple pole at the horizon. We then evaluate the contour integral with \eqref{eq:SimplePoleExact}, where $\vw_{\text{A}}=\vw_1$. The localized term reproduces \eqref{eq:CT3} at weight four, and the terms of weight six with two frequencies reproduce those of \eqref{eq:CT4}.

For the comparison at sixth order we therefore need only the terms of weight six with one frequency, which belong to $C_T^{(5)}$, and those without frequencies, which belong to $C_T^{(6)}$. We abbreviate $\mathcal{T}\equiv\Vh_2\cdot\Th_1\cdot\Vh_3$ and $\mathfrak{A}\equiv\mathfrak{A}_{23}+\mathfrak{A}_{32}$. Apart from terms with two frequencies, the localized term at this weight is
\begin{equation}\label{eq:TVVLoc5}
H_T^{(5)} = \left[\vk_1^2\,\Mser{d-1}{0,2}(1)+\left(\vk_2^2+\vk_3^2\right)\Mser{1-d}{0,2}(1)\right]C_T^{(3)}(k_1|k_2,k_3)\,,
\end{equation}
that is, the leading term \eqref{eq:CT3} multiplied by the first-order corrections of the three propagators at the horizon, and it has no term without frequencies. Here $\Mser{1-d}{0,2}(1)=\frac{1}{d(d-2)}$, while for the tensor leg \eqref{eq:MSerSol} and \eqref{eq:TauOmega}, with $y=1/\ri$, give
\begin{equation}\label{eq:MTensorHor}
\Mser{d-1}{0,2}(1) = \frac{1}{2-d}\int_0^1 d\ri\,\frac{\ri-\ri^{d-1}}{f(\ri)} = -\frac{\tau_\omega}{d-2}\,.
\end{equation}

In the single-sheet integral of \eqref{eq:SimplePoleExact}, the function $I(\ri)$, which enters through the radial Boltzmann weight and through $\Mser{\pm(d-1)}{1,0}$, drops out at this weight. The remaining functions of \eqref{eq:MClosed} appear only linearly. Writing the single-sheet contribution as $\int_0^1 d\ri\,j_T(\ri)$, the integrand reads
\begin{equation}\label{eq:TVVj56}
\begin{split}
j_T(\ri) &= \sum_p\frac{\ri^p}{f(\ri)}\Big[\vw_2\,\vk_3^2\left(a_p\,\mathfrak{A}+c_p\,\mathcal{T}\vk_2^2+e_p\,\mathcal{T}\vk_1^2\right)+\left(2\leftrightarrow3\right)\\
&\hspace{2.2cm}+\vk_2^2\,\vk_3^2\left(g_p\,\mathfrak{A}+h_p\,\mathcal{T}\vk_1^2+l_p\,\mathcal{T}\left(\vk_2^2+\vk_3^2\right)\right)\Big]\\
&\quad+\mathcal{T}\,\vk_2^2\,\vk_3^2\,\ri^{d-1}\left[\left(\frac{\vk_1^2}{d-2}-i\vw_2-i\vw_3\right)J(\ri)+\left(\frac{\vk_1^2}{d-2}+i\vw_2+i\vw_3\right)\frac{\log\left(1-\ri^d\right)}{d}\right]\,,
\end{split}
\end{equation}
where the terms with two frequencies have been omitted, and the coefficients are given in Table~\ref{tab:TVVj56}.
\begin{table}[h]
\centering
\renewcommand{\arraystretch}{2.1}
\begin{tabular}{c|ccc|ccc}
$p$ & $a_p$ & $c_p$ & $e_p$ & $g_p$ & $h_p$ & $l_p$\\
\hline
$1-d$ & $-\frac{i}{d}$ & $0$ & $0$ & $\frac{1}{d^2}$ & $0$ & $0$\\
$1$ & $\frac{i}{d}$ & $\frac{i}{d-2}$ & $\frac{i}{d-2}$ & $-\frac{2}{d^2}$ & $-\frac{2}{d(d-2)}$ & $-\frac{1}{d(d-2)}$\\
$d-1$ & $0$ & $\frac{2i}{d}$ & $-\frac{i}{d-2}$ & $0$ & $\frac{2}{d(d-2)}$ & $0$\\
$d+1$ & $0$ & $-\frac{i}{d-2}$ & $0$ & $\frac{1}{d^2}$ & $\frac{2}{d(d-2)}$ & $\frac{1}{d(d-2)}$\\
$2d-1$ & $0$ & $-\frac{2i}{d}$ & $0$ & $0$ & $-\frac{2}{d(d-2)}$ & $0$
\end{tabular}
\caption{Coefficients of the single-sheet integrand \eqref{eq:TVVj56} of $C_T$ at weight six, for the terms with one frequency ($a_p$, $c_p$, $e_p$) and without frequencies ($g_p$, $h_p$, $l_p$).}
\label{tab:TVVj56}
\end{table}

The coefficients in each column of Table~\ref{tab:TVVj56} add up to zero, so that the integrand is finite at the horizon, and none of the exponents is equal to $-1$. With the prescription of Appendix~\ref{App:GravSol2} for the power $\ri^{1-d}$, all the integrals are elementary or follow from
\begin{equation}\label{eq:TVVIntegrals}
\begin{split}
&\int_0^1 d\ri\,\frac{\ri^p-\ri^{p'}}{f(\ri)} = \frac{1}{d}\left[\psi\left(\frac{p'+1}{d}\right)-\psi\left(\frac{p+1}{d}\right)\right],\\
&\int_0^1 d\ri\,\ri^{d-1}J(\ri)=\frac{1}{2d}\,,\qquad \int_0^1 d\ri\,\ri^{d-1}\log\left(1-\ri^d\right)=-\frac{1}{d}\,,
\end{split}
\end{equation}
where $\psi(x)=\Gamma'(x)/\Gamma(x)$ is the digamma function, continued analytically in $p$. This continuation integrates each power $\ri^{p+nd}$ of the expansion of the integrand at $\ri=0$ as $1/(p+nd+1)$, and therefore it coincides with the prescription of Appendix~\ref{App:GravSol2}. The second integral follows by parts, since $J'(\ri)=\ri/f(\ri)$. For the exponents of Table~\ref{tab:TVVj56}, the arguments of the digamma functions differ from $\frac{2}{d}$ or from $1$ by integers, and the integrals are rational functions of $d$ and of
\begin{equation}
\tau_\omega = -\frac{1}{d}\left[\psi\left(\frac{2}{d}\right)+\gamma_{\text{E}}\right]\,,
\end{equation}
which is the closed form of \eqref{eq:TauOmega} given in \cite{Bhattacharyya:2008mz}.

Adding the localized term \eqref{eq:TVVLoc5}, we find
\begin{equation}\label{eq:TVVC56}
\begin{split}
C_T^{(5)}\Big|_{\vw} &= \frac{i}{d(d-2)}\left[\mathfrak{A}\left(\vk_3^2\,\vw_2+\vk_2^2\,\vw_3\right)+\mathcal{T}\left(\vk_3^4\,\vw_2+\vk_2^4\,\vw_3\right)\right]+\frac{i(3d-2)}{d^2(d-2)}\,\mathcal{T}\,\vk_2^2\,\vk_3^2\left(\vw_2+\vw_3\right)\,,\\
C_T^{(6)}\Big|_{\vw=0} &= -\frac{\vk_2^2\,\vk_3^2}{2d}\left[\frac{\mathfrak{A}}{d-2}+\mathcal{T}\left(\frac{\vk_1^2}{d}+\frac{\vk_2^2+\vk_3^2}{d-2}\right)\right]\,.
\end{split}
\end{equation}
The coefficient $\tau_\omega$ appears in the single-sheet integral and in the localized term \eqref{eq:TVVLoc5} only in the coefficient of $\mathcal{T}\vk_1^2\left(\vk_3^2\vw_2+\vk_2^2\vw_3\right)$, and it cancels in their sum. As a consequence, on the gravitational side $\tau_\omega$ enters the sixth order only through $\Dfn{d-1}{2,0}(1)$ in \eqref{eq:CT4}, see \eqref{eq:DeltaTauOmega}, and through the correction to the dispersion relation \eqref{eq:ShearDisp4} in the leading term \eqref{eq:CT3}.

Imposing the dispersion relation \eqref{eq:ShearDisp4} on \eqref{eq:CT3}, \eqref{eq:CT4} and \eqref{eq:TVVC56}, the sixth order of the Witten diagram is a rational function of $d$ and $\tau_\omega$. Its difference with \eqref{eq:CHydroT6} vanishes identically, for every tensor structure. Without the contribution of $C_T^{(5)}$, the difference does not vanish.

\section{Details of the evaluation of the VVS diagram}\label{App:VVSDetails}
We collect here the intermediate results of the evaluation of the VVS diagram of Section~\ref{sec:VVSExample} which were not displayed there. We use the dimensionless variables \eqref{eq:dimlessFM}, the structures $\mathcal{S}_a$ and $\mathcal{W}$ of Section~\ref{sec:VVSExample}, and the notation $\mq_{23}\equiv\vk_2\cdot\vk_3/\rH^2$. As in the main text, every contribution to $C_{S,1}$ carries the overall factor $\rH^{6-2d}$, and the single-sheet integrals of \eqref{eq:CSDecomp} are written as $\rH^{6-2d}\int_0^{\ri_\epsilon}d\ri\,j(\ri)$.

\bigbreak
\noindent\textbf{Horizon contributions at fourth order.} The first line of \eqref{eq:CS14Hor} is the sum of three contributions. The trade term and the localized term, computed with the propagators normalized to one at the horizon, are
\begin{equation}\label{eq:VVSHor4Sep}
\begin{split}
c_1^{(4)} &= \rH^{6-2d}\,\frac{2}{d}\,\mathcal{W}\,,\\
H^{(4)} &= \rH^{6-2d}\left[\frac{2}{d(d-1)}\,\mathcal{S}_1-\frac{2(d-4)}{d(d-1)}\,\mathcal{S}_2-\frac{4(d-3)}{d(d-1)}\,\mathcal{S}_3+\frac{2}{d}\,\mathcal{W}\right]\,.
\end{split}
\end{equation}
The third contribution is the first-order term of the prefactor \eqref{eq:VVSNorm}, which multiplies the leading localized contribution $H^{(3)}$ of \eqref{eq:CS13} and produces the term with $\Mser{d-1}{1,0}(1)+\Mser{1-d}{1,0}(1)$. We notice that the trade term contributes only to the coefficient of $\mathcal{W}$, so that the three structures with momenta at the horizon arise entirely from the localized contribution.

\bigbreak
\noindent\textbf{Fifth and sixth orders of the first structure.} At these orders we only need the part of $C_{S,1}^{(5)}$ which is linear in the frequencies and the part of $C_{S,1}^{(6)}$ without frequencies. The propagators then enter through the functions of Appendix~\ref{App:GravSol2} up to the orders $\vw\vk^2$ and $\vk^4$. All these functions drop out of the integrands, which are polynomials in $\ri$ with exponents in $d$. The localized contribution at fifth order is
\begin{equation}\label{eq:VVSL5}
H^{(5)} = \rH^{6-2d}\,\frac{i}{d(d-1)^2}\Big[\mw_2\,\mq_3^2\left(-(d-5)\,\mq_{23}+2\,\mq_2^2+2\,\mq_3^2\right)+\left(2\leftrightarrow3\right)\Big]\,,
\end{equation}
while at sixth order the localized contribution vanishes. The single-sheet integrands are
\begin{equation}\label{eq:VVSj56}
\begin{split}
j^{(5)}(\ri) &= \sum_{p}\ri^{p}\,\mw_2\,\mq_3^2\left(a_p\,\mq_{23}+b_p\,\mq_2^2+c_p\,\mq_3^2\right)+\left(2\leftrightarrow3\right)\,,\\
j^{(6)}(\ri) &= \mq_1^2\,\mq_2^2\,\mq_3^2\sum_{p}e_p\,\ri^{p}\,,
\end{split}
\end{equation}
where $\mq_1^2=\mq_2^2+\mq_3^2+2\mq_{23}$ by momentum conservation, and the coefficients are given in Table~\ref{tab:VVSj56}.
\begin{table}[h]
\centering
\renewcommand{\arraystretch}{2.1}
\begin{tabular}{c|ccc|c}
$p$ & $a_p$ & $b_p$ & $c_p$ & $e_p$\\
\hline
$-3$ & $-\frac{8i(d-3)(d-4)}{d^2(d-1)(d-2)}$ & $-\frac{8i(d-4)(d^2-3d+1)}{d^3(d-1)(d-2)}$ & $-\frac{4i(d-3)(d-4)}{d^2(d-1)(d-2)}$ & $\frac{4(d-3)(d-4)}{d^3(d-1)(d-2)}$\\
$-d-1$ & $-\frac{8i(d-3)}{d(d-1)(d-2)}$ & $-\frac{4i(d-3)}{d(d-1)(d-2)}$ & $-\frac{4i(d-3)}{d(d-1)(d-2)}$ & $\frac{4(d-3)}{d^2(d-1)(d-2)}$\\
$d-3$ & $-\frac{4i(d-2)^2(d-3)}{d^2(d-1)^2}$ & $-\frac{2i(d-2)^2(3d^2-9d+4)}{d^3(d-1)^2}$ & $-\frac{2i(d-2)^2(d-3)}{d^2(d-1)^2}$ & $\frac{4(d-2)^2(d-3)}{d^3(d-1)^2}$\\
$d-1$ & $0$ & $0$ & $0$ & $-\frac{2(d-3)}{d^2(d-1)^2}$\\
$2d-3$ & $0$ & $\frac{2i(d-2)(d-4)}{d^3}$ & $0$ & $-\frac{2(d-3)(d-4)}{d^3(d-1)}$
\end{tabular}
\caption{Coefficients of the single-sheet integrands \eqref{eq:VVSj56} of $C_{S,1}$ at fifth order (linear in the frequencies) and at sixth order (without frequencies).}
\label{tab:VVSj56}
\end{table}

None of the exponents in Table~\ref{tab:VVSj56} is equal to $-1$, and the integrands have no pole at the horizon. The powers $\ri^{-3}$ and $\ri^{-d-1}$ diverge at the boundary, and with the prescription of Appendix~\ref{App:GravSol2} the integral of $\ri^p$ from $0$ to $1$ is equal to $1/(p+1)$. Adding the localized contribution \eqref{eq:VVSL5}, we find for the coefficients of $\mw_2\,\mq_3^2\,\mq_{23}$, $\mw_2\,\mq_3^2\,\mq_2^2$ and $\mw_2\,\mq_3^4$ in $C_{S,1}^{(5)}$
\begin{equation}
-\frac{i\left(d^2-9d+12\right)}{d^2(d-1)^2}\,,\qquad -\frac{i(d-2)(d-3)}{d^2(d-1)^2}\,,\qquad \frac{2i(2d-3)}{d^2(d-1)^2}\,,
\end{equation}
respectively, and for the coefficient of $\mq_1^2\mq_2^2\mq_3^2$ in $C_{S,1}^{(6)}$ the value $\frac{(d-3)(d-4)}{d^3(d-1)^2}$. These values coincide with the coefficients of \eqref{eq:CS156} in the main text.

\bigbreak
\noindent\textbf{The second structure at fourth order.} The comparison of $C_{S,2}$ with hydrodynamics requires the part of $C_{S,2}^{(4)}$ without frequencies. The trade term is proportional to $\mw_1\mw_2\mw_3$ by \eqref{eq:VVScTrade}, and the localized contribution is
\begin{equation}
H^{(4)} = \rH^{4-2d}\,\frac{2}{d^2(d-1)}\left[2\,\mq_{23}\,\mw_2\mw_3+\mq_2^2\,\mw_3\left(2\mw_2+\mw_3\right)+\mq_3^2\,\mw_2\left(\mw_2+2\mw_3\right)\right]\,,
\end{equation}
which vanishes at zero frequencies. The single-sheet integrand at fourth order also vanishes when the frequencies are set to zero. Therefore $C_{S,2}^{(4)}$ contains no term without frequencies.

\section{Unitarity and the KMS condition for the cubic vertices}\label{App:Unitarity}
In this appendix we describe the check of unitarity and of the KMS condition for the ten vertices of Section~\ref{sec:Vertices}, which we mentioned in Section~\ref{sec:WittenEval}. As we discussed there, the terms of the influence functional with three retarded fields, and those with three advanced fields, vanish by construction when the integrand of the Witten diagram is regular at the horizon. Most of the vertices contain explicit inverse powers of $f(r)$, and in this case the vanishing of these terms requires in addition that the part of the contour which encircles the horizon gives no contribution.

For the term with three retarded fields, all three legs are represented by ingoing propagators, and the integrand contains no radial Boltzmann weight. Since the ingoing propagators are analytic at the horizon, the integrand is a single-valued function near $r=\rH$, and the part of the contour which encircles the horizon picks up its residue there. For the term with three advanced fields, all three legs are represented by outgoing propagators. The operators $\DPlus$ act on them with the frequency reversed, see \eqref{eq:DPlusOut}, and the three radial Boltzmann weights combine into $e^{-\beta(\vw_1+\vw_2+\vw_3)\zeta}=1$. In both cases the condition is therefore that the coefficient of $(r-\rH)^{-1}$ in the Laurent expansion of the integrand vanishes.

The evaluation of these residues does not require the gradient expansion. Near the horizon, each propagator is equal to its value at $r=\rH$ times the regular solution of \eqref{eq:EOMT}, \eqref{eq:EOMX} or \eqref{eq:EOMZ}, normalized to one at the horizon. We write this solution as a power series in $r-\rH$, whose coefficients are determined order by order by the equation of motion and are exact in the frequency and momentum. The values of the propagators at the horizon multiply the residue as an overall factor, and they play no role in the check. Since $\DPlus = r^2f(r)\partial_r - i\vw$ and $f(r)$ vanishes linearly at the horizon, the operators of the vertices do not lower the power of $r-\rH$, and only the first terms of the series enter the residue. We kept the terms up to $(r-\rH)^4$.

We inserted these series into the vertices, with the fields $\PhE$, $\PhO$ and $\PhW$ of the scalar legs obtained from \eqref{eq:ThetaField} and \eqref{eq:Zfield}, and summed over all the assignments of the momenta to the legs of the same species. The direction of the momenta enters only through the form factors, which also depend on the polarizations of the legs, and which are constrained by momentum conservation and by the transversality of the harmonics. In order to take these relations into account, we evaluated the form factors on explicit momenta and polarizations which satisfy them. The frequencies of the three legs, on the other hand, were kept arbitrary throughout the calculation.

For the vertices $TTT$, $TTV$, $TVV$, $VVV$ and $TSS$ we find that the integrands with three ingoing, or three outgoing, propagators are regular at the horizon, since the inverse powers of $f(r)$ are compensated within the vertex. For these vertices the two conditions therefore hold by construction.

In contrast, for the vertices $TTS$, $TVS$, $VVS$ and $VSS$ the integrands have a double pole at the horizon, and for the vertex $SSS$ a triple pole. In these five cases we find that the residues vanish identically in the frequencies, both for the term with three retarded fields and for the term with three advanced fields. For the vertex $VVS$ this holds separately for each of the two structures of \eqref{eq:CSStructures}.

For the last five vertices the check is not trivial, since the residues of individual terms of the vertices do not vanish. For instance, in the vertex $VVS$ the part of the last term of the first bracket of \eqref{eq:VVS-Vert} which is proportional to $\left(\partial_v\PhW\right)\left(\partial_vX\right)\left(\partial^2X\right)$ has a nonzero residue by itself. In the vertex $VSS$ the residue of the third line of \eqref{eq:VSSBracket} is nonzero, and it cancels the residue of the other terms.


\bibliographystyle{jhep}
\bibliography{References.bib}

\end{document}

%% file: Local-macros.tex
 \newcommand{\rH}{r_{+}}

 \newcommand{\vx}{\vec{x}}
 \newcommand{\vk}{\vec{k}}
 \newcommand{\vw}{\omega}
 \newcommand{\mq}{\mathfrak{q}}
 \newcommand{\mw}{\mathfrak{w}}
 \newcommand{\Sh}{\mathbb{S}}
\newcommand{\ShT}{\mathbb{S}^{\text{T}}}
\newcommand{\Vh}{\mathbb{V}}
\newcommand{\Th}{\mathbb{T}}
\newcommand{\dq}{\mathsf{q}}
\newcommand{\PoZ}{\breve{\mathcal{Z}}}

\newcommand{\PoX}{\breve{\mathcal{P}}}

\newcommand{\JoT}{\breve{\bm{\gamma}} }
\newcommand{\SWIF}{\mathcal{S}_{\text{WIF}}}
\newcommand{\PhE}{\Phi_{\text{E}}}
\newcommand{\PhW}{\Phi_{\text{W}}}
\newcommand{\PhO}{\Phi_{\text{O}}}
\newcommand{\MZ}{\mathscr{Z}}

\newcommand{\Lk}{\Lambda_k}
 \newcommand{\Op}{\mathcal{O}}

 \newcommand{\JR}{J_{\text{R}}}
 \newcommand{\JL}{J_{\text{L}}}
 \newcommand{\JF}{J_{\text{F}}}
 \newcommand{\JP}{J_{\text{P}}}

 \newcommand{\Kin}{K^{\text{in}}}
 \newcommand{\KSound}{K_{\text{s}}}
 \newcommand{\ns}{\nu_{\text{s}}}
 \newcommand{\Gin}{G^{\text{in}}}

 \newcommand{\Gout}{G^{\text{out}}}

 \newcommand{\ann}{\mathcal{M}}
 \newcommand{\DPlus}{\mathbb{D}_{+}}
 
 \newcommand{\nB}{n_{\text{B}}}

 \newcommand{\Mser}[2]{\varphi_{_{#1}}^{#2}}
\newcommand{\Mserh}[2]{\hat{\varphi}_{_{#1}}^{#2}} 
\newcommand{\Dfn}[2]{\Delta_{_{#1}}^{#2}} 
\newcommand{\Dfnh}[2]{\hat{\Delta}_{_{#1}}^{#2}} 
\newcommand{\ri}{\varrho}
\newcommand{\parv}{\partial_v}
\newcommand{\pipi}{\partial^2}
\newcommand{\K}[2]{\mathcal{K_\pm}(#1, #2)}
\newcommand{\M}[2]{\mathcal{M}_\pm(#1, #2)}
\newcommand{\Km}[2]{\mathcal{K_-}(#1, #2)}
\newcommand{\Mm}[2]{\mathcal{M}_-(#1, #2)}
\newcommand{\Kp}[2]{\mathcal{K_+}(#1, #2)}
\newcommand{\Mp}[2]{\mathcal{M}_+(#1, #2)}
\newcommand{\mW}{\mathfrak{W}}
\newcommand{\TTT}{\mW^{TTT}}
\newcommand{\TTV}{\mW^{TTV}}
\newcommand{\TVV}{\mW^{TVV}}
\newcommand{\VVV}{\mW^{VVV}}
\newcommand{\VVS}{\mW^{VVS}}
\newcommand{\VSS}{\mW^{VSS}}
\newcommand{\SSS}{\mW^{SSS}}
\newcommand{\TSS}{\mW^{TSS}}
\newcommand{\TTS}{\mW^{TTS}}
\newcommand{\TVS}{\mW^{TVS}}